%% file: main.tex
\documentclass[11pt,letterpaper]{article}
\input{preamble}
\title{Exact Counting and Sampling of Labeled Graphs\\of Bounded Treewidth with MSO Properties}
\author{}
\date{}
\begin{document}
\hypersetup{pageanchor=false}
\begin{titlepage}
\maketitle
\thispagestyle{empty}
\begin{center}
\begin{tabular}{@{}ccc@{}}
Kuncheng Zou &
Yuanhong Wang &
Yi Chang \\[2pt]
Jilin University &
Jilin University &
Jilin University \\[2pt]
{\texttt{zoukc25@mails.jlu.edu.cn}} &
{\texttt{lucienwang@jlu.edu.cn}} &
{\texttt{yichang@jlu.edu.cn}}
\end{tabular}

\vspace{1em}

\begin{tabular}{@{}c@{\hspace{3em}}c@{}}
Yuyi Wang &
Ondřej Kuželka \\[2pt]
CRRC Zhuzhou Institute \&  &
Czech Technical University in Prague \\[2pt]
Tengen Intelligence Institute &
{\texttt{ondrej.kuzelka@fel.cvut.cz}} \\[2pt]
{\texttt{yuyiwang920@gmail.com}} &

\end{tabular}
\end{center}
\input{sections/00_abstract}
\end{titlepage}
\hypersetup{pageanchor=true}
\setcounter{page}{1}
\input{sections/01_introduction}
\input{sections/02_problem_and_main_result}
\input{sections/03_canonical_decomposition}
\input{sections/04_counting_algorithm}
\input{sections/05_finite_state_interface}

\input{sections/06_complexity}
\input{sections/07_sampling}
\input{sections/08_extension_and_limitation}
\input{sections/09_discussion}

\section*{Acknowledgments}
Kuncheng Zou and Yuanhong Wang were supported by the National Natural Science Foundation of China (No.~62506141).
Yi Chang was supported by the New Cornerstone Science Foundation through the XPLORER PRIZE.
Yuyi Wang was supported by the Science and Technology Innovation Program of Hunan Province (No.2026RC1078).
Ondřej Kuželka was funded by the Czech Science Foundation project 24-11820S (“Automatic Combinatorialist”).

\FloatBarrier
\appendix
\addtocontents{toc}{\protect\setcounter{tocdepth}{1}}

\section*{Appendix}
\noindent
The main text presents the counting and sampling algorithms, their central correctness proofs, and the effective state construction. The appendices supply the remaining details: structural separator arguments (Appendix~\ref{app:structural-proofs}), logical formulas and finite-type composition (Appendix~\ref{app:logical-proofs}), exact arithmetic and random-bit implementation (Appendix~\ref{app:complexity-proofs}), the formal hardness proof for input binary evidence (Appendix~\ref{app:evidence-proof}), illustrative applications (Appendix~\ref{app:applications}), and a notation table (Appendix~\ref{app:notation}).

\input{appendices/a_structural_proofs}
\input{appendices/c_finite_state_proofs}
\input{appendices/d_complexity_and_sampling_proofs}
\input{appendices/e_weights_and_evidence}
\input{appendices/f_applications}
\clearpage
\input{sections/02_notation}

\paragraph{AI methodology.}
We used ChatGPT Astra (OpenAI) to assist with literature search, checking correctness and complexity claims, and exploring candidate proof arguments, and Claude Opus (Anthropic) to assist with editing and revising the manuscript. The authors verified the correctness and originality of all content, including references.

\clearpage
\phantomsection
\addcontentsline{toc}{section}{References}
\bibliographystyle{alpha}
\bibliography{references}
\end{document}

%% file: preamble.tex
\usepackage{float}
\usepackage[letterpaper,margin=1in]{geometry}
\usepackage[T1]{fontenc}
\usepackage{lmodern}
\usepackage{amsmath,amssymb,amsthm,mathtools}
\usepackage{booktabs,array,tabularx}
\usepackage{microtype}
\usepackage{enumitem,needspace,etoolbox,placeins}
\usepackage{xcolor,tikz}
\usepackage[ruled,vlined]{algorithm2e}
\SetAlFnt{\normalsize}
\usepackage[colorlinks=true,linkcolor=blue!40!black,citecolor=blue!40!black,urlcolor=blue!40!black]{hyperref}
\hypersetup{pdftitle={Exact Counting and Sampling of Labeled Graphs of Bounded Treewidth with MSO Properties},pdfsubject={Canonical decompositions, finite logical types, and a two-table dynamic program}}
\setlist{itemsep=2pt,topsep=4pt,parsep=0pt}
\renewenvironment{abstract}{\begin{center}\bfseries Abstract\end{center}\begin{quotation}\normalsize}{\end{quotation}}
\allowdisplaybreaks[2]
\theoremstyle{plain}
\newtheorem{theorem}{Theorem}[section]
\newtheorem{lemma}[theorem]{Lemma}
\newtheorem{proposition}[theorem]{Proposition}
\newtheorem{corollary}[theorem]{Corollary}
\theoremstyle{definition}
\newtheorem{definition}[theorem]{Definition}
\newtheorem{example}[theorem]{Example}
\newtheorem{remark}[theorem]{Remark}
\AtBeginEnvironment{theorem}{\Needspace{4\baselineskip}}
\AtBeginEnvironment{lemma}{\Needspace{4\baselineskip}}
\AtBeginEnvironment{proposition}{\Needspace{4\baselineskip}}
\AtBeginEnvironment{definition}{\Needspace{4\baselineskip}}
\pretocmd{\subsection}{\Needspace{4\baselineskip}}{}{}
\newcommand{\tw}{\operatorname{tw}}
\newcommand{\interior}[1]{{#1}^{\circ}}
\newcommand{\tp}{\operatorname{tp}}
\newcommand{\structstate}{\operatorname{st}}
\newcommand{\Inc}{\operatorname{Inc}}
\newcommand{\MSO}{\mathrm{MSO}_2}
\newcommand{\ind}{\mathbf 1}
\newcommand{\NN}{\mathbb N}
\newcommand{\cC}{\mathcal C}
\newcommand{\Gtab}{\mathbf G}
\newcommand{\Ptab}{\mathbf G^{\mathrm{piece}}}
\newcommand{\Utab}{\mathbf U}

\newcommand{\bdrylabels}{\mathsf B}
\newcommand{\seplabels}{\mathsf J}
\newcommand{\newlabels}{\mathsf N}
\newcommand{\inheritedlabels}{\mathsf I}
\newcommand{\labelsubset}{\mathsf Q}
\newcommand{\labelpattern}{\mathsf F}
\newcommand{\oldseplabels}[1][]{\mathsf B_{\mathrm S#1}}
\newcommand{\leftlabels}[1][]{\mathsf B_{\mathrm L#1}}
\newcommand{\rightlabels}[1][]{\mathsf B_{\mathrm R#1}}
\newcommand{\labelcolor}{\chi^+}
\newcommand{\separatorinternal}{S_{\mathrm{int}}}

\newcommand{\actuallabels}{\mathcal L}
\newcommand{\newoutputs}{\mathcal L_{\mathrm{new}}}
\newcommand{\pieceoutputs}{\mathcal L_1}
\newcommand{\collectionstate}{\tau_{\mathrm{col}}}
\newcommand{\expandedstate}{\tau_{\mathrm{add}}}
\newcommand{\localweight}{w}
\newcommand{\alloc}{\operatorname{alloc}}
\newcommand{\totalload}{\ell_{\mathrm{tot}}}
\newcommand{\auxwidth}{k_{\mathrm{aux}}}
\newcommand{\bitlengthbound}{\ell_{\mathrm{bits}}}
\newcommand{\weightdenominator}{d_{\mathrm{den}}}

\newcommand{\glue}{\operatorname{glue}}
\newcommand{\add}{\operatorname{add}}
\newcommand{\forget}{\operatorname{forget}}
\newcommand{\Reach}{\operatorname{Reach}}
\newcommand{\Sep}{\operatorname{Sep}}
\newcommand{\Can}{\operatorname{Can}}
\newcommand{\Size}{\operatorname{Size}}
\newcommand{\Feas}{\operatorname{Feas}}
\newcommand{\Closed}{\operatorname{Closed}}
\newcommand{\Adj}{\operatorname{Adj}}
\newcommand{\dotcup}{\mathbin{\dot\cup}}
\newcolumntype{Y}{>{\raggedright\arraybackslash}X}

\AtBeginEnvironment{thebibliography}{\normalsize}
\apptocmd{\thebibliography}{\setlength{\itemsep}{2pt}\setlength{\parskip}{0pt}}{}{}
\AtBeginEnvironment{table}{\let\small\normalsize}

%% file: sections/00_abstract.tex
\begin{abstract}


How many graphs on $n$ labeled vertices have treewidth at most $k$, and how can we sample such graphs uniformly at random? We devise algorithms for both tasks that run in polynomial time for every fixed $k$.
Efficient counting and sampling for this class had been listed as fully open. More generally, our algorithms count and sample graphs of treewidth at most $k$ satisfying any property expressible in monadic second-order logic with quantification over vertex and edge sets ($\mathrm{MSO}_2$). This provides an algorithmic counterpart to Courcelle's theorem for counting and generating graphs subject to logical constraints.

The algorithms also support vertex colors and nonnegative rational vertex and edge weights determined by colors. They compute the exact total weight of all admissible colored graphs. When this total is positive, they sample each graph with probability proportional to its weight. Let $\theta$ comprise the treewidth bound, color set, and logical sentence, and let $L$ denote the encoding length of the weights. Counting uses $f(\theta)O(n^2)$ arithmetic operations and $f(\theta)\operatorname{poly}(n,L)$ bit operations, where $f$ is a computable function. Generating each sample requires $f(\theta)\operatorname{poly}(n,L)$ bit operations in expectation.

The main obstacle is that a graph can admit many recursive
decompositions, so counting decompositions generally overcounts
graphs. Our key technical contribution is a unique recursive
description whose separator choices can be recognized using finite
logical states and a prescribed allocation of output labels.
The states retain the boundary names needed to test the separator.
The counting recurrences enforce the labeling conventions by counting
the admissible allocations of output labels. This separation
allows the dynamic program to aggregate graphs by size and logical
state while ensuring that each admissible labeled colored graph
contributes exactly its weight, regardless of how many decompositions
or logical witnesses it admits.
\end{abstract}

\noindent\textbf{Keywords:} treewidth; partial $k$-trees; exact counting; exact sampling; monadic second-order logic; weighted model counting; fixed-parameter algorithms.

%% file: sections/01_introduction.tex
\section{Introduction}
\label{sec:introduction}
Treewidth measures how closely a graph resembles a tree. It is central to graph minor theory~\cite{RobertsonSeymour1986} and to parameterized algorithms~\cite{FlumGrohe2006,CyganEtAl2015}. Graphs of treewidth at most $k$ admit tree decompositions computable in linear time for fixed $k$~\cite{Bodlaender1996}, and Courcelle's theorem decides each fixed monadic second-order property on such graphs in linear time~\cite{Courcelle1990,ArnborgLagergrenSeese1991}. These results analyze a \emph{given} graph. This paper studies the generative counterpart: we count and sample the bounded-treewidth graphs themselves.

How many simple graphs on the labeled vertex set $[n]=\{1,\ldots,n\}$ have treewidth at most $k$, and can we draw one exactly uniformly at random? We write $T_{n,k}$ for this number, with $[0]=\varnothing$. These graphs are the labeled partial $k$-trees, including disconnected and nonchordal graphs. Only $n$ and $k$ are supplied, the graph is the output, and no host graph or tree decomposition is given. Exact counting and uniform generation are well developed for several labeled graph classes, including forests~\cite{Takacs1990}, outerplanar graphs~\cite{BodirskyKang2006}, series--parallel graphs~\cite{BGKN2007}, planar graphs~\cite{BodirskyGroplKang2007,GimenezNoy2009}, and chordal graphs~\cite{Wormald1985,HebertJohnsonLokshtanovVigoda2023}. For general $k$, known results give growth bounds on $T_{n,k}$~\cite{BasteNoySau2018}, and H\'ebert-Johnson lists graphs of bounded treewidth among the classes for which efficient counting and sampling are fully open~\cite[p.~220]{HebertJohnson2025}. Our simplest consequence settles both questions for each fixed $k$, with a polynomial exponent independent of $k$.

\begin{corollary}
\label{cor:partial-k-trees}
All simple graphs on $[n]$ of treewidth at most $k$ can be counted exactly in $f(k)O(n^2)$ arithmetic operations and $f(k)\operatorname{poly}(n)$ bit time. They can be sampled exactly uniformly in expected fixed-parameter bit time.
\end{corollary}

\subsection{Our results}
We prove a more general statement in the language of weighted model counting. We count and sample colored labeled simple undirected graphs of treewidth at most $k$ that satisfy a graph $\MSO$ sentence $\psi$. The language quantifies over vertices, edges, and sets of either. For example, $\psi$ can require a Hamiltonian cycle; a graph with many Hamiltonian cycles still counts once, since we count graphs satisfying $\psi$, not pairs of a graph and a witness. For a fixed finite color set $\cC$, weights are products of nonnegative rational vertex and present-edge factors depending only on colors; absent edges contribute one. The input supplies no label-specific edge evidence, which is essential.
With a list of forbidden pairs as input, model nonemptiness is NP-hard for one fixed first-order sentence and exact counting is $\#\mathrm P$-hard for another, already at treewidth one (Proposition~\ref{prop:evidence-hardness}). Writing $Z_{k,n}(\psi)$ for the total weight, the sampler outputs $(G,\chi)$ with probability $W(G,\chi)/Z_{k,n}(\psi)$ whenever this sum is positive.

For $\theta=(k,\cC,\psi)$, our algorithm uses $f(\theta)O(n)$ scalar entries and $f(\theta)O(n^2)$ arithmetic operations. Counting takes $f(\theta)\operatorname{poly}(n,L)$ bit time, where $L$ encodes the weights, and each sample takes expected time of the same form after table construction (Theorem~\ref{thm:main}). The computable factor $f$ includes all preprocessing. Corollary~\ref{cor:partial-k-trees} is the case of one color, unit weights, and the true sentence.

Our algorithm computes $T_{n,k}$ exactly for each fixed $k$, whereas the asymptotic enumeration of graphs of treewidth at most $k$ remains open for $k\ge3$~\cite{CastellviEtAl2024}. Generators that build a random $k$-tree and delete edges favor graphs with many $k$-tree completions; exact uniform sampling avoids this bias. Appendix~\ref{app:applications} illustrates two further modeling examples.

\subsection{Technical overview}
Recursively splitting graphs along small vertex separators gives a natural counting scheme, but a graph may admit many splittings, and summing over all of them counts it repeatedly. This multiplicity is separate from that of logical witnesses, which Boolean satisfaction of $\psi$ already removes. 
We therefore assign each graph a unique \emph{recursive description}.
Choosing one description per graph is not enough by itself. 
A procedure that canonizes a supplied graph may inspect the whole graph, whereas our dynamic program never sees individual graphs, but only aggregated summaries of many partial graphs. 
The difficulty is that the choice depends on the whole graph, yet must be recognizable from a bounded amount of information about its parts. 
We resolve it in three steps: we make the choice checkable by a formula, show that finite summaries computable from the parts decide such formulas, and handle the label-dependent parts of the description by counting.

\emph{A splitting rule that a formula can check.} We build each graph by gluing smaller \emph{pieces} along a small set of shared vertices, the \emph{separator}. The \emph{boundary} marks vertices available for identification with other pieces; the other vertices are \emph{internal}. 
We choose one separator per graph by a fixed rule. 
Among the balanced splits of the boundary, listed in a fixed order, take the first that at most $k+1$ separator vertices can realize; among the smallest sets of internal vertices realizing it, take the one farthest from a designated side; and add the internal vertex with the smallest label. 
For every graph of treewidth at most $k$, standard separator arguments~\cite{BodlaenderEtAl2016,Marx2006} bound each piece's boundary size in terms of $k$ and ensure that the pieces together have fewer internal vertices than the graph they form (Section~\ref{sec:selector}). 
Given the label conventions described below, a fixed $\MSO$ sentence evaluated on the glued graph decides whether its separator follows this rule, so the dynamic program never needs to remember how the graph was built.

\emph{Finite summaries decide the formulas.} Standard results provide finitely many logical summaries, called \emph{states} (Section~\ref{sec:states}), that determine the outcomes of the required $\MSO$ tests and can be updated when graphs are glued~\cite{Libkin2004,CourcelleEngelfriet2012}. 
For each boundary and internal size, a table entry sums the weights of all graphs with the same state, and hence the dynamic program operates on states instead of graphs. 
We compute the update rules in advance using finite representative graphs (Section~\ref{sec:types}).

\emph{Allocating output labels.} The states retain the boundary names used for gluing. Given a boundary and a state, one table entry serves every set of internal output labels of the prescribed size.
When the recurrence selects the new separator vertices, it assigns the least internal output label to the first new boundary name. When it splits off a piece and no inherited boundary label remains, that piece must receive the least remaining output label. Binomial coefficients count the allocations that respect these conventions (Sections~\ref{sec:structural-output} and~\ref{sec:anchored-recurrence}).

As a graph may split into arbitrarily many pieces, a second table combines the pieces one at a time (Section~\ref{sec:table-semantics}). Only the internal-size index grows with $n$, and splitting it between one piece and the rest gives $f(\theta)O(n^2)$ arithmetic operations. An induction shows that each graph is counted exactly once and with its weight. Remark~\ref{rem:principle} explains which separator bounds and labeling conventions allow other rules to use the same recurrences. Reversing the recurrences, and choosing each step with probability proportional to its contribution, gives the exact sampler (Section~\ref{sec:sampling}). 

\subsection{Related work}
\label{sec:related-work}
\label{app:further-related}
\paragraph{Counting and sampling graph classes.}
Classical formulas count labeled $k$-trees~\cite{BeinekePippert1969}, the edge-maximal graphs of treewidth $k$. Enumerating their edge subsets counts each partial $k$-tree once per completion. H\'ebert-Johnson, Lokshtanov, and Vigoda exactly count and uniformly sample $\omega$-colorable labeled chordal graphs using $O(n^7)$ arithmetic operations~\cite{HebertJohnsonLokshtanovVigoda2023}. 
Their recurrences use a canonical \emph{evaporation sequence}, which repeatedly removes all vertices outside a retained set whose neighbors form a clique.
The sequence is unique, so each graph is counted once, but a nonchordal graph may have no such vertex. 
Chordality is $\MSO$-definable, and the $\omega$-colorable chordal graphs are exactly the chordal graphs of treewidth at most $\omega-1$, so Theorem~\ref{thm:main} also counts and samples them for each fixed $\omega$. 
The algorithm of H\'ebert-Johnson et al.\ runs in time polynomial in both $n$ and $\omega$, whereas our dependence on $\omega$ need not be polynomial.

For planar and related classes, exact counts drive recursive and Boltzmann samplers~\cite{BodirskyGroplKang2007,DuchonEtAl2004}. In general, exact counting yields exact uniform generation for self-reducible problems~\cite{JVV1986}; our sampler follows this principle along the unique descriptions.

\paragraph{Logical counting.}
Counting versions of Courcelle's theorem~\cite{ArnborgLagergrenSeese1991,CourcelleMakowskyRotics2001} count the satisfying assignments of a fixed formula within a supplied graph of bounded treewidth or clique-width. Here the graph is the output, and each satisfying graph contributes once regardless of its number of logical witnesses: counting the perfect matchings of a given graph differs from counting the labeled graphs that have a perfect matching.

Counting labeled models of logical sentences also has a tradition in logic. For classes defined in $\MSO$ over unary and binary relations, the number of labeled models on $[n]$ satisfies a linear recurrence modulo every positive integer~\cite{BlatterSpecker1984,FischerMakowsky2003}, and the spectrum of a counting $\MSO$ sentence is ultimately periodic when all its models have bounded clique-width~\cite{FischerMakowsky2004}. These results concern residues and model sizes, not exact counts.

\paragraph{Lifted inference.}
Theorem~\ref{thm:main} also bears on lifted probabilistic inference. Weighted first-order model counting and sampling (WFOMC and WFOMS) are \emph{domain-liftable} for a specification if they run in time polynomial in the domain size~\cite{VandenBroeck2011}; this holds for the two-variable fragment with counting quantifiers~\cite{Kuzelka2021,WangPuWangKuzelka2024} but fails for some sentences with three variables~\cite{BeameEtAl2015}. Instead of restricting the syntax, we bound the treewidth of the generated graph: under our graph and weight model, including the symmetric true/false weights of WFOMC (Corollary~\ref{cor:true-false}), full $\MSO$ becomes domain-liftable in $n$ for each fixed $\theta$; general relational vocabularies are left open (Section~\ref{sec:conclusion}). Bounded-treewidth graphs are also a standard model class in structure learning~\cite{ElidanGould2008,KorhonenParviainen2013}.

In lifted inference, the $\mathrm C^2$ results restrict logical syntax, and structural extensions include tree axioms for a distinguished relation~\cite{vanBremenKuzelka2023}. A different use of treewidth bounds the supplied binary evidence in WFOMC for restricted logical fragments~\cite{KulaEtAl2026}. We bound the output graph and allow full $\MSO$, but our theorem does not include arbitrary binary evidence or all relational weight models; these are complementary tractability results.

\paragraph{Logical decompositions, finite states, and canonization.}
On graphs of bounded treewidth, $\MSO$ transductions can define tree decompositions~\cite{BojanczykPilipczuk2016}, and the parsing transduction of Iosif and Zuleger relates definability to hyperedge-replacement grammars~\cite[Theorems~6.9 and 6.10]{IosifZuleger2026}. 
Both may produce several decompositions or parse trees for one graph~\cite[Definition~6.1]{IosifZuleger2026}, so counting them would count graphs repeatedly.
Our canonical descriptions select exactly one per graph.

Finite equivalence classes of boundaried graphs also underlie the meta-kernelization of Bodlaender et al.~\cite{BodlaenderEtAlMeta2016}, whose replacement rules compress parts of a supplied graph while preserving the answer to a parameterized decision problem. Such rules do not track how many labeled graphs, or how much weight, each class contains, and finite equivalence alone does not prevent a graph from arising through several recursive descriptions. Our tables store these totals for each boundary, internal size, and state, and the canonical separator tests and label allocations ensure that each graph contributes once.

Lokshtanov, Pilipczuk, Pilipczuk, and Saurabh compute an isomorphism-invariant construction for a supplied graph of bounded treewidth in fixed-parameter time~\cite{LokshtanovEtAl2017}. Such a construction selects one description of a given graph, whereas our recurrences must select one description of every output graph while aggregating many graphs in each table entry.

\paragraph{Organization.}
Section~\ref{sec:model} fixes the model and states the main theorem. Section~\ref{sec:selector} constructs and recognizes the canonical descriptions. Section~\ref{sec:tables} gives the two-table algorithm and its correctness proof, and Section~\ref{sec:types} constructs the finite-state interface used by that algorithm. Section~\ref{sec:complexity} analyzes the counting complexity, and Section~\ref{sec:sampling} presents exact sampling and its complexity. Section~\ref{app:weights-evidence} treats symmetric true/false edge weights and proves hardness with input forbidden pairs. Section~\ref{sec:conclusion} concludes. The appendices supply the remaining structural, logical, and arithmetic details, the formal hardness proof for binary evidence, and illustrative applications (Appendix~\ref{app:applications}). Appendix~\ref{app:notation} collects the notation used in the decomposition and the two tables.

%% file: sections/02_problem_and_main_result.tex
\section{Problem formulation and main results}
\label{sec:model}
A graph $G=(V,E)$ is finite, simple, and undirected, with $E\subseteq\binom V2$. A coloring is a map $\chi:V\to\cC$ for a nonempty finite color set $\cC$. We write $G[U]$ for the induced subgraph on $U$, $G-U=G[V\setminus U]$, $\dotcup$ for disjoint union, and $\NN=\{0,1,\ldots\}$. 
We take the treewidth bound $k\in\NN$ and use the following convention.

\begin{definition}[Tree decomposition and treewidth]
\label{def:tree-decomposition}
A tree decomposition of $H$ is a pair $(T,(X_t)_{t\in V(T)})$, where $T$ is a finite nonempty tree and each bag $X_t$ is a subset of $V(H)$ such that
\begin{itemize}
    \item $\bigcup_{t\in V(T)}X_t=V(H)$,
    \item for every $\{u,v\}\in E(H)$, some $t\in V(T)$ satisfies $\{u,v\}\subseteq X_t$, and
    \item $T[\{t\in V(T):v\in X_t\}]$ is connected for every $v\in V(H)$.
\end{itemize}
Its width is $\max_{t\in V(T)}|X_t|-1$. For nonempty $H$, the treewidth $\tw(H)$ is the minimum of this width over all tree decompositions of $H$. We set $\tw(\varnothing)=0$; the empty graph admits a decomposition consisting of one empty bag.
\end{definition}

We use the incidence vocabulary $\mathcal V_{\cC}=\{\mathrm{Vertex},\mathrm{Edge},\Inc\}\cup\{P_c:c\in\cC\}$ and its structure
\[
\mathcal I(G,\chi)=(V\dotcup E;\mathrm{Vertex},\mathrm{Edge},\Inc,(P_c)_{c\in\cC}).
\]
The unary predicates $\mathrm{Vertex}$ and $\mathrm{Edge}$ identify the two parts of the domain, $\Inc(e,v)$ means that $v$ is an endpoint of $e$, and $P_c$ contains the vertices of color $c$.
Formulas of graph $\MSO$ are sorted: individual variables range over vertices or edges and set variables over sets of either, and formulas are built from equalities, memberships, and the predicates of $\mathcal V_{\cC}$ by Boolean connectives and quantification (the full syntax is recorded in Appendix~\ref{app:interface-tests}). There is no order relation or modular cardinality predicate, and overlapping unary predicates can be encoded as colors. In particular, vertex-set variables and edge-set variables are distinct sorts: existentially quantifying an edge set can express the existence of a path or cycle without making that witness part of the output. For the partial graphs used below, we add constants naming their boundary vertices; these constants do not order the internal vertices or name their output labels.
The target $\psi$ is a sentence over $\mathcal V_{\cC}$. We write $(G,\chi)\models\psi$ for $\mathcal I(G,\chi)\models\psi$. Each satisfying graph is counted once, irrespective of the number of its \emph{witnesses}, the values of existentially quantified variables that make $\psi$ true. The elements of $[n]$ are the \emph{output labels}; distinct edge sets or colorings on $[n]$ are \emph{distinct} outputs.

For nonnegative rational weights $\lambda_c$ and $\beta_{c,d}=\beta_{d,c}$, and for a coloring $\zeta$ of a set $U$ and a set $F\subseteq\binom U2$ of pairs, write $\omega_\zeta(F)=\prod_{\{a,b\}\in F}\beta_{\zeta(a),\zeta(b)}$ for the weight of the edges $F$. Define
\begin{equation*}
W(G,\chi)=\prod_{v\in V}\lambda_{\chi(v)}\cdot\omega_\chi(E), \quad Z_{k,n}(\psi)=\sum_{\substack{V(G)=[n],\ \chi:[n]\to\cC\\ \tw(G)\le k,\ (G,\chi)\models\psi}}W(G,\chi).
\end{equation*}
Absent edges contribute no factor. The symmetric true/false weights $a^{|E(G)|}b^{\binom n2-|E(G)|}$ of weighted model counting reduce to this model.
Therefore one can, for instance, sample from $G(n,p)$ conditioned on $\tw(G)\le k$ and $\psi$ (refer to Corollary~\ref{cor:true-false} for details). 
The inputs are $n,k,\cC,\psi$ and the weights, and $L\ge1$ denotes the total binary encoding length of the weights; complexity bounds assume $n\ge1$.
We parameterize by $\theta=(k,\cC,\psi)$. An algorithm is \emph{uniform} if it receives $\theta$ as part of its input, rather than being designed separately for each $\theta$. Running times count bit operations on exact rationals, and the sampler reads fair random bits; a bound is \emph{fixed-parameter} if it has the form $f(\theta)\operatorname{poly}(n,L)$ for a computable $f$ (see Definition~\ref{def:cost-model}).

\begin{theorem}
\label{thm:main}
There is a uniform algorithm computing $Z_{k,n}(\psi)$ with $f(\theta)O(n)$ scalar entries and $f(\theta)O(n^2)$ arithmetic operations. Its bit time and space are $f(\theta)\operatorname{poly}(n,L)$. If $Z_{k,n}(\psi)>0$, the tables support a sampler outputting each $(G,\chi)$ in the sum defining $Z_{k,n}(\psi)$ with probability $W(G,\chi)/Z_{k,n}(\psi)$, in expected $f(\theta)\operatorname{poly}(n,L)$ bit time per sample.
\end{theorem}

The computable factor $f$ includes all preprocessing. The bound furnished by our finite-type construction is non-elementary. For comparison, even $\MSO$ model checking on a supplied tree admits no running time $g(|\psi|)N^{O(1)}$ with an elementary function $g$, unless $\mathrm P=\mathrm{NP}$~\cite{FrickGrohe2004}, where $N$ is the size of the input tree. Our construction also has non-elementary dependence on $k$, even in Corollary~\ref{cor:partial-k-trees}: its states are $\MSO$ types whose rank must cover a formula expressing treewidth at most $k$. Whether an elementary dependence on $k$ is possible remains open.

Theorem~\ref{thm:main} assumes that the input specifies no edges or nonedges on individual pairs of output labels. Section~\ref{app:evidence-hardness} shows why this assumption matters already for forests.

%% file: sections/03_canonical_decomposition.tex
\section{Canonical descriptions}
\label{sec:selector}

We fix $k$ and construct a unique recursive description of each graph of treewidth at most $k$. 
Section~\ref{sec:structural-output} describes a graph by pieces sharing a separator. 
Section~\ref{sec:candidate-assemblies} defines the assemblies considered by the counting recurrence. Section~\ref{sec:canonical-description} selects the canonical description, and Section~\ref{app:recognition-proof} shows how a logical sentence recognizes it.
\subsection{Boundaried graphs and one-step descriptions}
\label{sec:structural-output}
\label{sec:piece-assembly}

A \emph{boundaried graph} is a graph with a labeled boundary, a designated set of vertices used for gluing~\cite{BodlaenderEtAlMeta2016}.
Let $\Lambda_k$ be a fixed ordered set of $7(k+1)+1$ symbols, from which all boundary labels are chosen.
For ${\bdrylabels}\subseteq \Lambda_k$, a \emph{${\bdrylabels}$-boundaried graph} is a triple $(H,\chi,\iota_{\bdrylabels})$: a graph $H$, a coloring $\chi:V(H)\to\cC$, and an injection $\iota_{\bdrylabels}:{\bdrylabels}\hookrightarrow V(H)$ from a finite set ${\bdrylabels}$ of \emph{boundary labels}.
We write $\iota=\iota_{\bdrylabels}$ if the context makes the set of boundary labels clear.
Its \emph{boundary} is $\partial H=\iota({\bdrylabels})$, its \emph{internal vertex set} is $\interior{H}=V(H)\setminus\partial H$, and its \emph{internal size} is $m=|\interior{H}|$.
For recursive descriptions, internal vertices carry distinct output labels from a finite ordered set, and at the root this set is $[n]$. We use $\min \interior{H}$ to denote the internal vertex with the least output label. Boundary labels identify vertices for gluing and are distinct from output labels. 
The root graph has an empty boundary.

For a vertex set $S\subseteq V(H)$, let $D_1,D_2,\ldots$ be the components of $H-S$, possibly none. Set aside the \emph{local edges} $F_S=E(H[S])$ and form one \emph{piece} $H_i=H[D_i\cup S]-F_S$ per component; every edge of $H$ lies in $F_S$ or in exactly one piece. A piece keeps as its boundary the whole separator and the old boundary vertices in its component, i.e., $\partial H_i=S\cup(\partial H\cap D_i)$.

To label the pieces, assume $|S\setminus\partial H|\le|\Lambda_k\setminus{\bdrylabels}|$. Let ${\oldseplabels}=\iota^{-1}(S)$ be the old separator labels and ${\separatorinternal}=S\setminus\partial H$ the internal separator vertices. 
Old boundary vertices keep their labels.
The vertices of ${\separatorinternal}$ receive a set ${\newlabels}\subseteq\Lambda_k\setminus{\bdrylabels}$ of \emph{new boundary labels} through a bijection $\eta:{\newlabels}\to{\separatorinternal}$, called the \emph{label assignment}. 
The extended boundary map is $\iota^+=\iota\cup\eta$ on ${\bdrylabels}\cup{\newlabels}$. 
The \emph{separator labels} are ${\seplabels}={\oldseplabels}\dotcup{\newlabels}$, with image $S$. 
Piece $i$ inherits the labels ${\inheritedlabels}_i=\iota^{-1}(D_i)$ and has label set ${\bdrylabels}_i={\seplabels}\dotcup{\inheritedlabels}_i$, with boundary map $\iota_i=\iota^+|_{{\bdrylabels}_i}$.
The local edges are recorded by their \emph{label pattern} ${\labelpattern}\subseteq\binom{{\seplabels}}2$: a pair belongs to ${\labelpattern}$ exactly when its images form an edge of $F_S$. Thus $F_S=\iota^+({\labelpattern})$, where the map is applied to each endpoint pair.
Figure~\ref{fig:decomposition-description} illustrates the construction. Table~\ref{tab:notation} in Appendix~\ref{app:notation} collects this notation and the table indices from Section~\ref{sec:tables}.

A \emph{one-step description} records the separator labels ${\seplabels}$ with their colors, the label assignment $\eta$, the label pattern ${\labelpattern}$, and the ordered labeled pieces.
Its key property is that it reconstructs $H$, and the weight of $H$ splits according to the pieces and the local edges.
Define the partial weight of $H$ as
\begin{equation}
\label{eq:partial-weight}
W_{\bdrylabels}(H,\chi)=\prod_{v\in \interior{H}}\lambda_{\chi(v)}\cdot\omega_\chi(E(H)),
\end{equation}
which includes all edge factors and only internal-vertex factors. This charges each factor exactly once in a description: a local edge belongs to no piece and is restored once, and a boundary vertex is charged only at the step where it becomes internal.

\begin{lemma}
\label{lem:reconstruction}
Let a one-step description of $(H,\chi,\iota)$ have separator $S$, label assignment $\eta:{\newlabels}\to {\separatorinternal}$ with ${\separatorinternal}=S\setminus\partial H$, and pieces $H_1,\ldots,H_p$ with label sets ${\bdrylabels}_1,\ldots,{\bdrylabels}_p$.
\begin{enumerate}[label=(\roman*),leftmargin=*,itemsep=1pt,topsep=2pt]
\item \emph{Glue} the pieces by identifying the vertices that carry a common label, which gives the boundary map $\iota^+$ on ${\bdrylabels}\cup {\newlabels}$; add the local edges $\iota^+({\labelpattern})$; and \emph{forget} ${\newlabels}$ by restricting the boundary map to ${\bdrylabels}$. The result is $(H,\chi,\iota)$, output labels included. If $p=0$, start instead from the edgeless graph on $S$, with one vertex for each old label in ${\seplabels}$ and the vertices $\eta({\newlabels})$, colored as recorded.
\item The weight splits as $W_{\bdrylabels}(H,\chi)=\omega_\chi(F_S)\prod_{v\in {\separatorinternal}}\lambda_{\chi(v)}\prod_{i=1}^p W_{{\bdrylabels}_i}(H_i,\chi)$.
\end{enumerate}
\end{lemma}
\begin{proof}
\label{app:reconstruction-proof}
Use $S$, ${\separatorinternal}$, ${\newlabels}$, $\eta$, $F_S$, and $H_1,\ldots,H_p$ from the statement, and put $\iota^+=\iota\cup\eta$. The edge weight $\omega_\chi$ and partial weight $W_{\bdrylabels}$ are those of Section~\ref{sec:model} and~\eqref{eq:partial-weight}.

\emph{Edge partition.} An edge not inside $S$ has an endpoint in some $D_i$. Distinct components of $H-S$ are not joined by edges, so its other endpoint lies in $D_i\cup S$, and the edge belongs to $H_i$ and to no other piece. An edge inside $S$ belongs to $F_S$ and is removed from every piece. Each $H_i$ is a subgraph of $H$, which gives the width bound.

\emph{Reconstruction.} After gluing, the vertex set is $S\cup D_1\cup\cdots\cup D_p=V(H)$. By the edge partition, the pieces have pairwise disjoint edge sets and no edge inside $S$, so gluing neither duplicates nor adds an edge, and colors agree on $S$. The glued graph is therefore $H-F_S$, and adding $F_S$ restores $H$. Every old boundary vertex outside $S$ lies in some $D_i$, so the label set after gluing is ${\seplabels}\cup\bigcup_i\iota^{-1}(D_i)={\bdrylabels}\cup {\newlabels}$, with map $\iota^+$. Forgetting ${\newlabels}$ restricts this map to $\iota$, restoring the original boundary $\partial H$. If $p=0$, then $V(H)=S$ and the same computation applies to the edgeless graph on $S$ with coloring $\chi|_S$.

\emph{Weight factorization.} Each vertex of $\interior{H}\setminus S$ is internal in exactly one piece and is charged there. Each vertex of ${\separatorinternal}$ is a boundary vertex in every piece and is charged once by the product over ${\separatorinternal}$ on the right side. Old boundary vertices are charged by no term on either side. By the edge partition, every edge factor appears in exactly one of $\omega_\chi(F_S)$ and the piece weights, so every factor on both sides is accounted for. If $p=0$, the products over pieces are empty and the identity still holds.
The resulting identity is
\begin{equation}
\label{eq:ownership}
W_{\bdrylabels}(H,\chi)=\omega_\chi(F_S)
\prod_{v\in {\separatorinternal}}\lambda_{\chi(v)}
\prod_{i=1}^p W_{{\bdrylabels}_i}(H_i,\chi).
\end{equation}
\end{proof}

In particular, the label assignment records which output labels the new internal vertices carry. 
In Section~\ref{sec:tables} it is chosen by the output-label allocation of the parent recurrence. 

\input{figures/decomposition_description}

Once the separator $S$ is fixed, a one-step description still leaves two choices: the new labels naming the internal separator vertices, and the order of the pieces. We fix both by conventions that depend only on $S$, the boundary labels, and the output labels.

\emph{Naming the new vertices.} Recall that the boundary labels come from the fixed ordered pool $\Lambda_k$. 
For the internal separator vertices ${\separatorinternal}=S\setminus\partial H$, take ${\newlabels}=\{s_1<\cdots<s_j\}$ to be the first $j=|{\separatorinternal}|$ labels in $\Lambda_k\setminus {\bdrylabels}$, and assign them by the bijection $\eta:{\newlabels}\to {\separatorinternal}$ that preserves boundary-label order on ${\newlabels}$ and output-label order on ${\separatorinternal}$.
When $j>0$, $\eta(s_1)=\min {\separatorinternal}$. 

\emph{Ordering the pieces.} Repeatedly choose an \emph{anchor vertex} among the unlisted components of $H-S$. If an old boundary vertex remains, take $\iota(a)$ for the least label $a\in {\bdrylabels}$ whose vertex remains. Otherwise take the remaining internal vertex with least output label. List its component's piece next. Each anchor belongs to one component, so this fixes the order even for isomorphic pieces.

With both conventions, $H$ and $S$ determine a unique one-step description, which we call the \emph{description of $H$ along $S$}. 
In Figure~\ref{fig:decomposition-description}, along $S=\{1,4,5\}$ the new labels $s_1,s_2,s_3$ go to $1,4,5$, and the anchors are $u$, $v$, and $6$.

\subsection{Candidate assemblies}
\label{sec:candidate-assemblies}
The counting recurrence builds a candidate parent by gluing pieces along their shared separator. 
A \emph{candidate assembly} is a record of the same form as a one-step description.
Given a set of boundary labels ${\bdrylabels}\subseteq \Lambda_k$, it consists of
\begin{itemize}[leftmargin=*,itemsep=0pt,topsep=2pt]
\item separator labels ${\seplabels}={\oldseplabels}\dotcup {\newlabels}$ with prescribed colors, where ${\oldseplabels}\subseteq {\bdrylabels}$ are old labels and ${\newlabels}\subseteq\Lambda_k\setminus {\bdrylabels}$ are new ones;
\item a label assignment $\eta$ of ${\newlabels}$ to distinct output-labeled vertices;
\item a label pattern ${\labelpattern}\subseteq\binom{{\seplabels}}{2}$; and
\item an ordered list of pieces, where piece $i$ carries the labels ${\seplabels}$ and its share ${\inheritedlabels}_i$ of the remaining old labels, the ${\inheritedlabels}_i$ partitioning ${\bdrylabels}\setminus {\oldseplabels}$ (empty parts allowed).
\end{itemize}
Each piece must satisfy explicitly what a piece of Section~\ref{sec:piece-assembly} satisfies automatically: it agrees with the prescribed colors, each label $s\in {\newlabels}$ sits on the vertex $\eta(s)$, it has no edge inside the separator, and deleting the separator leaves a nonempty connected graph.
The allocated output labels outside the separator are pairwise disjoint across pieces and disjoint from those on the separator.
Reconstructing as in Lemma~\ref{lem:reconstruction} gives the boundary map $\iota^+$ on ${\bdrylabels}\cup {\newlabels}$, the \emph{separator} $S=\iota^+({\seplabels})$ of the assembly, and its \emph{parent} $H$.

A graph, however, has a description along many separators, and each is a candidate assembly with that graph as its candidate parent, e.g., the parent of Figure~\ref{fig:decomposition-description} also arises by gluing along $\{1,2,3\}$. Ranging over all assemblies would therefore count a graph once per such separator. We therefore fix one \emph{canonical} separator per graph and show how to recognize it on the candidate parent.

\subsection{The canonical description}
\label{sec:canonical-description}
\label{sec:assembly-choices}
\label{sec:feasible-partitions}
We now choose the separator and establish the boundary and progress bounds needed by the recursion.

Let $(H,\chi,\iota)$ be a ${\bdrylabels}$-boundaried graph with $\tw(H)\le k$, $|{\bdrylabels}|\le6(k+1)$, and $m>0$. 
A partition $P=({\oldseplabels},{\leftlabels},{\rightlabels})$ of ${\bdrylabels}$, with empty parts allowed, is \emph{eligible} if $|{\oldseplabels}|\le k+1$ and $|{\leftlabels}|,|{\rightlabels}|\le\lfloor2|{\bdrylabels}|/3\rfloor$. 
It is \emph{feasible} in $H$ if some set $Y\subseteq \interior{H}$ with $|Y|\le(k+1)-|{\oldseplabels}|$ meets every path from $\iota({\leftlabels})$ to $\iota({\rightlabels})$ in $H-\iota({\oldseplabels})$; such a $Y$ is an \emph{internal separator} for $P$. These conditions also define feasibility for candidate parents of arbitrary width.
The subscripts $\mathrm S,\mathrm L,\mathrm R$ indicate the separator, left, and right parts of the old boundary. 

By a balanced-separator argument~\cite[Lemmas~2.1 and 2.2]{BodlaenderEtAl2016}, we can always find an eligible feasible partition of the old boundary as follows.
The proof is in Appendix~\ref{app:canonical-choice}.

\begin{lemma}
\label{lem:balanced}
If $\tw(H)\le k$, then an eligible feasible partition of ${\bdrylabels}$ exists in $H$.
\end{lemma}

Order eligible partitions first by $|{\oldseplabels}|$, then lexicographically by the word recording each label's part in boundary-label order, using the role codes $\mathrm L<\mathrm R<\mathrm S$.
This order is arbitrary but fixed.
Let $P_\star=({\oldseplabels[,\star]},{\leftlabels[,\star]},{\rightlabels[,\star]})$ be the first feasible one. 
The choice among minimum internal separators uses reachability rather than an order on internal vertices.

\begin{definition}[Farthest minimum separator]
\label{def:vertex-separators}
Let $T_1,T_2$ be disjoint vertex sets of a finite graph $G$. A terminal-disjoint $T_1$--$T_2$ separator is a set $Y\subseteq V(G)\setminus(T_1\cup T_2)$ that meets every path with one endpoint in each terminal set. Its $T_1$-reachable side is
\[
L_Y=\{v\in V(G)\setminus Y:\text{a path in }G-Y\text{ joins }T_1\text{ to }v\}.
\]
Paths of length zero are allowed, so this side contains $T_1$ and is empty when $T_1=\varnothing$. A minimum separator has minimum cardinality among all terminal-disjoint $T_1$--$T_2$ separators. A farthest minimum separator from $T_1$ is a minimum separator $Y$ for which $L_Z\subseteq L_Y$ for every minimum separator $Z$.
\end{definition}

\begin{lemma}
\label{lem:canonical}
Let $T_1,T_2$ be disjoint vertex sets of a finite graph $G$, and suppose that a $T_1$--$T_2$ separator disjoint from $T_1\cup T_2$ exists. Then there is exactly one farthest minimum separator from $T_1$ in the sense of Definition~\ref{def:vertex-separators}.
\end{lemma}

The uncrossing argument underlying important separators~\cite{Marx2006} shows that reachable sides of minimum separators are closed under union. The finite family of such sides therefore has a greatest member; its external neighborhood is the unique associated minimum separator. Appendix~\ref{app:canonical-separator} gives the full proof, including empty terminal sets.

For a feasible $P$, apply Definition~\ref{def:vertex-separators} in $H-\iota({\oldseplabels})$ with terminal sets $\iota({\leftlabels})$ and $\iota({\rightlabels})$. Let $Y_P$ be the resulting farthest minimum separator, which is unique by Lemma~\ref{lem:canonical}. Since the remaining old boundary vertices are exactly the terminals, $Y_P\subseteq\interior{H}$.

With $x_\star=\min \interior{H}$ and $Y_\star=Y_{P_\star}$, the \emph{canonical separator} is $S_\star(H,{\bdrylabels})=\iota({\oldseplabels[,\star]})\cup Y_\star\cup\{x_\star\}$, and the \emph{canonical description} of $H$ is its description along $S_\star$. In Figure~\ref{fig:decomposition-description}, $P_\star=(\varnothing,\{r\},\{d\})$, $Y_\star=\{4,5\}$ (its reachable side $\{u,1,2,3\}$ contains those of the other minimum separators $\{2,3\}$, $\{2,5\}$, and $\{3,4\}$), $x_\star=1$, and $S_\star=\{1,4,5\}$. For $|{\bdrylabels}|\le1$, eligibility forces ${\leftlabels}={\rightlabels}=\varnothing$, so $P_\star=({\bdrylabels},\varnothing,\varnothing)$, $Y_\star=\varnothing$, and $S_\star=\iota({\bdrylabels})\cup\{x_\star\}$.
In particular, the first separator at the root is the vertex with label $1$.
The following bounds keep each child boundary small and ensure that the total number of internal vertices decreases.

\begin{proposition}
\label{prop:canonical-existence}
The canonical separator $S_\star(H,{\bdrylabels})$ is well defined. Its canonical description has $\eta(s_1)=x_\star$ and separator labels ${\seplabels}={\oldseplabels[,\star]}\dotcup {\newlabels}$, with $j=|{\newlabels}|$, and its pieces, with inherited labels ${\inheritedlabels}_i=\iota^{-1}(D_i)$, label sets ${\bdrylabels}_i={\seplabels}\dotcup {\inheritedlabels}_i$, and internal sizes $m_i=|D_i\setminus\partial H|$, satisfy
\begin{equation}
\label{eq:canonical-bounds}
\tw(H_i)\le k,\qquad |S_\star|\le k+2,\qquad
|{\inheritedlabels}_i|\le\lfloor2|{\bdrylabels}|/3\rfloor,\qquad
|{\bdrylabels}_i|\le6(k+1),\qquad \sum_i m_i=m-j<m.
\end{equation}
\end{proposition}
\begin{proof}
Lemma~\ref{lem:balanced} gives the first feasible partition $P_\star$. Lemma~\ref{lem:canonical} applied to $H-\iota({\oldseplabels[,\star]})$ fixes $Y_\star$ uniquely. Feasibility bounds its size by $(k+1)-|{\oldseplabels[,\star]}|$, so $|S_\star|\le k+2$. Since $x_\star$ is internal and belongs to $S_\star$, $j=|S_\star\setminus\partial H|\ge1$.

No component of $H-S_\star$ can meet both $\iota({\leftlabels[,\star]})$ and $\iota({\rightlabels[,\star]})$: a path inside such a component would avoid the separator between those terminal sets. Every surviving old boundary vertex belongs to one of these two sets, hence
\[
|{\inheritedlabels}_i|\le\max\{|{\leftlabels[,\star]}|,|{\rightlabels[,\star]}|\}
\le\lfloor2|{\bdrylabels}|/3\rfloor.
\]
There are enough unused labels because $|{\bdrylabels}|+j\le6(k+1)+(k+2)=|\Lambda_k|$. Each piece keeps the separator and its inherited old boundary vertices, so
\[
|{\bdrylabels}_i|=|S_\star|+|{\inheritedlabels}_i|
\le(k+2)+4(k+1)\le6(k+1).
\]
Its treewidth is at most $k$ because it is a subgraph of $H$. The internal vertices outside $S_\star$ are partitioned among the pieces, giving $\sum_i m_i=m-j<m$. Thus the boundary bound is preserved at every recursive step, and adding $x_\star$ guarantees progress even when $Y_\star$ is empty.

The prescribed new labels, increasing label assignment, and anchor order fix the description uniquely. Since $x_\star$ is the least internal vertex of $H$ and lies on the separator, the increasing assignment sends $s_1$ to $x_\star$.
\end{proof}

Applying the one-step description recursively gives the following object.

\begin{definition}[Canonical recursive description]
\label{def:canonical-recursive}
Let $(H,\chi,\iota)$ be a colored ${\bdrylabels}$-boundaried graph with $\tw(H)\le k$ and $|{\bdrylabels}|\le6(k+1)$. If $m=0$, its \emph{canonical recursive description} is a leaf recording the boundary colors and the label pattern of the edges of $H$. If $m>0$, it is the rooted tree whose root records the canonical description of $H$ (Section~\ref{sec:canonical-description}) and whose children, listed in anchor order, are the canonical recursive descriptions of its pieces.
\end{definition}

By~\eqref{eq:canonical-bounds}, every piece again has treewidth at most $k$, at most $6(k+1)$ boundary labels, and fewer internal vertices than $H$. Induction on $m$ therefore shows that every graph in the hypothesis of the definition has exactly one canonical recursive description.

\subsection{Recognizing the canonical description}
\label{app:recognition-proof}
Once the naming and ordering conventions of Section~\ref{sec:structural-output} are fixed, an assembly is canonical exactly when its separator is $S_\star(H,{\bdrylabels})$. We test this equality on the candidate parent while its new boundary names are still available.
Write $\mathcal I(H,\chi,\iota_{\bdrylabels})$ for the incidence structure over $\mathcal V_{\cC,{\bdrylabels}}=\mathcal V_{\cC}\cup\{c_b:b\in {\bdrylabels}\}$, with $c_b$ interpreted as $\iota_{\bdrylabels}(b)$.

\begin{proposition}
\label{prop:separator-recognition}
From $k$, one can compute $\MSO$ sentences $\Phi_{{\bdrylabels},{\oldseplabels},{\newlabels}}$ over $\mathcal V_{\cC,{\bdrylabels}\cup {\newlabels}}$ for all ${\bdrylabels}\subseteq\Lambda_k$, ${\oldseplabels}\subseteq {\bdrylabels}$, and nonempty ${\newlabels}\subseteq\Lambda_k\setminus {\bdrylabels}$. Consider a candidate assembly with these labels and parent $(H,\chi,\iota)$, where $\tw(H)\le k$ and $|{\bdrylabels}|\le6(k+1)$. Assume that ${\newlabels}=\{s_1<\cdots<s_j\}$, that the assembly follows the naming and ordering conventions of Section~\ref{sec:structural-output}, and that $\iota^+(s_1)=\min\interior{H}$. Then $\mathcal I(H,\chi,\iota^+)\models\Phi_{{\bdrylabels},{\oldseplabels},{\newlabels}}$ if and only if the assembly is the canonical description of $H$.
\end{proposition}
\begin{proof}[Proof sketch]
The eligible partitions of the old boundary form a finite ordered list. For each partition $P$, an $\MSO$ formula can test feasibility by asking whether deleting its old separator vertices and a bounded set of internal vertices separates its two terminal sets. This identifies the first feasible partition $P_\star$. Among its minimum internal separators, Lemma~\ref{lem:canonical} singles out $Y_\star$ by its reachable side from the left terminals. This side contains the reachable side of every minimum separator, a condition expressible in $\MSO$ by reachability after deletion.

The sentence checks that the proposed old separator labels are ${\oldseplabels[,\star]}$. For the internal part, let $x_\star=\iota^+(s_1)$ and $U=\iota^+({\newlabels})$. The recurrence assigns $s_1$ to the internal vertex with the least output label (Section~\ref{sec:parent-recurrence}). Since $x_\star\in U$, the condition $U=Y_\star\cup\{x_\star\}$ holds exactly when $Y_\star$ is $U$ or $U\setminus\{x_\star\}$. Both sets are specified by boundary names.

Together these checks identify precisely $S_\star$. Once the separator is fixed, the components of $H-S_\star$ determine the pieces, and $E(H[S_\star])$ determines the edges to restore. The prescribed label assignment and anchor order therefore give exactly the canonical description, including the case with no pieces. The full proof, including the construction of the sentence from $k$, appears in \hyperref[app:recognition-formulas]{Appendix~\ref*{app:interface-tests}}.
\end{proof}

Proposition~\ref{prop:separator-recognition} checks a candidate separator inside a parent of treewidth at most $k$. A candidate parent can have larger width, so the recurrence also tests the width of each candidate parent. 
It is known that $\MSO$ can express bounded treewidth~\cite{Courcelle1990}, and in the next section we combine this with Proposition~\ref{prop:separator-recognition} to recognize canonical assemblies in the recurrence.

%% file: figures/decomposition_description.tex
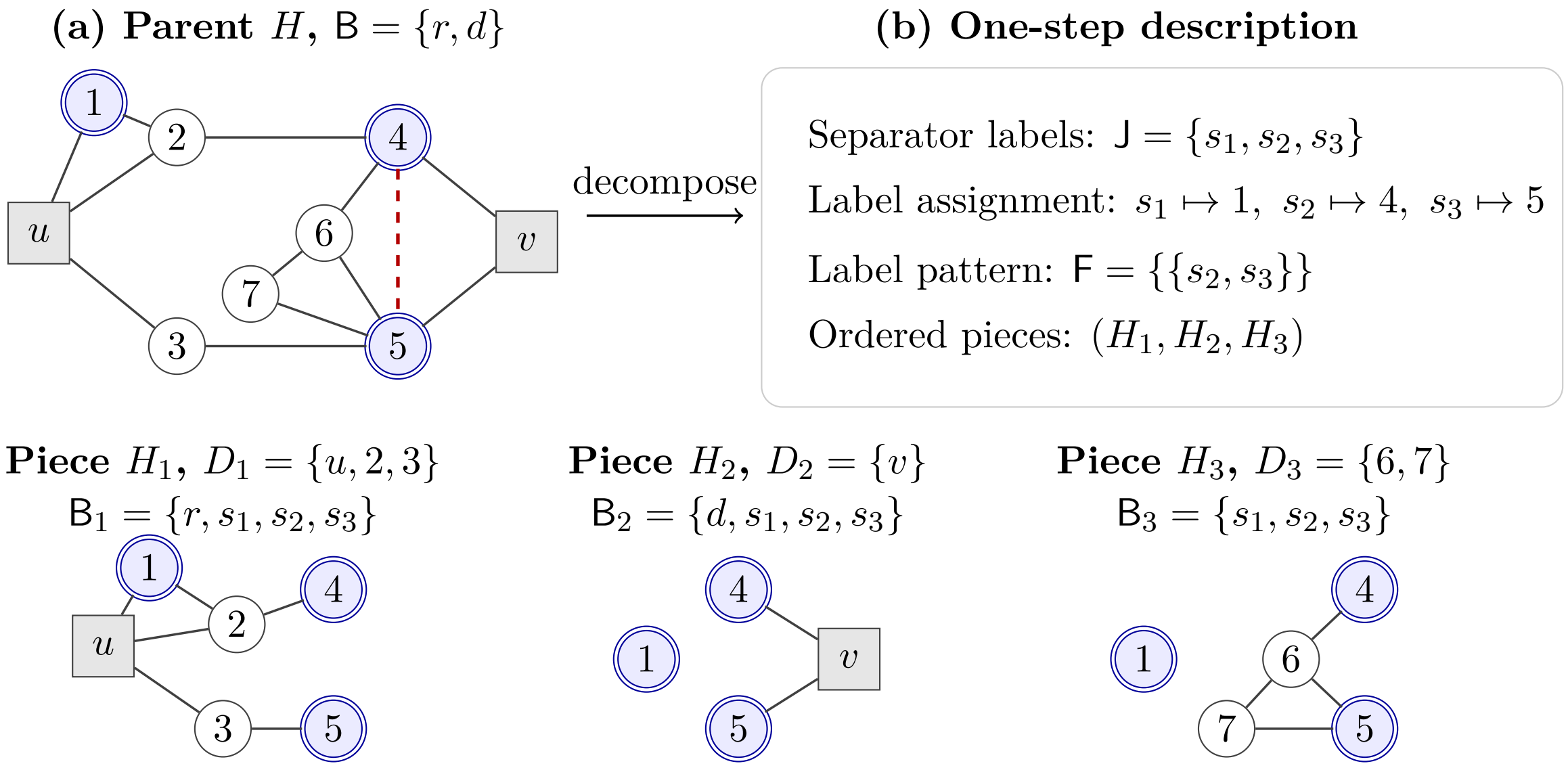
\begin{figure}[tbp]
\centering
\begin{tikzpicture}[x=.9cm,y=.85cm,font=\normalsize,
  vertex/.style={circle,draw=black!75,fill=white,minimum size=5.5mm,inner sep=1pt},
  old/.style={rectangle,draw=black!75,fill=black!10,minimum size=6mm,inner sep=1pt},
  shared/.style={circle,double,double distance=.8pt,draw=blue!60!black,fill=blue!8,minimum size=6mm,inner sep=1pt},
  edge/.style={draw=black!75,line width=.65pt},
  local edge/.style={draw=red!70!black,dashed,line width=1pt},
  heading/.style={font=\normalsize\bfseries},
  record/.style={anchor=west,font=\normalsize}]

\node[heading] at (2.9,8.25) {(a) Parent $H$, ${\bdrylabels}=\{r,d\}$};
\node[old] (pu) at (.3,5.9) {$u$};
\node[shared] (p1) at (.9,7.4) {$1$};
\node[vertex] (p2) at (1.8,7.0) {$2$};
\node[vertex] (p3) at (1.8,4.6) {$3$};
\node[shared] (p4) at (4.2,7.0) {$4$};
\node[shared] (p5) at (4.2,4.6) {$5$};
\node[vertex] (p6) at (3.4,5.9) {$6$};
\node[vertex] (p7) at (2.6,5.2) {$7$};
\node[old] (pv) at (5.6,5.8) {$v$};
\foreach \u/\v in {pu/p1,pu/p2,pu/p3,p1/p2,p2/p4,p3/p5,p4/pv,p5/pv,p4/p6,p5/p6,p6/p7,p5/p7}
  \draw[edge] (\u) -- (\v);
\draw[local edge] (p4) -- (p5);

\draw[->,line width=.7pt] (6.25,6.1) -- node[above,font=\normalsize] {decompose} (7.95,6.1);

\node[heading] at (12,8.25) {(b) One-step description};
\draw[black!20,rounded corners=2mm] (8.15,3.9) rectangle (16.85,7.8);
\node[record] at (8.5,7.) {Separator labels: ${\seplabels}=\{s_1,s_2,s_3\}$};
\node[record] at (8.5,6.25) {Label assignment: $s_1\mapsto1,\ s_2\mapsto4,\ s_3\mapsto5$};
\node[record] at (8.5,5.45) {Label pattern: ${\labelpattern}=\{\{s_2,s_3\}\}$};
\node[record] at (8.5,4.7) {Ordered pieces: $(H_1,H_2,H_3)$};

\node[heading] at (2.3,3.25) {Piece $H_1$, $D_1=\{u,2,3\}$};
\node[font=\normalsize] at (2.3,2.65) {${\bdrylabels}_1=\{r,s_1,s_2,s_3\}$};
\begin{scope}[shift={(1.0,0)}]
  \node[old] (a0) at (0,1.15) {$u$};
  \node[shared] (a1) at (.5,2.05) {$1$};
  \node[vertex] (a2) at (1.45,1.4) {$2$};
  \node[vertex] (a3) at (1.3,.2) {$3$};
  \node[shared] (a4) at (2.5,1.8) {$4$};
  \node[shared] (a5) at (2.5,.2) {$5$};
  \foreach \u/\v in {a0/a1,a0/a2,a0/a3,a1/a2,a2/a4,a3/a5}
    \draw[edge] (\u) -- (\v);
\end{scope}

\node[heading] at (8,3.25) {Piece $H_2$, $D_2=\{v\}$};
\node[font=\normalsize] at (8,2.65) {${\bdrylabels}_2=\{d,s_1,s_2,s_3\}$};
\begin{scope}[shift={(6.9,0)}]
  \node[shared] (b1) at (0,1.0) {$1$};
  \node[shared] (b4) at (1.0,1.8) {$4$};
  \node[shared] (b5) at (1.0,.2) {$5$};
  \node[old] (bv) at (2.2,1.0) {$v$};
  \foreach \u/\v in {bv/b4,bv/b5}
    \draw[edge] (\u) -- (\v);
\end{scope}

\node[heading] at (13.5,3.25) {Piece $H_3$, $D_3=\{6,7\}$};
\node[font=\normalsize] at (13.5,2.65) {${\bdrylabels}_3=\{s_1,s_2,s_3\}$};
\begin{scope}[shift={(12.3,0)}]
  \node[shared] (c1) at (0,1.0) {$1$};
  \node[shared] (c4) at (2.4,1.8) {$4$};
  \node[shared] (c5) at (2.4,.2) {$5$};
  \node[vertex] (c6) at (1.6,1.0) {$6$};
  \node[vertex] (c7) at (.9,.2) {$7$};
  \foreach \u/\v in {c4/c6,c5/c6,c6/c7,c5/c7}
    \draw[edge] (\u) -- (\v);
\end{scope}
\end{tikzpicture}
\caption{The running example: a one-color parent of treewidth $2$ and its one-step description along the canonical separator $S=\{1,4,5\}$. Old labels $r<d$ sit on the square vertices $u,v$; this order makes $(\varnothing,\{r\},\{d\})$ the first eligible partition and lists the piece of $u$ before that of $v$. Each piece $H_i$ contains its component $D_i$ and all of $S$, with the edges inside $S$ removed and isolated separator copies retained. The double circles carry the new boundary labels $s_1,s_2,s_3$; the dashed edge is the local edge $\iota^+(\{s_2,s_3\})=\{4,5\}$.}
\label{fig:decomposition-description}
\end{figure}

%% file: sections/04_counting_algorithm.tex
\section{The counting algorithm}
\label{sec:tables}

This section counts the canonical descriptions of Section~\ref{sec:selector} with a dynamic program over two tables. The \emph{graph table} $\Gtab$ stores total partial weights of boundaried graphs, including parents and their pieces. Each piece has fewer internal vertices than its parent, so the required graph entries have already been computed. The \emph{collection table} $\Utab$ stores total partial weights of \emph{collections}: graphs formed by gluing pieces along their shared separator. Its recurrence adds one piece at a time, allowing a parent to have an unbounded number of pieces.
Figure~\ref{fig:counting-transition} follows one contribution through both tables. The pieces have $2$, $0$, and $2$ internal vertices, so their collection has internal vertex set $\{2,3,6,7\}$. After the parent transition, the three separator vertices are internal as well. At each internal size the algorithm fills $\Gtab$ before $\Utab$, so a completed graph is available as a piece whenever it passes the piece filter.

\input{figures/counting_transition}

\subsection{States and tests}
\label{sec:states}
\label{sec:interfaces}

The recurrences use three operations on boundaried graphs. \emph{Gluing} identifies the vertices that carry common boundary labels, after the operands have been given disjoint vertex sets outside their common boundary; it is defined only when the colors agree at identified vertices and no edge belongs to both operands. \emph{Adding an edge} joins two distinct, nonadjacent boundary vertices. \emph{Forgetting} a label removes it from the boundary map and retains its vertex. All boundary labels remain in $\Lambda_k$.

The recurrences also use the following tests. On a ${\bdrylabels}$-boundaried graph $H$ and for ${\labelsubset}\subseteq {\bdrylabels}$, the test $\mathrm{NoEdge}_{\labelsubset}$ asserts that $\iota_{\bdrylabels}({\labelsubset})$ spans no edge, and $\mathrm{Piece}_{\labelsubset}$ asserts, in addition, that $H-\iota_{\bdrylabels}({\labelsubset})$ is nonempty and connected. The test $\mathrm{Width}_k$ asserts that $\tw(H)\le k$. The sentence $\Phi_{{\bdrylabels},{\oldseplabels},{\newlabels}}$ is tested on the candidate parent with boundary names ${\bdrylabels}\cup {\newlabels}$, as in Proposition~\ref{prop:separator-recognition}. 
Each of these tests is an $\MSO$ sentence over the vocabulary with constants for the boundary labels. 

To summarize graphs with a finite amount of information, we use \emph{state maps} that assign each boundaried graph a state from a finite set, capturing all relevant properties for the dynamic program.

\begin{definition}[State map]
\label{def:state-interface}
A \emph{state map} assigns to each colored ${\bdrylabels}$-boundaried graph $H$, for ${\bdrylabels}\subseteq\Lambda_k$, a \emph{state} $\structstate_{\bdrylabels}(H)$ in a finite set $\mathcal T_{\bdrylabels}$, such that the following conditions hold.
\begin{enumerate}[label=(\roman*),leftmargin=*]
\item States are invariant under color- and boundary-label-preserving isomorphisms.
\item For each gluing, edge insertion, or forgetting operation that is defined on the input graphs, the input states determine the result state.
\item Graphs with the same state in $\mathcal T_{\bdrylabels}$ have the same boundary colors and adjacency and agree on $\mathrm{Width}_k$ and on $\mathrm{NoEdge}_{\labelsubset}$ and $\mathrm{Piece}_{\labelsubset}$ for every ${\labelsubset}\subseteq {\bdrylabels}$. For ${\oldseplabels}\subseteq {\bdrylabels}$ and nonempty ${\newlabels}\subseteq\Lambda_k\setminus {\bdrylabels}$, graphs with the same state in $\mathcal T_{{\bdrylabels}\cup {\newlabels}}$ agree on $\Phi_{{\bdrylabels},{\oldseplabels},{\newlabels}}$. Graphs with the same state in $\mathcal T_\varnothing$ agree on $\psi$; we write $\operatorname{acc}(\tau)$ for this truth value and call $\tau$ \emph{accepting} when it is true.
\end{enumerate}
The sizes of the sets $\mathcal T_{\bdrylabels}$ have computable bounds depending only on $\theta$.
\end{definition}

We write $\glue_{\labelsubset}(\tau_1,\tau_2)$, $\add_{{\labelpattern}}(\tau)$, and $\forget_{\newlabels}(\tau)$ for the induced operations on states, which glue along the common labels ${\labelsubset}$, insert the edges named by a label pattern ${\labelpattern}$, and forget the labels in ${\newlabels}$. These operations are well defined by~(ii); the first two are defined only when the corresponding graph operation is, which by~(iii) depends only on the input states. We write $\tau\models\varphi$ when the graphs of state $\tau$ satisfy a listed test $\varphi$. 
We will revisit the construction of the state map and its operations in Proposition~\ref{prop:compiled-interface}.

\subsection{The two tables}
\label{sec:table-semantics}
\label{app:label-symmetry}
\label{app:label-conventions}

Fix vertex symbols $v_b$ ($b\in\Lambda_k$) disjoint from output labels, and write $V_{\labelsubset}=\{v_b:b\in\labelsubset\}$ for a boundary-label set $\labelsubset$. An entry of internal size $m$ sums the partial weight~\eqref{eq:partial-weight} over edge sets and internal colorings on a fixed vertex set $V_{\bdrylabels}\dotcup[m]$, with boundary map $b\mapsto v_b$. Boundary colors are prescribed by $\chi_{\bdrylabels}:\bdrylabels\to\cC$. We suppress $\chi_{\bdrylabels}$ in graph-table notation, since the state determines these colors (Definition~\ref{def:state-interface}(iii)); $\chi_{\bdrylabels}$ always denotes the coloring recorded by $\tau$. The following transport lets one entry serve every actual internal label set of size $m$.

\begin{definition}[Increasing transport]
\label{def:increasing-transport}
For finite sets $\actuallabels,\actuallabels'$ of output labels of equal size, the \emph{increasing transport} from $\actuallabels$ to $\actuallabels'$ is the unique order-preserving bijection $\actuallabels\to\actuallabels'$. Applied to a boundaried graph whose internal vertices form $\actuallabels$, it renames each internal vertex by this bijection, fixes every boundary vertex, and carries colors and edges along.
\end{definition}

\begin{lemma}
\label{lem:label-symmetry}
A bijection between two internal output-label sets of equal size, extended by the identity on the boundary vertices, preserves partial weights, treewidth, and the truth of logical sentences over $\mathcal V_{\cC,{\bdrylabels}}$. It gives a bijection between the corresponding classes of colored ${\bdrylabels}$-boundaried graphs.
\end{lemma}
\begin{proof}[Proof of Lemma~\ref{lem:label-symmetry}]
Transport colors and the two endpoints of each edge through the bijection. This is an isomorphism fixing each boundary vertex $\iota_{\bdrylabels}(b)$, $b\in {\bdrylabels}$, and induces an isomorphism of the incidence structures with their boundary constants. Every factor in \eqref{eq:partial-weight} is preserved. The inverse map reverses the transport.
\end{proof}

The state is invariant under the same bijections by Definition~\ref{def:state-interface}. Thus a table entry can use any internal label set of the prescribed size. Increasing transports (Definition~\ref{def:increasing-transport}) additionally preserve least-label choices; arbitrary relabelings may change the recursive description, but preserve its total table weight.

For $|{\bdrylabels}|\le6(k+1)$, $m\ge0$, and $\tau\in\mathcal T_{\bdrylabels}$, the \emph{graph table} is
\[
\Gtab_{\bdrylabels}(m,\tau)=
\sum_{\substack{H:\ |\interior{H}|=m,\ \tw(H)\le k, \structstate_{\bdrylabels}(H)=\tau}} W_{\bdrylabels}(H).
\]
The sentence $\psi$ is tested only at the root. At $m=0$, the graph consists of the boundary vertices alone and is determined by a label pattern ${\labelpattern}\subseteq\binom {\bdrylabels}2$, which specifies the edges $\{\iota_{\bdrylabels}(a),\iota_{\bdrylabels}(b)\}$ for $\{a,b\}\in{\labelpattern}$. In the stored representation this graph has vertex set $V_{\bdrylabels}$ and edge set $\{\{v_a,v_b\}:\{a,b\}\in\labelpattern\}$. Writing $H_{{\bdrylabels},{\labelpattern}}$ for it, the base entries are
\begin{equation}
\label{eq:G-base}
\Gtab_{\bdrylabels}(0,\tau)=
\sum_{\substack{{\labelpattern}\subseteq\binom {\bdrylabels}2:\ \tw(H_{{\bdrylabels},{\labelpattern}})\le k,\ \structstate_{\bdrylabels}(H_{{\bdrylabels},{\labelpattern}})=\tau}}
\omega_{\chi_{\bdrylabels}}({\labelpattern}).
\end{equation}

The \emph{collection table} is indexed by a \emph{separator context} $\gamma=({\bdrylabels},{\oldseplabels},{\newlabels},{\labelcolor})$. It specifies the parent's boundary labels ${\bdrylabels}$, with $|{\bdrylabels}|\le6(k+1)$; the old separator labels ${\oldseplabels}\subseteq{\bdrylabels}$; the first $j\ge1$ unused labels ${\newlabels}=\{s_1<\cdots<s_j\}\subseteq\Lambda_k\setminus{\bdrylabels}$; and an expanded label coloring ${\labelcolor}:{\bdrylabels}\cup{\newlabels}\to\cC$. The separator-label set ${\seplabels}={\oldseplabels}\dotcup{\newlabels}$ is derived from the context and must satisfy $|{\seplabels}|\le k+2$. On a collection, ${\labelcolor}$ prescribes the color $\chi(\iota(b))={\labelcolor}(b)$ of each available boundary label $b$.

A \emph{collection} with \emph{inherited labels} ${\inheritedlabels}\subseteq{\bdrylabels}\setminus{\oldseplabels}$ is a colored $({\seplabels}\cup{\inheritedlabels})$-boundaried graph $K$, with boundary colors prescribed by ${\labelcolor}$, such that $S=\iota({\seplabels})$ spans no edge and every component $D$ of $K-S$ satisfies $|D\cap\iota({\inheritedlabels})|\le\lfloor2|{\bdrylabels}|/3\rfloor$ and $\tw\bigl(K[D\cup S]\bigr)\le k$.
These bounds follow from~\eqref{eq:canonical-bounds} for every canonical description. In the other direction, each $K[D\cup S]$ satisfying the collection conditions is an admissible piece for a candidate assembly in context $\gamma$. The collection itself may have treewidth greater than $k$, as in Example~\ref{ex:saturation}. The parent transition tests the completed graph for width and for the canonical separator.
For $m\ge0$ and a state $\tau\in\mathcal T_{{\seplabels}\cup {\inheritedlabels}}$ of $({\seplabels}\cup {\inheritedlabels})$-boundaried graphs, the entry $\Utab_\gamma({\inheritedlabels},m,\tau)$ is the sum of $W_{{\seplabels}\cup {\inheritedlabels}}(K)$ over all collections $K$ with $m$ internal vertices and state $\tau$. These collections are stored on $V_{\seplabels\cup\inheritedlabels}\dotcup[m]$, with boundary map $b\mapsto v_b$ and boundary colors $\chi(v_b)=\labelcolor(b)$. Increasing transport gives their interpretations on any actual internal label set. At the root the boundary is empty, $m=n$, and the output vertex set is $[n]$.

\subsection{The recurrences}
\label{sec:anchored-recurrence}
\label{sec:parent-recurrence}
\label{app:worked-example}

We first build collections one piece at a time and then complete them to parents. Fix a separator context $\gamma$. Pieces with inherited labels ${\inheritedlabels}$ are counted by graph-table entries whose graphs have no edge inside $S$ and become nonempty and connected upon deleting $S$, with ${\inheritedlabels}$ satisfying its size bound. The first two conditions are $\mathrm{Piece}_{{\seplabels}}$, so the pieces are counted by the filtered value
\begin{equation}
\label{eq:piece-filter}
\Ptab_\gamma({\inheritedlabels},m,\tau)=
\begin{cases}
\Gtab_{{\seplabels}\cup {\inheritedlabels}}(m,\tau),&
|{\inheritedlabels}|\le\lfloor2|{\bdrylabels}|/3\rfloor,\ \tau\models\mathrm{Piece}_{{\seplabels}},\text{ and }\tau\text{ has boundary colors }{\labelcolor}|_{{\seplabels}\cup{\inheritedlabels}};\\
0,&\text{otherwise},
\end{cases}
\end{equation}
a filtered query to $\Gtab$, not a stored table. The bound on ${\inheritedlabels}$ ensures $|{\seplabels}\cup {\inheritedlabels}|\le6(k+1)$, so this entry exists. A piece may have $m=0$ if all its vertices outside $S$ carry inherited labels.

\begin{definition}[Defining classes]
\label{def:defining-classes}
The \emph{defining class} of a graph or collection entry is the class of colored boundaried graphs on its fixed stored vertex set, with the boundary colors and state specified by the entry, over which Section~\ref{sec:table-semantics} defines its partial-weight sum. The defining class of $\Ptab_\gamma(\inheritedlabels,m,\tau)$ is that of $\Gtab_{\seplabels\cup\inheritedlabels}(m,\tau)$ when the conditions in~\eqref{eq:piece-filter} hold, and is empty otherwise. Its graphs are called \emph{admissible pieces}: they have treewidth at most $k$ and the prescribed boundary colors, have no edge inside $\iota(\seplabels)$, become nonempty and connected upon deleting $\iota(\seplabels)$, and satisfy $|\inheritedlabels|\le\lfloor2|\bdrylabels|/3\rfloor$.
\end{definition}

The empty collection $K_{{\seplabels}}^0$ is the edgeless graph on the separator vertices $V_{\seplabels}$, with partial weight $1$, which gives
\begin{equation}
\label{eq:U-base}
\Utab_\gamma(\varnothing,0,\tau)
=\ind[\tau=\structstate_{{\seplabels}}(K_{{\seplabels}}^0)].
\end{equation}
A nonempty collection $K$, that is, one with $|{\inheritedlabels}|+m>0$, splits uniquely into a first piece and a remaining collection. 
Its anchor vertex is the vertex with the least label in ${\inheritedlabels}$ if ${\inheritedlabels}\ne\varnothing$, and the internal vertex with the least output label otherwise, as in Section~\ref{sec:structural-output}. 
If $D_1$ is the component of $K-S$ containing the anchor, the first piece is $H_1=K[D_1\cup S]$ and the remaining collection is $K_2=K-D_1$. 

Let ${\inheritedlabels}_1$ and ${m_1}$ be the inherited labels and the internal size of $H_1$. If ${\inheritedlabels}=\varnothing$, the anchor is the internal vertex with the least label, so ${m_1}\ge1$, the first piece contains this label, and only the other ${m_1}-1$ labels of $H_1$ are chosen, in $\binom{m-1}{m_1-1}$ ways. If ${\inheritedlabels}\ne\varnothing$, the anchor carries the label $\min {\inheritedlabels}$, so $\min {\inheritedlabels}\in {\inheritedlabels}_1$, while ${m_1}$ may be zero, and any ${m_1}$ of the $m$ internal output labels of $K$ may belong to $H_1$, in $\binom m{m_1}$ ways. Accordingly, the possible pairs $({\inheritedlabels}_1,{m_1})$ form the set $\mathcal A({\inheritedlabels},m)$, and the number of choices of the output labels of $H_1$ is $\alloc_{\inheritedlabels}(m,{m_1})$, where
\begin{equation*}
\mathcal A({\inheritedlabels},m)=
\begin{cases}
\{({\inheritedlabels}_1,{m_1}):\min{\inheritedlabels}\in{\inheritedlabels}_1\subseteq{\inheritedlabels},\ 0\le {m_1}\le m\},&{\inheritedlabels}\ne\varnothing,\\
\{(\varnothing,{m_1}):1\le {m_1}\le m\},&{\inheritedlabels}=\varnothing;
\end{cases}\quad \alloc_{\inheritedlabels}(m,{m_1})=
\begin{cases}
\binom{m}{{m_1}},&{\inheritedlabels}\ne\varnothing,\\
\binom{m-1}{{m_1}-1},&{\inheritedlabels}=\varnothing.
\end{cases}
\end{equation*}
The two parts share only $S$ and no edges, so the partial weight of $K$ is the product of those of $H_1$ and $K_2$. Grouping the pairs by their states $\tau_1$ and $\tau_2$ gives, for $|{\inheritedlabels}|+m>0$,
\begin{equation}
\label{eq:U}
\Utab_\gamma({\inheritedlabels},m,\tau)
={}\sum_{({\inheritedlabels}_1,{m_1})\in\mathcal A({\inheritedlabels},m)} \alloc_{\inheritedlabels}(m,{m_1})\!
\sum_{\glue_{{\seplabels}}(\tau_1,\tau_2)=\tau}
\Ptab_\gamma({\inheritedlabels}_1,{m_1},\tau_1)\cdot\Utab_\gamma({\inheritedlabels}\setminus {\inheritedlabels}_1,m-{m_1},\tau_2),
\end{equation}
where the inner sum ranges over the pairs for which the gluing is defined. This is the least-label decomposition~\cite[Theorem~II.5]{FlajoletSedgewick2009}; see also~\cite[Lemma~11]{HebertJohnsonLokshtanovVigoda2023}, applied to pieces that share $S$.

Now fix the parent's boundary labels ${\bdrylabels}$, colors $\chi_{\bdrylabels}$, and internal size $m>0$, and let $\gamma$ be a context with ${\labelcolor}|_{\bdrylabels}=\chi_{\bdrylabels}$. A collection $K$ with all inherited labels ${\bdrylabels}\setminus {\oldseplabels}$ has boundary labels ${\bdrylabels}\cup {\newlabels}$. Choose a local edge pattern ${\labelpattern}\subseteq\binom{{\seplabels}}2$, insert the corresponding edges to obtain $K^+$, and forget ${\newlabels}$ to obtain the candidate parent $H$. The state map gives the states $\collectionstate=\structstate_{{\bdrylabels}\cup{\newlabels}}(K)$, then $\expandedstate=\add_{\labelpattern}(\collectionstate)$ of $K^+$, which still carries the new labels ${\newlabels}$ needed for recognition, and $\tau=\forget_{\newlabels}(\expandedstate)$ of $H$. The $|{\newlabels}|$ newly internal vertices receive a set ${\newoutputs}\subseteq[m]$ of output labels with $\min[m]\in {\newoutputs}$, through the increasing bijection $\eta:{\newlabels}\to {\newoutputs}$, and the internal vertices of $K$ receive $[m]\setminus {\newoutputs}$. In the stored representation, increasing transport renames these internal vertices, and after forgetting ${\newlabels}$ each vertex $v_s$, $s\in\newlabels$, is renamed $\eta(s)$. The parent then has vertex set $V_{\bdrylabels}\dotcup[m]$. There are $\binom{m-1}{|{\newlabels}|-1}$ such sets, and this choice makes $s_1$ name the least internal vertex of $H$. The candidate is retained if
\begin{equation}
\label{eq:parent-tests}
{\expandedstate}\models\mathrm{Width}_k\land\Phi_{{\bdrylabels},{\oldseplabels},{\newlabels}}.
\end{equation}

By Proposition~\ref{prop:separator-recognition}, the above equation holds exactly when $H$ has treewidth at most $k$ and the assembly is its canonical description. 
A \emph{parent transition} is a triple $(\gamma,{\labelpattern},{\collectionstate})$ in which ${\collectionstate}\in\mathcal T_{{\bdrylabels}\cup {\newlabels}}$ has the colors prescribed by ${\labelcolor}$ and satisfies $\mathrm{NoEdge}_{{\seplabels}}$. 
Let $\mathcal R_{\bdrylabels}(\tau)$ be the set of transitions that pass~\eqref{eq:parent-tests} and have result state $\tau$. Completion adds the factors of the local edges and of the vertices named by ${\newlabels}$, $\localweight_\gamma({\labelpattern})=\omega_{\labelcolor}({\labelpattern})
\prod_{s\in {\newlabels}}\lambda_{{\labelcolor}(s)}$, and by Lemma~\ref{lem:reconstruction} the partial weight of $H$ is $\localweight_\gamma({\labelpattern})$ times that of $K$. Hence, for $m>0$,
\begin{equation}
\label{eq:G-recurrence}
\Gtab_{\bdrylabels}(m,\tau)=
\sum_{\substack{(\gamma,{\labelpattern},{\collectionstate})\in\mathcal R_{\bdrylabels}(\tau), |{\newlabels}|\le m}}
\binom{m-1}{|{\newlabels}|-1}\,\localweight_\gamma({\labelpattern})\,
\Utab_\gamma({\bdrylabels}\setminus {\oldseplabels},m-|{\newlabels}|,{\collectionstate}),
\end{equation}
where ${\oldseplabels}$ and ${\newlabels}$ are the components of $\gamma$. A parent all of whose vertices lie on the separator uses the empty collection~\eqref{eq:U-base}. 

\begin{example}
\label{ex:recurrence-coefficients}
In Figure~\ref{fig:counting-transition}, the parent has $m=7$ and $S_\star=\{1,4,5\}$, so ${\oldseplabels}=\varnothing$ and ${\newlabels}=\{s_1,s_2,s_3\}$. Recurrence~\eqref{eq:G-recurrence} multiplies the collection entry $\Utab_\gamma(\{r,d\},4,{\collectionstate})$ by $\localweight_\gamma({\labelpattern})$, the weight of the edge $\{4,5\}$ and of the vertices $1,4,5$, and by $\binom62=15$. This coefficient counts the sets ${\newoutputs}\subseteq\{1,\ldots,7\}$ with $|{\newoutputs}|=3$ and $1\in {\newoutputs}$. For this graph the recognition test forces ${\newoutputs}=\{1,4,5\}$; the other fourteen choices cannot give another retained description of this graph. Recurrence~\eqref{eq:U} builds the collection of internal size $4=2+0+2$ in anchor order: the piece anchored at $u$ with coefficient $\binom42$, then the piece anchored at $v$, of internal size $0$, with $\binom20$, then the piece anchored at its least internal vertex with $\binom11$. The product $6=4!/(2!\,0!\,2!)$ counts the six allocations of $\{2,3,6,7\}$ to these fixed piece roles; the figure shows one of them, $(\{2,3\},\varnothing,\{6,7\})$.
\end{example}

\subsection{Evaluation}
\label{sec:evaluation}
\label{app:evaluation-proof}

The tables are evaluated by increasing internal size, with the number of inherited labels breaking ties between collection entries.

\begin{proposition}
\label{prop:acyclic}
For $m=0,1,\ldots,n$, first compute all graph entries at size $m$ and then all collection entries at size $m$ in increasing order of $|{\inheritedlabels}|$. Every entry used on the right-hand side of a recurrence has already been computed.
\end{proposition}

\begin{proof}[Proof of Proposition~\ref{prop:acyclic}]
Order entries lexicographically by
\begin{equation}
\label{eq:rank}
\operatorname{rank}(\Gtab_{\bdrylabels}(m,\tau))=(m,0,0),\qquad
\operatorname{rank}(\Utab_\gamma({\inheritedlabels},m,\tau))=(m,1,|{\inheritedlabels}|).
\end{equation}
A positive-size graph entry reads a collection of size $m-|{\newlabels}|<m$. A filtered query in~\eqref{eq:U} reads a graph entry of size ${m_1}\le m$, which is earlier. The remainder has smaller internal size if ${m_1}>0$. If ${m_1}=0$, admissibility requires ${\inheritedlabels}\ne\varnothing$ and $\min {\inheritedlabels}\in {\inheritedlabels}_1$, so its inherited set is strictly smaller. The two bases start this order.
\end{proof}

At empty boundary, the partial weight includes every vertex and edge factor, and $\operatorname{acc}(\tau)$ selects the states whose graphs satisfy $\psi$. The algorithm therefore returns $\sum_{\tau\in\mathcal T_\varnothing:\operatorname{acc}(\tau)}\Gtab_\varnothing(n,\tau)$. Algorithm~\ref{alg:counting} presents the complete procedure, with the state map and its operations precomputed.

\begin{algorithm}[htbp]
\DontPrintSemicolon
\KwIn{$n,k,\cC,\psi$ and nonnegative rational vertex and edge weights}
\KwOut{The exact partition function $Z_{k,n}(\psi)$}
Compute the state map of Definition~\ref{def:state-interface} using Section~\ref{sec:types}\;
Compile piece filters, gluing transitions, retained parent transitions, and factors $\localweight_\gamma({\labelpattern})$\;
\For{$m=0,1,\ldots,n$}{
  Prepare binomial rows $m$ and, if $m>0$, $m-1$\;
  \ForEach{${\bdrylabels}$ with $|{\bdrylabels}|\le6(k+1)$ and $\tau\in\mathcal T_{\bdrylabels}$}{
    \eIf{$m=0$}{Initialize $\Gtab_{\bdrylabels}(0,\tau)$ by~\eqref{eq:G-base}\;}{Compute $\Gtab_{\bdrylabels}(m,\tau)$ by~\eqref{eq:G-recurrence}\;}
  }
  \For{$\ell=0,1,\ldots,6(k+1)$}{
    \ForEach{$\gamma=({\bdrylabels},{\oldseplabels},{\newlabels},{\labelcolor}),{\inheritedlabels},\tau$ with ${\inheritedlabels}\subseteq {\bdrylabels}\setminus {\oldseplabels}$ and $|{\inheritedlabels}|=\ell$}{
      \eIf{$({\inheritedlabels},m)=(\varnothing,0)$}{Initialize $\Utab_\gamma({\inheritedlabels},m,\tau)$ by~\eqref{eq:U-base}\;}{Compute $\Utab_\gamma({\inheritedlabels},m,\tau)$ by~\eqref{eq:U}, using~\eqref{eq:piece-filter}\;}
    }
  }
}
\Return{$\sum_{\tau:\operatorname{acc}(\tau)}\Gtab_\varnothing(n,\tau)$}\;
\caption{Bottom-up evaluation of the graph and collection tables.}
\label{alg:counting}
\end{algorithm}

\subsection{Correctness and uniqueness}
\label{sec:counting-correctness}
\label{app:counting-proofs}
\label{app:counting-correctness}
\label{app:expanded-descriptions}

To prove that the recurrences count graphs exactly once, we expand each binomial coefficient into its actual output-label allocations. An expanded description records these allocations together with every recursive choice.

\begin{definition}[Expanded recursive description]
\label{def:expanded-description}
An \emph{expanded description} of a graph or collection entry is a finite rooted tree of recurrence choices. Every node records its entry, an actual internal label set ${\actuallabels}$ of the entry's internal size $m$, and one of the following choices. Children are ordered as listed.
\begin{enumerate}[label=(\roman*),leftmargin=*]
\item A graph-base leaf has $m=0$ and records a pattern ${\labelpattern}$ satisfying the width and state conditions in~\eqref{eq:G-base}. Its output is $H_{{\bdrylabels},{\labelpattern}}$, and its local factor is $\omega_{\chi_{\bdrylabels}}({\labelpattern})$.
\item An empty-collection leaf is allowed when ${\inheritedlabels}={\actuallabels}=\varnothing$ and $\tau=\structstate_{{\seplabels}}(K^0_{{\seplabels}})$. Its output is $K^0_{{\seplabels}}$, and its local factor is $1$.
\item A parent node has $m>0$ and records a retained transition $(\gamma,{\labelpattern},{\collectionstate})$ of~\eqref{eq:G-recurrence} and a set ${\newoutputs}\subseteq{\actuallabels}$ of size $j=|{\newlabels}|$ containing $\min{\actuallabels}$. Its one child is the collection entry of that summand, on ${\actuallabels}\setminus{\newoutputs}$. Its output is obtained from the child's output by adding ${\labelpattern}$, forgetting ${\newlabels}$, and renaming $v_s$ to $\eta(s)$ using the increasing bijection $\eta:{\newlabels}\to{\newoutputs}$. Its local factor is $\localweight_\gamma({\labelpattern})$.
\item A collection node has $|{\inheritedlabels}|+m>0$ and records split indices and states from~\eqref{eq:U}, satisfying its gluing condition, and its first child is an admissible piece (Definition~\ref{def:defining-classes}). It also records an $m_1$-subset ${\pieceoutputs}\subseteq{\actuallabels}$, containing $\min{\actuallabels}$ when ${\inheritedlabels}=\varnothing$. Its two children are the graph entry selected by the piece filter and the remaining collection entry of that summand, on ${\pieceoutputs}$ and ${\actuallabels}\setminus{\pieceoutputs}$, respectively. Its output glues the child outputs along ${\seplabels}$, and its local factor is $1$.
\end{enumerate}
The weight of an expanded description is the product of its local factors. Each actual label allocation contributes multiplicity one, without an additional binomial factor. Zero local factors are allowed; the structural conditions still apply.
\end{definition}
Every child entry has smaller rank in~\eqref{eq:rank} than the entry of its parent node, so the recursion that builds an expanded description terminates and the tree is finite.

The coefficients in~\eqref{eq:U} and~\eqref{eq:G-recurrence} count these permitted allocations. The fixed increasing assignment of separator names and the anchor order require no factorial correction.

\begin{theorem}
\label{thm:mass}
Given a state map (Definition~\ref{def:state-interface}), every table entry equals the total partial weight of the graphs in its defining class. More strongly, each such graph is the output of exactly one expanded description, and the local factors of this description multiply to its partial weight. In particular, the algorithm returns $Z_{k,n}(\psi)$.
\end{theorem}

\begin{proof}[Proof of Theorem~\ref{thm:mass}]
Induct on the ranks in~\eqref{eq:rank}. Proposition~\ref{prop:acyclic} ensures that every child entry used at a step is earlier. The induction assertion is that, for every entry, the map sending an expanded description (Definition~\ref{def:expanded-description}) to its output is a bijection onto the defining class of the entry (Definition~\ref{def:defining-classes}), and that the weight of each description equals the partial weight of its output.

\emph{1. Bases and filtered access.}
At internal size zero, a graph with its prescribed boundary coloring is determined by its edge set. The graph base enumerates that edge set once, tests width, and charges exactly its edge factors. The empty collection is the unique edgeless graph on $V_{{\seplabels}}$ with the prescribed label coloring, of partial weight one. A filtered query keeps the defining class of a graph entry exactly when its graphs are admissible pieces (Definition~\ref{def:defining-classes}); it changes neither the graphs nor their descriptions or weights.

\emph{2. Collections.}
Fix a graph $K$ in the defining class of $\Utab_\gamma({\inheritedlabels},m,\tau)$, with $({\inheritedlabels},m)\ne(\varnothing,0)$ and boundary map $\iota$. Put $S=\iota({\seplabels})$. Let $D_\star$ be the vertex set of the component of $K-S$ containing its anchor: $\iota(\min {\inheritedlabels})$ if ${\inheritedlabels}\ne\varnothing$, and $\min [m]$ otherwise. The graph determines
\[
{\inheritedlabels}_1=\iota^{-1}(D_\star),\qquad
{\pieceoutputs}=D_\star\cap [m],\qquad {m_1}=|{\pieceoutputs}|.
\]
The first child is $K[D_\star\cup S]$ with boundary map restricted to ${\seplabels}\cup {\inheritedlabels}_1$; the second is the graph on $S$ and all remaining components, with labels ${\seplabels}\cup({\inheritedlabels}\setminus {\inheritedlabels}_1)$. Their states, colors, and actual output labels are fixed by $K$. The first child is an admissible piece (Definition~\ref{def:defining-classes}), and the remainder is a collection in the same context. The split belongs to $\mathcal A({\inheritedlabels},m)$: an inherited anchor forces $\min {\inheritedlabels}\in {\inheritedlabels}_1$, while an internal anchor forces $\min [m]\in {\pieceoutputs}$ and ${m_1}\ge1$.

For these indices, ${\pieceoutputs}$ occurs exactly once among the $\alloc_{\inheritedlabels}(m,{m_1})$ permitted allocations. The increasing transports from ${\pieceoutputs}$ to $[m_1]$ and from $[m]\setminus{\pieceoutputs}$ to $[m-m_1]$ identify unique graphs in the defining classes of the two child entries. Thus $K$ supplies a retained description, and the induction hypothesis supplies unique descriptions for both children.

Conversely, glue any retained pair of children on its allocated labels. Their common boundary labels are exactly ${\seplabels}$; gluing identifies their images to form $S$, and neither child contains an edge inside these images. Gluing adds no cross-piece edge outside $S$. The first child is therefore exactly the piece containing the anchor, and all other components come from the remainder. The state transition gives the requested state, and the component conditions place the result in the defining class of $\Utab_\gamma({\inheritedlabels},m,\tau)$. Every description producing $K$ must consequently use the same $D_\star$, ${\inheritedlabels}_1$, ${\pieceoutputs}$, and children recovered above. This proves the bijection for collections in both anchor cases, including ${m_1}=0$.

\emph{3. Positive-size graph entries.}
Fix a graph $H$ in the defining class of $\Gtab_{\bdrylabels}(m,\tau)$, with boundary map $\iota$. Write $\mathcal L=\interior{H}$ for its actual internal output-label set. Its canonical description (Section~\ref{sec:canonical-description}), the root of its canonical recursive description (Definition~\ref{def:canonical-recursive}), determines
\[
P=({\oldseplabels},{\leftlabels},{\rightlabels}),\quad S=\iota({\oldseplabels})\cup Y_P\cup\{\min \mathcal L\},
\quad {\newoutputs}=S\setminus\partial H,\quad j=|{\newoutputs}|\ge1.
\]
Let ${\newlabels}=\{s_1<\cdots<s_j\}$ be the first $j$ labels of $\Lambda_k\setminus {\bdrylabels}$. The increasing bijection $\eta:{\newlabels}\to {\newoutputs}$ gives the expanded map $\iota^+=\iota\cup\eta$, label coloring ${\labelcolor}=\chi\circ\iota^+$, and separator labels ${\seplabels}={\oldseplabels}\dotcup {\newlabels}$. It sends $s_1$ to $\min \mathcal L$. The graph also determines the unique label pattern ${\labelpattern}\subseteq\binom{{\seplabels}}2$ such that $\iota^+({\labelpattern})=F_S=E(H[S])$.

Equip $H-F_S$ with the expanded boundary map. Rename each $q\in {\newoutputs}$ to $v_{\eta^{-1}(q)}$ and apply the increasing transport from $\mathcal L\setminus {\newoutputs}$ to $[m-j]$. The resulting graph lies in the defining class of
\[
\Utab_\gamma({\bdrylabels}\setminus {\oldseplabels},m-j,{\collectionstate})
\]
for its uniquely determined source state ${\collectionstate}$. Its pieces satisfy the required width and inherited-boundary bounds by~\eqref{eq:canonical-bounds}. Inserting the edges represented by ${\labelpattern}$ gives expanded state ${\expandedstate}$. Transporting all vertices back to their original labels identifies this graph with $(H,\chi,\iota^+)$ and preserves ${\expandedstate}$; forgetting ${\newlabels}$ then gives state $\tau$. The actual width test holds, and by Proposition~\ref{prop:separator-recognition} the expanded parent satisfies $\Phi_{{\bdrylabels},{\oldseplabels},{\newlabels}}$; by Definition~\ref{def:state-interface}, so does every graph of state ${\expandedstate}$, and hence ${\expandedstate}$ passes~\eqref{eq:parent-tests}. Thus this is a retained parent transition. The subset ${\newoutputs}$ occurs once among the $\binom{m-1}{j-1}$ permitted allocations. The collection case and induction provide its unique child description. Hence no graph in the defining class is omitted.

Conversely, a retained parent description starts from a valid collection. It restores an edge set absent from the collection, so the result is a simple graph. Its width test, forgetting transition, and output-label allocation place it in the defining class of $\Gtab_{\bdrylabels}(m,\tau)$, and its size is $(m-j)+j=m$. The allocated set contains the vertex with the least parent-internal output label, and this vertex carries boundary label $s_1$. Since ${\expandedstate}\models\Phi_{{\bdrylabels},{\oldseplabels},{\newlabels}}$, Proposition~\ref{prop:separator-recognition} shows that the description is the canonical one; in particular, its separator is $S_\star(H,{\bdrylabels})$, which fixes ${\oldseplabels}$ and forces the allocated set to equal $S_\star(H,{\bdrylabels})\setminus\partial H$. Therefore any description producing the fixed graph $H$ must use the same $S$, ${\newoutputs}$, map $\eta$, label coloring ${\labelcolor}$, label pattern ${\labelpattern}$, and collection graph recovered above. The collection description is unique by induction, proving uniqueness of the whole parent description. Consequently, the parent nodes of the expanded description of $H$ follow its canonical recursive description (Definition~\ref{def:canonical-recursive}), and the collection nodes list the pieces of each step in anchor order.

\emph{4. Weight preservation and the root sum.}
In a collection split, the two children share only boundary vertices and have disjoint edge sets. All internal vertex factors and edge factors belong to exactly one child, so their partial weights multiply to $W_{{\seplabels}\cup {\inheritedlabels}}(K)$. The chosen allocation contributes one to this fixed description.

For a parent, using $\iota^+$ for the collection's boundary map, the parent's local factor and its collection's weight satisfy
\[
\localweight_\gamma({\labelpattern})\,W_{{\bdrylabels}\cup {\newlabels}}(H-F_S)=W_{\bdrylabels}(H)
\]
by~\eqref{eq:ownership}. The binomial coefficient has already been expanded into allocations, of which this graph uses one. This proves preservation of weight and completes the induction.

At empty boundary the partial weight is the full graph weight. The accepting states partition exactly the graphs satisfying $\psi$, so the root sum is $Z_{k,n}(\psi)$.
\end{proof}

The argument includes zero-weight graphs: their descriptions remain unique and contribute zero. All recurrence summands are nonnegative. Label order specifies descriptions only, and no order relation is added to the logical structure or the state map.

\begin{remark}
\label{rem:principle}
Consider another rule that selects a unique separator in each parent. To keep the recurrences~\eqref{eq:U} and~\eqref{eq:G-recurrence} as written, the new rule must give the bounds in~\eqref{eq:canonical-bounds}, including the bound on inherited labels in the piece filter~\eqref{eq:piece-filter}. It must also include the least internal vertex in the separator and use the same assignment of new boundary names, anchor order, and ownership of vertices and edges. Under these hypotheses, if a computable finite-state test recognizes the new rule on candidate parents, substituting that test for $\Phi_{{\bdrylabels},{\oldseplabels},{\newlabels}}$ gives the bijection and weight identity of Theorem~\ref{thm:mass}. If a rule admits pieces exceeding the current bounds, the table indices or the piece filter must be adjusted accordingly.
\end{remark}

%% file: figures/counting_transition.tex
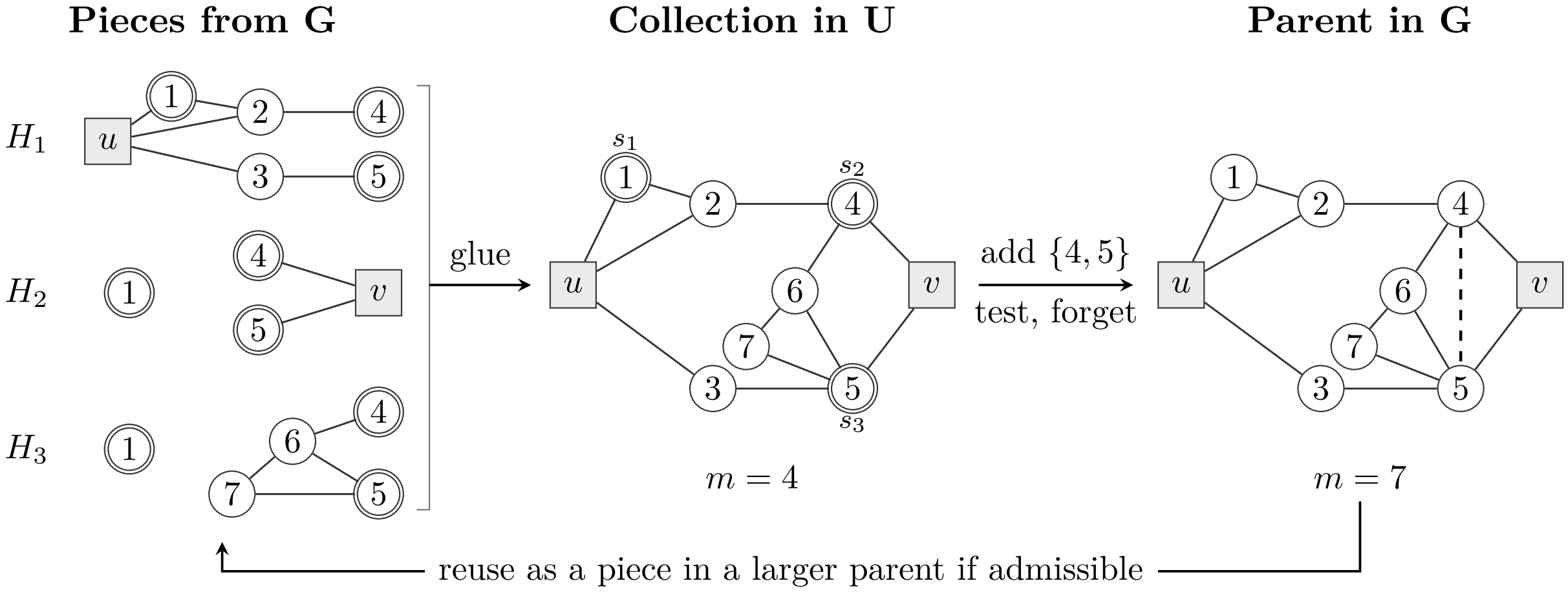
\begin{figure}[tbp]
\centering
\begin{tikzpicture}[
  font=\small,
  vertex/.style={circle,draw=black!80,fill=white,minimum size=4.7mm,inner sep=.7pt},
  old/.style={vertex,rectangle,fill=black!8},
  named/.style={vertex,double,double distance=.65pt},
  edge/.style={draw=black!80,line width=.55pt},
  transition/.style={->,>=stealth,line width=.7pt},
  heading/.style={font=\normalsize\bfseries}]

\node[heading] at (1.80,2.85) {Pieces from $\Gtab$};
\node[heading] at (7.42,2.85) {Collection in $\Utab$};
\node[heading] at (13.64,2.85) {Parent in $\Gtab$};

\node at (0,1.63) {$H_1$};
\node[old]    (au) at (.83,1.60) {$u$};
\node[named]  (a1) at (1.48,2.06) {$1$};
\node[vertex] (a2) at (2.39,1.90) {$2$};
\node[vertex] (a3) at (2.39,1.24) {$3$};
\node[named]  (a4) at (3.60,1.90) {$4$};
\node[named]  (a5) at (3.60,1.24) {$5$};
\foreach \u/\v in {au/a1,au/a2,au/a3,a1/a2,a2/a4,a3/a5}
  \draw[edge] (\u) -- (\v);

\node at (0,.05) {$H_2$};
\node[named] (b1) at (1.05,.05) {$1$};
\node[named] (b4) at (2.37,.43) {$4$};
\node[named] (b5) at (2.37,-.33) {$5$};
\node[old]   (bv) at (3.60,.05) {$v$};
\foreach \u/\v in {bv/b4,bv/b5}
  \draw[edge] (\u) -- (\v);

\node at (0,-1.55) {$H_3$};
\node[named]  (c1) at (1.05,-1.55) {$1$};
\node[named]  (c4) at (3.60,-1.17) {$4$};
\node[named]  (c5) at (3.60,-2.01) {$5$};
\node[vertex] (c6) at (2.72,-1.47) {$6$};
\node[vertex] (c7) at (2.10,-2.01) {$7$};
\foreach \u/\v in {c4/c6,c5/c6,c6/c7,c5/c7}
  \draw[edge] (\u) -- (\v);

\newcommand{\drawassembledgraph}[1]{%
  \node[old]    (u)  at (0,0) {$u$};
  \node[#1]     (n1) at (.54,1.10) {$1$};
  \node[vertex] (n2) at (1.43,.83) {$2$};
  \node[vertex] (n3) at (1.43,-1.06) {$3$};
  \node[#1]     (n4) at (2.86,.83) {$4$};
  \node[#1]     (n5) at (2.86,-1.06) {$5$};
  \node[vertex] (n6) at (2.27,-.06) {$6$};
  \node[vertex] (n7) at (1.77,-.63) {$7$};
  \node[old]    (v)  at (3.67,0) {$v$};
  \foreach \u/\v in {u/n1,u/n2,u/n3,n1/n2,n2/n4,n3/n5,n4/v,n5/v,
                       n4/n6,n5/n6,n6/n7,n5/n7}
    \draw[edge] (\u) -- (\v);
}
\begin{scope}[shift={(5.59,.13)},name prefix=k-]
  \drawassembledgraph{named}
  \node[above,font=\scriptsize,inner sep=1pt] at (n1.north) {$s_1$};
  \node[above,font=\scriptsize,inner sep=1pt] at (n4.north) {$s_2$};
  \node[below,font=\scriptsize,inner sep=1pt] at (n5.south) {$s_3$};
\end{scope}
\begin{scope}[shift={(11.81,.13)},name prefix=h-]
  \drawassembledgraph{vertex}
  \draw[dashed,line width=.85pt] (n4) -- (n5);
\end{scope}

\draw[black!55] (3.99,2.17) -- (4.12,2.17) -- (4.12,-2.17) -- (3.99,-2.17);
\draw[transition] (4.12,.13) -- node[above]{glue} (5.16,.13);
\draw[transition] (9.74,.13) -- node[above]{add $\{4,5\}$}
                                node[below]{test, forget} (11.32,.13);
\node at (7.42,-1.84) {$m=4$};
\node (parent-size) at (13.64,-1.84) {$m=7$};
\draw[transition] (parent-size.south) -- (13.64,-2.80)
  -- node[midway,fill=white,inner xsep=4pt]{reuse as a piece in a larger parent if admissible}
  (2,-2.80) -- (2,-2.5);
\end{tikzpicture}
\caption{One counting transition for the graph of Figure~\ref{fig:decomposition-description}. Squares carry the old boundary names $r,d$ on $u,v$. Double circles mark the vertices $1,4,5$ named $s_1,s_2,s_3$, respectively. Gluing identifies copies with the same name, one piece at a time. After inserting the dashed edge, the algorithm tests the width and the canonical separator while the three names are still present. Forgetting them makes their vertices internal. Each table entry sums partial weights by state and internal size.}
\label{fig:counting-transition}
\end{figure}

%% file: sections/05_finite_state_interface.tex
\section{Effective construction of the state map}
\label{sec:types}
The counting algorithm uses the finite interface of Definition~\ref{def:state-interface}. We now construct that interface effectively from $\theta=(k,\cC,\psi)$, using finite $\MSO$ types and their composition~\cite{Libkin2004,CourcelleEngelfriet2012}.

\begin{proposition}
\label{prop:compiled-interface}
From $\theta=(k,\cC,\psi)$ one can compute a state map satisfying Definition~\ref{def:state-interface}, in the following sense: one can compute the states of all graphs used by the recurrences, namely the graphs of treewidth at most $k$ with at most $6(k+1)$ boundary labels, the graphs on at most $6(k+1)$ boundary vertices alone, and the collections and candidate parents built from them, together with the results of the operations and the values of the tests on these states, and one finite representative graph for each such state. The number of states, representative sizes, and preprocessing time have computable bounds depending only on $\theta$.
\end{proposition}

The construction has three ingredients: logical types determine the tests and compose under graph operations; construction terms cover all graphs used by the recurrences; and saturation enumerates their reached states using one finite representative per state. The counting recurrences then use these finite data to accumulate weighted totals.

\subsection{Graph operations and logical tests}
\label{app:graph-operations}
The recurrences use gluing, edge insertion, and forgetting. Introducing vertices and relabeling the boundary also let us construct representatives from the empty graph. Table~\ref{tab:operations} defines these partial operations; an operation is defined only when its stated conditions hold.
The batched operations $\add_{\labelpattern}$ and $\forget_{\newlabels}$ in the recurrences are finite sequences of AddEdge and Forget operations from Table~\ref{tab:operations}.

\begin{table}[tbp]
\caption{The partial algebra of graph operations.}
\label{tab:operations}
\centering\small
\begin{tabularx}{\textwidth}{@{}p{0.19\textwidth}Y@{}}
\toprule
Operation & Conditions and effect\\
\midrule
Introduce $(b,c)$ & For $b\in\Lambda_k\setminus {\bdrylabels}$ and $c\in\cC$, add a fresh isolated vertex $v$ of color $c$ and extend $\iota_{\bdrylabels}$ by $b\mapsto v$.\\
Forget $b$ & For $b\in {\bdrylabels}$, restrict the boundary map to ${\bdrylabels}\setminus\{b\}$, retaining every vertex and edge.\\
Relabel by $\pi$ & For an injection $\pi:{\bdrylabels}\to\Lambda_k$, replace the boundary map by $\iota_{\bdrylabels}\circ\pi^{-1}$ on $\pi({\bdrylabels})$; the graph is unchanged.\\
AddEdge $(a,b)$ & For distinct $a,b\in {\bdrylabels}$ with nonadjacent images, insert $\{\iota_{\bdrylabels}(a),\iota_{\bdrylabels}(b)\}$.\\
Glue & For common labels ${\labelsubset}={\bdrylabels}_1\cap {\bdrylabels}_2$, require $\chi_1(\iota_1(b))=\chi_2(\iota_2(b))$ for every $b\in {\labelsubset}$ and no label pair in $\binom {\labelsubset}2$ whose images form edges in both operands. Take disjoint copies and identify $\iota_1(b)$ with $\iota_2(b)$ for $b\in {\labelsubset}$; the result has label set ${\bdrylabels}_1\cup {\bdrylabels}_2$.\\
\bottomrule
\end{tabularx}
\end{table}

The structural tests of Section~\ref{sec:states} are effective formulas. Boundary colors and adjacency are atomic or elementary incidence tests. The test $\mathrm{NoEdge}_{\labelsubset}$ forbids edges inside a named separator, and $\mathrm{Piece}_{\labelsubset}$ additionally requires a nonempty connected graph outside it. Their full formulas are given in Appendix~\ref{app:interface-tests}. Proposition~\ref{prop:separator-recognition} gives the recognizing sentence $\Phi_{{\bdrylabels},{\oldseplabels},{\newlabels}}$, whose expansion in Appendix~\ref{app:interface-tests} tests the named separator in the incidence structure without referring to output labels.

The actual width test is effective as well. For $k>1$, Adler, Grohe, and Kreutzer~\cite[Theorem~4.1]{AGK2008} give an algorithm computing the finite excluded-minor set $\mathcal O_k$ for treewidth at most $k$. Set $\mathcal O_0=\{K_2\}$ and $\mathcal O_1=\{K_3\}$ for the two remaining cases. A graph $F$ is a minor of $H$ when $H$ has pairwise disjoint nonempty connected vertex sets $X_u$, $u\in V(F)$, with an edge between $X_u$ and $X_v$ whenever $\{u,v\}\in E(F)$. For fixed $F$, this is expressible by quantifying these \emph{branch sets} and stating their disjointness, nonemptiness, connectivity, and required adjacencies. This constructs an ordinary monadic formula $\operatorname{Minor}_F$, and hence
\[
\mathrm{Width}_k\equiv
\bigwedge_{F\in\mathcal O_k}\neg\operatorname{Minor}_F.
\]
Thus $\tau\models\mathrm{Width}_k$ is the truth of this sentence. The sets $\mathcal O_k$ are finite but very large, and the quantifier rank of $\mathrm{Width}_k$ grows with the sizes of their members, so this test alone makes the parameter factor $f$ grow very rapidly with $k$. It tests the treewidth of the underlying simple graph. It neither adds clique edges to the boundary nor tests the width of the incidence graph. These test sentences have computably bounded length and quantifier rank in the parameters. The separator and connectivity conditions are MSO$_1$ properties of the underlying graph, using quantification only over vertices and vertex sets; using the incidence representation expresses them in our common vocabulary. Edge-set quantification is needed to allow the full target language $\MSO$, not for these structural conditions.

\subsection{Finite types and composition}
\label{sec:finite-types}
\begin{definition}[Quantifier rank]
\label{def:quantifier-rank}
The \emph{quantifier rank} \(\operatorname{qr}(\varphi)\) is zero for atomic formulas and \(\top,\bot\). Negation preserves rank, and a binary Boolean connective takes the maximum of the two ranks. For an individual or set variable \(z\),
\[
\operatorname{qr}(Qz\,\varphi)=1+\operatorname{qr}(\varphi),
\qquad Q\in\{\exists,\forall\}.
\]
Rank uses the sorted syntax of Appendix~\ref{app:interface-tests} and is measured after expanding all formula abbreviations and set notation.
\end{definition}

\begin{definition}[\(q\)-type]
\label{def:q-type}
Fix a nonnegative integer \(q\), a finite color set \(\cC\), and a boundary-label set \(\bdrylabels\subseteq\Lambda_k\). The \emph{\(q\)-type}
\(\tp^{\mathrm{MSO}}_{q,\bdrylabels}(\mathcal I)\) of a finite colored boundaried incidence structure \(\mathcal I\) is the set of all sentences over \(\mathcal V_{\cC,\bdrylabels}\) of quantifier rank at most \(q\) that hold in \(\mathcal I\). Two such structures are \emph{\(q\)-equivalent} when their \(q\)-types are equal. Thus \(q\)-types are sets of sentences, and \(q\)-equivalence classes consist of structures with the same such set.
\end{definition}

Choose $q$ computably from $\theta$ to cover $\psi$ and all expanded tests: boundary colors and adjacency, $\mathrm{Width}_k$, $\mathrm{NoEdge}_{\labelsubset}$, $\mathrm{Piece}_{\labelsubset}$, and the recognizing sentences $\Phi_{{\bdrylabels},{\oldseplabels},{\newlabels}}$ of Section~\ref{app:recognition-proof}. All formulas use the sorted syntax of Appendix~\ref{app:interface-tests} and the quantifier rank of Definition~\ref{def:quantifier-rank}. Define
\begin{equation*}
\structstate_{\bdrylabels}(H)=\tp^{\mathrm{MSO}}_{q,{\bdrylabels}}(\mathcal I(H,\chi,\iota_{\bdrylabels})).
\end{equation*}
The type therefore determines every required test and is invariant under isomorphisms fixing the boundary. Output vertex labels are not symbols of the logical vocabulary, so the type does not depend on them; the counting recurrences handle their allocation separately. Since $\psi$ uses no boundary constants, its truth is unchanged by expanding the vocabulary. The following standard finite-type and composition arguments~\cite{Libkin2004,CourcelleEngelfriet2012} establish computable codes and well-defined operations, including their partial-operation conditions.

\begin{lemma}
\label{lem:signatures}
For fixed vocabulary, boundary labels, and rank, the number of types has a computable finite bound. The type of a supplied finite graph has a computable code, and two such codes are equal exactly when the types agree.
\end{lemma}

The coding construction records atomic truth values at rank zero. At each higher rank, it records the sets of lower-rank codes obtainable by assigning one more individual or set variable, of either sort. This gives both a finite bound and a procedure for computing a code on a finite representative graph. The full induction is in Appendix~\ref{app:type-proofs}; it does not require deciding whether an arbitrary abstract code has a finite model.

\begin{lemma}
\label{lem:composition}
The operations in Table~\ref{tab:operations} induce well-defined partial operations on these types. Input types and finite operation data determine whether the operation is defined and, if so, the output type.
\end{lemma}

Boundary colors and adjacency determine the partial-operation conditions. For gluing, finite-type composition for disjoint unions and a quantifier-free interpretation identify the common boundary vertices; this determines the output type without increasing the required rank. Introducing a vertex or an edge adds an element whose interactions are fixed by the boundary data, while forgetting and relabeling only change the constant vocabulary. Appendix~\ref{app:composition-proof} gives the formal argument.

By Lemmas~\ref{lem:signatures} and~\ref{lem:composition}, $q$-equivalence has finitely many classes for each boundary-label set, and replacing the operands of an operation in Table~\ref{tab:operations} by $q$-equivalent graphs preserves whether the operation is defined and, when it is, the $q$-equivalence class of the result. Moreover, $q$-equivalent graphs agree on every test of quantifier rank at most $q$, in particular on every test of Definition~\ref{def:state-interface}. In the terminology of Courcelle and Engelfriet~\cite{CourcelleEngelfriet2012}, $q$-equivalence is thus a \emph{finite congruence} that \emph{saturates} these tests. Hence the rank-$q$ types form a state map.

\subsection{Coverage by construction terms}
\label{sec:operations}
A finite state construction must cover every graph used by the recurrences. The next lemma is the usual correspondence between bounded treewidth and construction over boundedly many boundary labels~\cite{CourcelleEngelfriet2012}, with a prescribed boundary. We give a separator-based proof for our exact label bound and edge-insertion convention. These construction terms need not be canonical; they establish representability and are not counted by the numerical algorithm.

\begin{definition}[Construction term]
\label{def:construction-term}
Construction terms and their values are defined recursively using boundary labels from \(\Lambda_k\). The empty-graph symbol is a term whose value is the empty graph with empty boundary. If a term \(t\) has value \(H\) and a unary operation \(u\) of Table~\ref{tab:operations}, with specified parameters, is defined on \(H\), then \(u(t)\) is a term with value \(u(H)\). If \(t_1,t_2\) have values \(H_1,H_2\) and their gluing is defined, then \(\glue(t_1,t_2)\) is a term with value \(\glue(H_1,H_2)\). These are all construction terms.

This recursion is the \emph{evaluation} of a term. Its value is specified up to isomorphism preserving colors and boundary labels. A term \emph{represents} a boundaried graph when its value is isomorphic to that graph in this sense; terms \emph{cover} a graph class when they represent every graph in the class. Boundary labels are the names used by the operations, independently of the output vertex labels assigned by the counting recurrences.
\end{definition}

\begin{lemma}
\label{lem:term-coverage}
Every colored ${\bdrylabels}$-boundaried graph with $|{\bdrylabels}|\le6(k+1)$ and treewidth at most $k$ is the value of a construction term. The same holds for graphs on at most $6(k+1)$ boundary vertices alone, without a width restriction.
\end{lemma}
\begin{proof}
A graph on its boundary vertices is constructed by introducing them with their colors and inserting its edges. For the first assertion, induct on the number $m$ of internal vertices, simultaneously for all allowed boundary-label sets and interpretations. The preceding construction is the case $m=0$.

For $m>0$, give the internal vertices any linear order and follow the canonical recursive description (Definition~\ref{def:canonical-recursive}), whose root is the canonical description of Section~\ref{sec:canonical-description}. Write $\iota=\iota_{\bdrylabels}$. By~\eqref{eq:canonical-bounds}, it has a separator $S$ with $j=|S\setminus\partial H|\ge1$ and $|S|\le k+2$. Let ${\newlabels}$ be its new boundary-label set, $\iota^+=\iota\cup\eta$ the extended map, and ${\seplabels}=(\iota^+)^{-1}(S)$. For each component vertex set $D_i$ of $H-S$, the piece is
\[
H_i=H[D_i\cup S]-E(H[S]),\qquad
{\bdrylabels}_i={\seplabels}\dotcup\iota^{-1}(D_i),\qquad
\iota_i=\iota^+|_{{\bdrylabels}_i}.
\]
Each piece has treewidth at most $k$, at most $6(k+1)$ boundary labels, and at most $m-j<m$ internal vertices. The set ${\newlabels}$ fits in $\Lambda_k\setminus {\bdrylabels}$ because $|{\bdrylabels}|+j\le6(k+1)+k+2=7(k+1)+1$. The induction hypothesis constructs each piece with its prescribed boundary map.

Start with the edgeless graph on $S$, coloring $\chi|_S$, and boundary map $\iota^+|_{{\seplabels}}$. Glue the pieces along their common labels ${\seplabels}$, identifying their corresponding copies of the vertices in $S$. Their inherited label sets are disjoint, and no piece has an edge inside $S$, so every gluing is defined. Insert the label-edge pattern whose image under $\iota^+$ is $E(H[S])$, then forget the new boundary labels ${\newlabels}$. This yields $(H,\chi,\iota_{\bdrylabels})$, including the case with no components. All boundary labels at the roots of these operations lie in ${\bdrylabels}\cup {\newlabels}$. A label used by a different piece may occur inside a child term if it is forgotten before that child's root; reuse requires no additional set of ancestor labels.
\end{proof}

Every component collection in the recurrence is therefore represented: construct its pieces and glue them along the shared labels ${\seplabels}$. Adding a local edge pattern also represents every candidate parent. The construction also represents collections and candidate parents whose treewidth exceeds $k$. Example~\ref{ex:saturation} illustrates this with two paths whose union is a cycle. The collection semantics of Section~\ref{sec:table-semantics} includes such unions, and the parent transition tests the actual width of the completed graph.

\subsection{Effective saturation}
\label{app:saturation-proof}
\label{sec:state-construction}
A state key records its boundary-label set and its type code. We now verify that saturation computes all reached keys and all transitions, with a parameter-only bound on its execution. By Lemma~\ref{lem:term-coverage}, the graphs that the recurrences use are values of construction terms (Definition~\ref{def:construction-term}).

\begin{definition}[State keys and saturation]
\label{def:saturation}
A \emph{state key} is a pair $({\bdrylabels},c)$ of a boundary-label set ${\bdrylabels}\subseteq\Lambda_k$ and the type code $c$ (Lemma~\ref{lem:signatures}) of some colored ${\bdrylabels}$-boundaried graph, called a \emph{representative} of the key. \emph{Saturation} maintains a set of keys with one representative each, starting with the key of the empty graph. In each pass, it applies every operation of Table~\ref{tab:operations}, with labels in $\Lambda_k$ and colors in $\cC$, to the representatives present at the start of the pass: unary operations to single representatives and gluing to ordered pairs, whenever the operation is defined. It computes the keys of the results and retains one representative for each new key, and it stops after a pass adds no key. The keys present at the end are the \emph{reached} keys.
\end{definition}

\begin{proof}[Proof of Proposition~\ref{prop:compiled-interface}]
Run the saturation of Definition~\ref{def:saturation}.

Lemma~\ref{lem:signatures} gives a computable bound $N_{\mathrm{key}}$ on the number of keys. There are at most $N_{\mathrm{key}}$ nonfinal passes. Each representative has finite size, and a pass increases the largest incidence-domain size from at most $s$ to at most $2s+1$. Thus representative sizes and the total preprocessing time have computable bounds depending only on $\theta$. Lemma~\ref{lem:composition} makes the resulting transitions independent of the chosen representatives. The final pass supplies all transitions between reached keys.

Induction on terms shows that the key of every value of a construction term is reached. Lemma~\ref{lem:term-coverage} then covers the required graph classes; closure under the same operations covers their component collections and candidate parents. No width filter is applied during saturation. Evaluate the formulas on the representatives to obtain their test values. The chosen rank makes all these test values, including those of $\Phi_{{\bdrylabels},{\oldseplabels},{\newlabels}}$, valid for the entire type.
\end{proof}

\begin{example}
\label{ex:saturation}
Figure~\ref{fig:saturation-example} illustrates the two gluing cases below.
Take $k=1$, one color, and the first three boundary labels $b_1,b_2,b_3\in\Lambda_1$. Introduce vertices $x,y$ carrying $b_1,b_2$ and insert the edge $\{x,y\}$. Inserting that edge again is undefined, as is gluing two copies of this edge along both labels: both operations would duplicate an existing edge. These failures are detected by boundary adjacency.

For a legal gluing, introduce $x,y,z$ carrying $b_1,b_2,b_3$, insert $\{x,z\}$ and $\{z,y\}$, and forget $b_3$. The resulting path $P$ has boundary map $b_1\mapsto x,b_2\mapsto y$ and one internal vertex. Gluing two copies of $P$ identifies their boundary endpoints and keeps their internal vertices $z_1,z_2$ distinct. There is no edge inside the shared boundary, so the result is the simple cycle $x z_1 y z_2 x$. Its treewidth is two, although each operand has treewidth one.

This cycle belongs to a collection class of the two-table algorithm: take parent boundary ${\bdrylabels}=\varnothing$, new boundary labels ${\newlabels}=\{b_1,b_2\}$, and the unique one-color context $\gamma$. Deleting $S=\{x,y\}$ leaves the two singleton components, each of which induces a valid path piece together with $S$. Thus the cycle contributes to $\Utab_\gamma(\varnothing,2,\tau)$ for its state $\tau$, but any parent obtained by adding local edges and forgetting ${\newlabels}$ fails $\mathrm{Width}_1$. Saturation must therefore retain its state. This traces construction terms and their reached keys; saturation may store different representative graphs for those keys.
\end{example}

\input{figures/saturation_example}

%% file: figures/saturation_example.tex
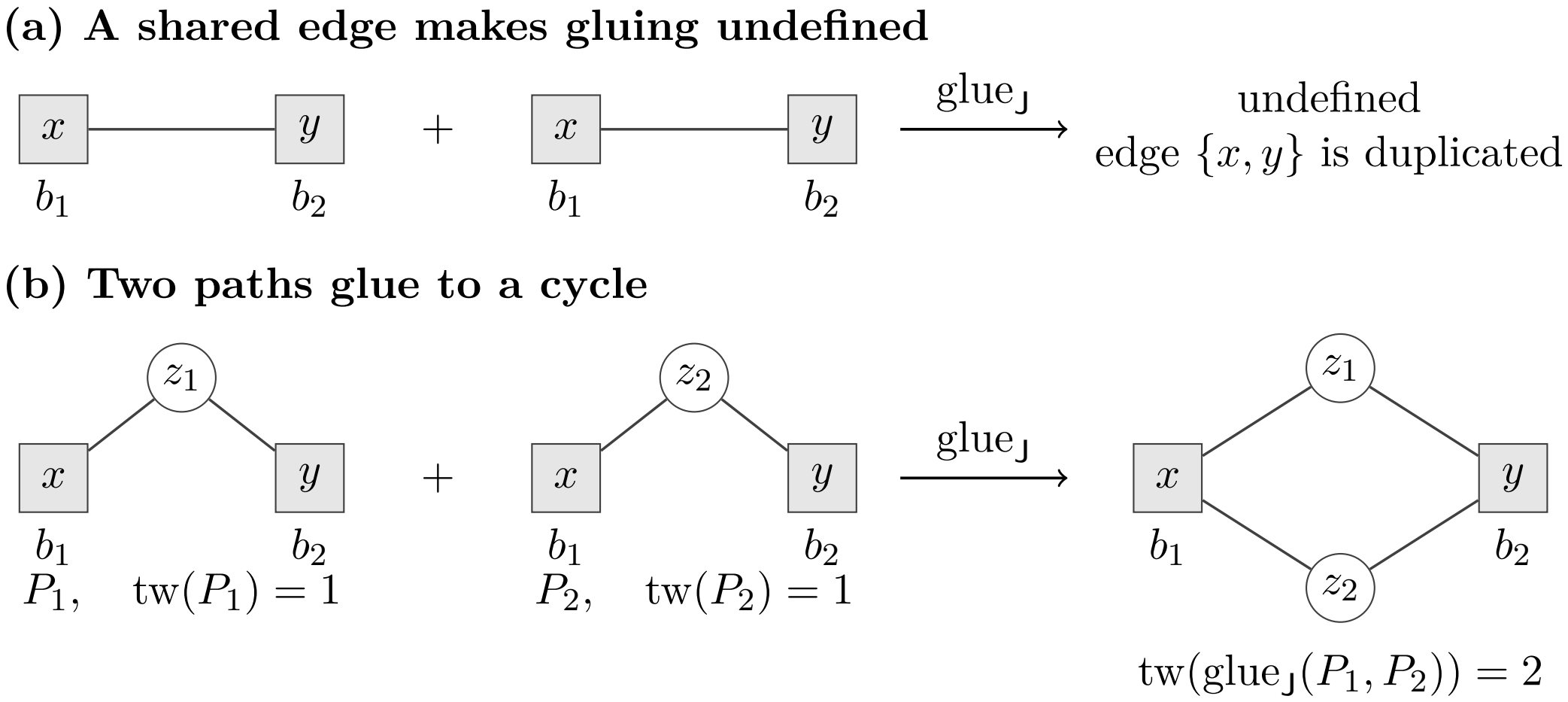
\begin{figure}[tbp]
\centering
\begin{tikzpicture}[x=.98cm,y=.84cm,font=\normalsize,
  vertex/.style={circle,draw=black!75,fill=white,minimum size=6mm,inner sep=1pt},
  boundary/.style={rectangle,draw=black!75,fill=black!10,minimum size=6mm,inner sep=1pt},
  edge/.style={draw=black!75,line width=.65pt},
  heading/.style={anchor=west,font=\normalsize\bfseries}]

\node[heading] at (0,5.6) {(a) A shared edge makes gluing undefined};
\node[boundary,label=below:$b_1$] (ax1) at (.6,4.55) {$x$};
\node[boundary,label=below:$b_2$] (ay1) at (2.9,4.55) {$y$};
\draw[edge] (ax1) -- (ay1);
\node at (4.05,4.55) {$+$};
\node[boundary,label=below:$b_1$] (ax2) at (5.2,4.55) {$x$};
\node[boundary,label=below:$b_2$] (ay2) at (7.5,4.55) {$y$};
\draw[edge] (ax2) -- (ay2);
\draw[->,line width=.7pt] (8.2,4.55) -- node[above] {$\glue_{\seplabels}$} (9.7,4.55);
\node[align=center] at (12.05,4.55) {undefined\\edge $\{x,y\}$ is duplicated};

\node[heading] at (0,2.9) {(b) Two paths glue to a cycle};
\node[boundary,label=below:$b_1$] (bx1) at (.6,.9) {$x$};
\node[boundary,label=below:$b_2$] (by1) at (2.9,.9) {$y$};
\node[vertex] (bz1) at (1.75,1.95) {$z_1$};
\draw[edge] (bx1) -- (bz1) -- (by1);
\node at (1.75,-.3) {$P_1,\quad\tw(P_1)=1$};
\node at (4.05,.9) {$+$};
\node[boundary,label=below:$b_1$] (bx2) at (5.2,.9) {$x$};
\node[boundary,label=below:$b_2$] (by2) at (7.5,.9) {$y$};
\node[vertex] (bz2) at (6.35,1.95) {$z_2$};
\draw[edge] (bx2) -- (bz2) -- (by2);
\node at (6.35,-.3) {$P_2,\quad\tw(P_2)=1$};
\draw[->,line width=.7pt] (8.2,.9) -- node[above] {$\glue_{\seplabels}$} (9.7,.9);
\node[boundary,label=below:$b_1$] (cx) at (10.6,.9) {$x$};
\node[boundary,label=below:$b_2$] (cy) at (13.7,.9) {$y$};
\node[vertex] (cz1) at (12.15,2.05) {$z_1$};
\node[vertex] (cz2) at (12.15,-.25) {$z_2$};
\draw[edge] (cx) -- (cz1) -- (cy) -- (cz2) -- (cx);
\node at (12.15,-1.15) {$\tw(\glue_{\seplabels}(P_1,P_2))=2$};
\end{tikzpicture}
\caption{Gluing in Example~\ref{ex:saturation}, with shared boundary-label set ${\seplabels}=\{b_1,b_2\}$. Squares are boundary vertices and circles are internal vertices. Gluing identifies equally named boundary vertices and keeps internal vertices distinct. In (a), both operands contain the same boundary edge, so the operation is undefined. In (b), two copies $P_1,P_2$ of $P$ form the simple cycle $xz_1yz_2x$. Its state is needed for collections even when the target width is $k=1$.}
\label{fig:saturation-example}
\end{figure}

%% file: sections/06_complexity.tex
\section{Counting complexity}
\label{sec:complexity}
Proposition~\ref{prop:compiled-interface} supplies the finite state map, and Theorem~\ref{thm:mass} identifies the table values with the exact weighted sums. We bound the cost of building these tables; Section~\ref{sec:sampling} then uses them for exact sampling. Throughout, $\theta=(k,\cC,\psi)$ and $\bar n=n+|\Lambda_k|=n+7(k+1)+1$.

\subsection{Table size and arithmetic complexity}
\label{app:arithmetic-proof}
\begin{definition}[Cost model]
\label{def:cost-model}
Rationals are stored as reduced fractions of integers in binary. An \emph{arithmetic operation} is an addition, subtraction, multiplication, division, or comparison of two stored rationals, and an integer binomial coefficient counts as one stored value. \emph{Bit time} is the number of bit operations of a multitape Turing machine, or equivalently up to polynomial factors of a bit-cost random-access machine, and space is the number of stored bits. The sampler additionally reads independent fair random bits; its \emph{expected} bit time is the expectation of its bit time over these bits. A bound is \emph{fixed-parameter} if it has the form $f(\theta)\operatorname{poly}(n,L)$ for a computable function $f$.
\end{definition}

The numbers of boundary sets, boundary colorings, separator contexts, logical states, and local edge patterns depend only on $\theta$. Each of the two stored tables, $\Gtab$ and $\Utab$, has one unbounded integer coordinate, the number of internal vertices, which ranges from $0$ to $n$. The filtered query $\Ptab$ requires no additional table. Thus there are $f(\theta)O(n)$ scalar entries.

The collection recurrence~\eqref{eq:U} sums over parameter-bounded choices of inherited boundary labels and state pairs, and at most $m+1$ choices of the first piece's internal size. The collection tables therefore require $f(\theta)O(n^2)$ arithmetic operations. Each compiled parent transition reads one collection entry and adds a constant-size product of exact values to its output graph entry. The number of transitions depends only on $\theta$, so all graph entries require $f(\theta)O(n)$ arithmetic operations. Each piece query tests its finite indices and reads one graph entry. The total arithmetic bound is consequently
\begin{equation}
\label{eq:arithmetic-bound}
f(\theta)O(n^2).
\end{equation}

Binomial coefficients are evaluated as integers, without enumerating the output label subsets they count. At size $m$, retain only rows $m$ and $m-1$ of Pascal's triangle. Updating these rows over all sizes uses $O(n^2)$ additions and $O(n)$ extra integers. This implementation preserves the linear scalar storage bound. For sampling, any required row can be generated on demand from $\binom t0=1$ and $\binom t{r+1}=\binom tr(t-r)/(r+1)$, using exact division.

\subsection{Bit complexity}
\label{sec:bit-complexity}
The arithmetic bound must be combined with a bound on the lengths of the stored rationals. The numerical tables contain collections and candidate parents that can have treewidth greater than $k$, but their treewidth is still bounded in terms of $k$.

\begin{lemma}[Numerical width and bit length]
\label{lem:sharper-bits}
Every graph counted by a numerical table, and every candidate parent formed by the numerical parent recurrence, has treewidth at most $2k+2$. All table values and arithmetic intermediates have $O_\theta(\bar n(L+\log\bar n))$-bit numerators and denominators.
\end{lemma}
\begin{proof}
Pieces have treewidth at most $k$. For a collection with separator $S$, add $S$ to every bag of the pieces' decompositions and join them to a central bag $S$. This gives a decomposition of width at most $k+|S|\le2k+2$ and also covers any edges added inside $S$. Forgetting boundary labels changes no edges. A graph of treewidth at most $\auxwidth=2k+2$ on at most $\bar n$ vertices has at most $\auxwidth\bar n$ edges. Thus, on any prescribed vertex set of size at most $\bar n$, the number of possible colored graphs in a numerical entry is at most
\[
|\cC|^{\bar n}\sum_{e=0}^{\min\{\binom{\bar n}{2},\auxwidth\bar n\}}
\binom{\binom{\bar n}{2}}{e}
\le 2^{O_\theta(\bar n\log\bar n)}.
\]
Indeed, the sum has at most $\auxwidth\bar n+1$ terms, each at most $\bar n^{2\auxwidth\bar n}$. A partial weight has at most $\bar n$ vertex factors and $\auxwidth\bar n$ edge factors, so put $M=(2k+3)\bar n$.

Let $\weightdenominator$ be the product of the positive denominators of all input weights, with zero represented as $0/1$. Each completed table value has a denominator dividing $\weightdenominator^M$. The graph-count bound above and the at most $M$ factors per graph give $O_\theta(\bar n(L+\log\bar n))$ bits for its numerator and denominator. A recurrence summand multiplies at most two child values, an integer allocation coefficient, and local weight factors; its denominator, and that of any partial sum, divide $\weightdenominator^{3M}$. The same bit bound therefore holds for arithmetic intermediates when fractions are reduced after each operation. Appendix~\ref{app:bit-complexity} gives the detailed estimates.
\end{proof}

Write
\begin{equation}
\label{eq:bit-length}
\bitlengthbound=O_\theta\!\left(\bar n(L+\log\bar n)\right).
\end{equation}
Schoolbook arithmetic on $O(\bitlengthbound)$-bit integers costs $O(\bitlengthbound^2)$ bit operations. Combining this with~\eqref{eq:arithmetic-bound}, table construction takes
\begin{equation}
\label{eq:counting-bit-time}
f(\theta)\bar n^2\bitlengthbound^2
\le f(\theta)\bar n^4(L+\log\bar n)^2
\end{equation}
bit operations. The tables and streamed binomial rows use $f(\theta)\bar n\bitlengthbound=f(\theta)\bar n^2(L+\log\bar n)$ bits. The final sum over accepting states fits within these bounds.

The width bound in Lemma~\ref{lem:sharper-bits} concerns the \emph{numerical} tables and their candidate parents. It is not a width restriction on the representative graphs generated during saturation. The construction and storage of those representatives have computable bounds depending only on $\theta$ and are included in $f$.

%% file: sections/07_sampling.tex
\section{Exact sampling}
\label{sec:sampling}
The completed tables support exact sampling by reversing the recurrences and choosing each branch in proportion to its contribution. We prove the resulting distribution and bound the expected cost of one sample. We retain $\theta=(k,\cC,\psi)$ and $\bar n=n+7(k+1)+1$ from Section~\ref{sec:complexity}, and use the bit-length bound $\bitlengthbound$ in~\eqref{eq:bit-length}.

At a positive table entry $Z=\sum_b w_b\prod_i Z_{b,i}$, the factor $w_b$ includes the branch's local weight and label-allocation coefficient. Choose branch $b$ with probability $w_b\prod_i Z_{b,i}/Z$, allocate its output labels uniformly among the allocations counted by the coefficient, and sample the children independently on those label sets. At the root, choose an accepting state $\tau$ with probability $\Gtab_\varnothing(n,\tau)/Z_{k,n}(\psi)$. The following two mutually recursive procedures implement these choices.

\begin{algorithm}[!t]
\DontPrintSemicolon
\SetKwProg{Fn}{Function}{:}{}
\SetKwFunction{SampleGraph}{SampleGraph}
\SetKwFunction{SampleCollection}{SampleCollection}
\KwIn{The input, compiled state map, and completed tables of Algorithm~\ref{alg:counting}}
\KwOut{A graph $(H,\chi)$ drawn proportionally to $W(H,\chi)$, or no positive-weight model}
$Z\gets\sum_{\tau:\operatorname{acc}(\tau)}\Gtab_\varnothing(n,\tau)$\;
\lIf{$Z=0$}{\Return{no positive-weight model}}
Choose an accepting $\tau$ with mass $\Gtab_\varnothing(n,\tau)$\;
\Return{\SampleGraph{$\varnothing,[n],\tau$}}\;
\BlankLine
\Fn{\SampleGraph{${\bdrylabels},\mathcal L,\tau$}}{
  \If{$\mathcal L=\varnothing$}{
    Choose ${\labelpattern}$ among the summands of~\eqref{eq:G-base} for state $\tau$, with mass $\omega_{\chi_{\bdrylabels}}({\labelpattern})$\;
    \Return{$H_{{\bdrylabels},{\labelpattern}}$}\;
  }
  $m\gets|\mathcal L|$\;
  Choose $(\gamma,{\labelpattern},{\collectionstate})\in\mathcal R_{\bdrylabels}(\tau)$, $|{\newlabels}|\le m$, with mass
  $\binom{m-1}{|{\newlabels}|-1}\localweight_\gamma({\labelpattern})\Utab_\gamma({\bdrylabels}\setminus {\oldseplabels},m-|{\newlabels}|,{\collectionstate})$\;
  Choose uniformly ${\newoutputs}\subseteq \mathcal L$ with $|{\newoutputs}|=|{\newlabels}|$ and $\min \mathcal L\in {\newoutputs}$;
  let $\eta:{\newlabels}\to {\newoutputs}$ be the increasing bijection\;
  $H\gets$ \SampleCollection{$\gamma,{\bdrylabels}\setminus {\oldseplabels},\mathcal L\setminus {\newoutputs},{\collectionstate}$}\;
  $H\gets\forget_{\newlabels}(\add_{{\labelpattern}}(H))$\;
  Rename $v_s$ to $\eta(s)$ for every $s\in {\newlabels}$; \Return{$H$}\;
}
\BlankLine
\Fn{\SampleCollection{$\gamma,{\inheritedlabels},\mathcal L,\tau$}}{
  $m\gets|\mathcal L|$\;
  \lIf{${\inheritedlabels}=\varnothing$ and $m=0$}{\Return{$K^0_{{\seplabels}}$}}
  Choose $({\inheritedlabels}_1,{m_1})\in\mathcal A({\inheritedlabels},m)$ and a pair $(\tau_1,\tau_2)$ with
  $\glue_{{\seplabels}}(\tau_1,\tau_2)=\tau$, with mass
  $\alloc_{\inheritedlabels}(m,{m_1})\Ptab_\gamma({\inheritedlabels}_1,{m_1},\tau_1)\Utab_\gamma({\inheritedlabels}\setminus {\inheritedlabels}_1,m-{m_1},\tau_2)$\;
  Choose uniformly an ${m_1}$-subset ${\pieceoutputs}\subseteq \mathcal L$, requiring $\min \mathcal L\in {\pieceoutputs}$ if ${\inheritedlabels}=\varnothing$\;
  $H_1\gets$ \SampleGraph{${\seplabels}\cup {\inheritedlabels}_1,{\pieceoutputs},\tau_1$}\;
  $K_2\gets$ \SampleCollection{$\gamma,{\inheritedlabels}\setminus {\inheritedlabels}_1,\mathcal L\setminus {\pieceoutputs},\tau_2$}\;
  \Return{$\glue_{{\seplabels}}(H_1,K_2)$}\;
}
\caption{Exact sampling from the graph and collection tables.}
\label{alg:sampling}
\end{algorithm}

Algorithm~\ref{alg:sampling} applies the recursive sampling method~\cite{FZV1994} to the completed tables. Using the boundary vertices $V_{{\labelsubset}}=\{v_b:b\in {\labelsubset}\}$ of Section~\ref{app:label-conventions}, $\mathsf{SampleGraph}({\bdrylabels},\mathcal L,\tau)$ returns a graph on $V_{{\bdrylabels}}\dotcup \mathcal L$, and $\mathsf{SampleCollection}(\gamma,{\inheritedlabels},\mathcal L,\tau)$ returns one on $V_{{\seplabels}\cup {\inheritedlabels}}\dotcup \mathcal L$. Here $\mathcal L$ is the prescribed set of internal output labels, so the returned graph $H$ has $\interior{H}=\mathcal L$, and $\gamma=({\bdrylabels},{\oldseplabels},{\newlabels},{\labelcolor})$. Boundary colors are determined by the state or context and remain suppressed in table notation.

Each weighted choice is proportional to its stated mass. Zero-mass choices are excluded, so recursive calls always request positive table entries. Child calls use independent randomness. A positive filtered value $\Ptab$ is sampled directly through $\Gtab$.

The graph call restores the local edges and forgets ${\newlabels}$ before renaming the newly internal vertices. The collection call allocates the anchored piece's labels and glues the independently sampled children. These choices implement the summands of~\eqref{eq:G-recurrence} and~\eqref{eq:U}, including their label-allocation coefficients. Theorem~\ref{thm:mass} gives each output exactly one expanded description.

\begin{theorem}
\label{thm:sampling}
If $Z_{k,n}(\psi)>0$, Algorithm~\ref{alg:sampling} outputs each colored labeled graph $(H,\chi)$ in the sum defining $Z_{k,n}(\psi)$ with probability $W(H,\chi)/Z_{k,n}(\psi)$.
\end{theorem}
\begin{proof}
An output graph of weight zero has a zero local factor in its unique description, so that description is never selected. Now fix a positive-weight output graph and its unique recursive description from Theorem~\ref{thm:mass}, including the actual output-label allocations. Along that description, every child table value in a parent branch probability cancels the denominator in the corresponding child conditional probability. Uniform allocation of output labels cancels the binomial coefficients. The remaining numerator is the product of all local vertex and edge weights, which equals $W(H,\chi)$ by unique ownership. The root denominator is $Z_{k,n}(\psi)$. Theorem~\ref{thm:mass} also shows that every admissible graph has exactly this one description and that no other graph is produced. Zero-mass branches are never selected, so every conditional distribution encountered in the argument is defined.
\end{proof}

Next, let us bound the expected bit complexity of one sample.
The weighted choices in Algorithm~\ref{alg:sampling} can be implemented exactly with independent fair random bits. Multiplying rational branch masses by a common denominator gives nonnegative integer masses; a uniform integer in their total range selects a branch. Rejection when generating this bounded integer needs fewer than two attempts in expectation. Fixed-size label subsets can be selected by a sequential scan, including the least label first when required. Appendix~\ref{app:sampling-runtime} gives both procedures and their bit bounds.

A polynomial number of table entries does not by itself bound the size of an expanded recursive sample. The following argument uses the progress property of the separators and the nonemptiness of every component.

\begin{lemma}
\label{lem:sampling-calls}
A complete sample from the empty boundary with $n$ internal vertices uses $O_k(n)$ graph and collection calls in total.
\end{lemma}
\begin{proof}
Form a rooted tree whose vertices are graph calls and whose children are the graph calls for the component pieces of each positive-size parent. A piece request through $\Ptab$ is such a graph call. A parent $v$ with internal size $m_v>0$ selects $j_v\ge1$ internal vertices for its separator. Its children have disjoint internal label sets, and
\[
m_v=j_v+\sum_{w\text{ a child of }v}m_w.
\]
Zero-size graph calls have no children. Summing the identity over positive-size calls cancels the positive child sizes and gives $\sum_v j_v=n$. There are therefore at most $n$ positive-size graph calls.

A component child with internal size zero still has a vertex outside the shared separator. Such a vertex must be an inherited old boundary vertex. Different components of one parent contain disjoint sets of these vertices, so there are at most $6(k+1)$ zero-size children per positive parent. This bounds all graph calls by $O_k(n)$.

The anchored collection recursion removes one actual component at a time. A parent with $p$ components opens $p$ nonempty collection calls and one empty-collection base. Summing $p$ over all parents counts their component children, already bounded above. Thus the collection calls also total $O_k(n)$. For $n=0$, only the root graph base is required.
\end{proof}

Each visited entry has at most $f(\theta)O(\bar n)$ branches. Recomputing their masses and selecting one costs $f(\theta)O(\bar n\bitlengthbound^2)$ bit operations in expectation. Generating binomial rows when needed, allocating output labels, and maintaining vertex lists and an adjacency matrix fit within this conservative bound. Lemma~\ref{lem:sampling-calls} therefore gives, after table construction, expected per-sample bit time
\[
f(\theta)\bar n^2\bitlengthbound^2
\le f(\theta)\bar n^4(L+\log\bar n)^2.
\]
Rejection is used only for bounded-integer generation, not for discarding completed graphs that fail the specification. If the root total is zero, the algorithm reports that no positive-weight model exists. Together with Proposition~\ref{prop:compiled-interface} and Theorem~\ref{thm:mass}, these bounds complete the proof of Theorem~\ref{thm:main}.

%% file: sections/08_extension_and_limitation.tex
\section{Symmetric edge weights and forbidden pairs}
\label{app:weights-evidence}
We first allow one common weight for present edges and another for absent edges, as in weighted model counting. We then show that specifying forbidden pairs of output labels makes model nonemptiness and exact counting hard for suitable fixed first-order sentences, even when every output graph is a forest.

\subsection{Symmetric true/false edge weights}
\label{app:true-false}
For nonnegative rationals $a,b$ shared by all unordered pairs of distinct vertices and vertex-color weights $\lambda_c$, the \emph{true/false weight} of a colored graph on $[n]$ is
\[
W_{\mathrm{tf}}(G,\chi)=\Bigl(\prod_{v\in[n]}\lambda_{\chi(v)}\Bigr)\,a^{|E(G)|}\,b^{\binom n2-|E(G)|}.
\] Here \emph{symmetric} means that the pair weights are independent of the output labels and colors. Define the corresponding partition function by
\[
Z^{\mathrm{tf}}_{k,n}(\psi)=
\sum_{\substack{V(G)=[n],\ \chi:[n]\to\cC\\
\tw(G)\le k,\ (G,\chi)\models\psi}}
W_{\mathrm{tf}}(G,\chi).
\]
Write $L_{\mathrm{tf}}$ for the total binary encoding length of $a,b$ and the $\lambda_c$. We retain the conventions $0^0=1$ and empty products equal to one.

\begin{corollary}
\label{cor:true-false}
For $\theta=(k,\cC,\psi)$, the partition function $Z^{\mathrm{tf}}_{k,n}(\psi)$ is computable in $f(\theta)\operatorname{poly}(n,L_{\mathrm{tf}})$ bit time and space. When it is positive, exact sampling with probabilities proportional to $W_{\mathrm{tf}}$ takes expected $f(\theta)\operatorname{poly}(n,L_{\mathrm{tf}})$ bit time per sample.
\end{corollary}
\begin{proof}
Suppose first that $b>0$. Set $\beta_{c,d}=a/b$ for every $c,d\in\cC$, keeping the vertex weights $\lambda_c$. Then
\[
W_{\mathrm{tf}}(G,\chi)=b^{\binom n2}W(G,\chi),
\qquad
Z^{\mathrm{tf}}_{k,n}(\psi)=b^{\binom n2}Z_{k,n}(\psi).
\]
Apply Theorem~\ref{thm:main} with these edge weights and multiply its output by the common prefactor. Its two tables $\Gtab$ and $\Utab$ and their recurrences are unchanged. The prefactor is positive and independent of the graph and coloring, so it cancels from sampling probabilities. The ratios have $O(L_{\mathrm{tf}})$ bits and the prefactor has $O(n^2L_{\mathrm{tf}})$ bits; computing them and the final product preserves the stated polynomial bit bound. This case includes $a=0$.

If $b=0$, every graph with a missing edge has weight zero. Only the complete graph $K_n$ can contribute. For $n\ge1$, $\tw(K_n)=n-1$: a single bag gives the upper bound, and the occurrence subtrees of its vertices in any tree decomposition intersect pairwise. These subtrees have a common node. Indeed, root the decomposition tree and choose a deepest topmost node among the subtrees; the path to an intersection with any other subtree forces that node to lie in the other subtree as well. Thus some bag contains all $n$ vertices, proving the lower bound.

Consequently, $n>k+1$ gives partition function zero. For $n\le k+1$, enumerate the $|\cC|^n$ colorings of $K_n$, test $\psi$, and sum their weights $W_{\mathrm{tf}}$. The number and sizes of these candidates depend only on $\theta$, and their weight arithmetic has polynomial cost in $L_{\mathrm{tf}}$. If the sum is positive, sample a coloring proportionally using the exact integer-choice procedure of Appendix~\ref{app:sampling-runtime}. This also covers $a=0$ and $n=0$ under the stated conventions.
\end{proof}

For one color with vertex weight one, setting $a=p$ and $b=1-p$ for rational $p\in[0,1]$ gives the Erd\H{o}s--R\'enyi distribution $G(n,p)$ conditioned on $\tw(G)\le k$ and $G\models\psi$, whenever this event has positive probability. The corollary uses one common absent-edge weight; it makes no claim about arbitrary pair-dependent absent-edge weights.

\subsection{Hardness with forbidden edges}
\label{app:evidence-hardness}
First-order formulas use individual variables and quantification only. A set $E^-\subseteq\binom{[n]}2$ of \emph{negative edge evidence} forbids its pairs: an output graph $G$ must satisfy $E(G)\cap E^-=\varnothing$, while every other pair remains free. The input is $n$ in unary and the list $E^-$, and only the output graph has a treewidth bound. We use one color and unit weights. The graph of allowed pairs $([n],\binom{[n]}2\setminus E^-)$ has no width restriction.

Let $\varphi_{\mathrm{path}}$ be the fixed first-order sentence asserting that exactly two vertices have degree one and every other vertex has degree two, and let $\varphi_{\mathrm{match}}$ assert that every vertex has degree one. Under the width-one restriction these sentences describe spanning paths and perfect matchings, respectively. They use no output labels as constants; their explicit formulas appear in Appendix~\ref{app:evidence-proof}.

\begin{proposition}
\label{prop:evidence-hardness}
For graphs on $[n]$ of treewidth at most one respecting input negative edge evidence, model nonemptiness for $\varphi_{\mathrm{path}}$ is NP-complete and model counting for $\varphi_{\mathrm{match}}$ is $\#\mathrm P$-complete under polynomial-time Turing reductions. Both statements hold with one color and unit weights.
\end{proposition}

\emph{Reduction ideas.} Given a graph $H$, forbid precisely its nonedges. A width-one model of $\varphi_{\mathrm{path}}$ is then a Hamiltonian path in $H$. For counting, allow only the edges of a bipartite graph encoded by a zero--one matrix; the models of $\varphi_{\mathrm{match}}$ are exactly its perfect matchings, counted by the permanent. Appendix~\ref{app:evidence-proof} gives the full reductions and the membership arguments.

\begin{remark}[Three evidence regimes]
\label{rem:evidence-regimes}
Fix $k$ and $\psi$ and take one color and unit weights. Evidence designates selected unordered pairs as edges or nonedges and leaves the remaining pairs free. Only the output graph is required to have treewidth at most $k$.
\begin{enumerate}
    \item \emph{No evidence.} Theorem~\ref{thm:main} gives polynomial-time exact counting. When the count is positive, it also gives exact uniform sampling in expected polynomial time.
    \item \emph{Partial evidence.} The worst case is hard even when the evidence only forbids pairs: Proposition~\ref{prop:evidence-hardness} proves NP-completeness of nonemptiness for $\varphi_{\mathrm{path}}$ and $\#\mathrm P$-completeness of counting for $\varphi_{\mathrm{match}}$. The graph of permitted pairs can have unbounded treewidth, even though every output is a forest. These statements concern particular fixed sentences, not every $\psi$.
    \item \emph{Full evidence.} Specifying every pair determines a single graph $G$. Test $\tw(G)\le k$ and, if this holds, $G\models\psi$ using bounded-treewidth recognition and Courcelle's theorem~\cite{Bodlaender1996,Courcelle1990}. The count is one if both tests pass and zero otherwise; in the positive case the unique sample is $G$. These tasks take polynomial time, including reading the evidence.
\end{enumerate}
\end{remark}

Proposition~\ref{prop:evidence-hardness} rules out extending Theorem~\ref{thm:main} to arbitrary negative edge evidence with polynomial dependence on $n$ and the evidence length while keeping only $(k,\cC,\psi)$ as parameters, unless $\mathrm P=\mathrm{NP}$; its counting part gives the corresponding obstruction unless $\mathrm{FP}=\#\mathrm P$. Assigning pair-dependent edge weights zero on forbidden pairs and one elsewhere gives the same obstruction for exact weighted sums. The reductions use no required edges and do not assert hardness for every fixed sentence or for positive evidence alone.

%% file: sections/09_discussion.tex
\section{Conclusion and discussion}
\label{sec:conclusion}
Our algorithm combines unique recursive descriptions with finite logical summaries to count labeled graphs of bounded treewidth subject to $\MSO$ constraints and sample them exactly. The separator tests and label-allocation rules ensure that each graph contributes once; the two tables aggregate these contributions by size and state. This gives quadratic arithmetic complexity for fixed $\theta$, including nonnegative rational weights depending only on colors. A concrete open question is whether labeled partial $k$-trees can be counted with an elementary, or even $2^{\mathrm{poly}(k)}$, dependence on $k$. Replacing $\MSO$ types by hand-crafted states, such as the characteristics of partial tree decompositions used by Bodlaender and Kloks~\cite{BodlaenderKloks1996} together with connectivity information about the boundary for the separator tests, may give such a bound.

A direct future extension is to $\mathrm{CMSO}_2$, which adds tests $|X|\equiv r\pmod{\mu}$ for vertex or edge sets $X$ and fixed integers $\mu\ge2$ and $0\le r<\mu$. Finite types and their composition are classical for this logic~\cite{Courcelle1990}: types of fixed quantifier rank also record the residues of set sizes for the finitely many moduli occurring in $\psi$, and under gluing these sizes add after correcting for shared boundary vertices. We expect the saturation, counting, and sampling arguments to carry over with the same form of complexity bounds. A further extension concerns relational vocabularies of bounded arity with a treewidth bound on the Gaifman graph, the usual setting of WFOMC; we have not worked out this case.

Bounded clique-width provides another direction. Its constructions use a bounded number of temporary vertex labels, with operations for creating vertices, taking disjoint unions, relabeling, and adding all edges between two label classes. These operations support finite-state methods for $\mathrm{MSO}_1$, which quantifies over vertices and vertex sets~\cite{CourcelleMakowskyRotics2001}. Can one count and uniformly sample all graphs on $[n]$ of clique-width at most $k$ satisfying a given $\mathrm{MSO}_1$ sentence in fixed-parameter time, with $k$ and the sentence as parameters? Counting construction expressions would count the same graph many times. One possible route follows Remark~\ref{rem:principle}: select a unique expression for each graph whose label-free part finite states can recognize and whose remaining choices are least-label selections.

Planar graphs and graphs of any fixed maximum degree form nowhere-dense classes. For every fixed radius $r$, such a class excludes some clique as a minor formed by contracting disjoint connected subgraphs of radius at most $r$. Grohe, Kreutzer, and Siebertz give almost-linear-time algorithms for checking first-order properties on supplied graphs in these classes~\cite{GroheKreutzerSiebertz2017}. Graph generation faces a further obstacle. Dawar and Kopczy\'nski show that the sets of model sizes of fixed first-order sentences on colored graphs of maximum degree at most three include every set of integers $N$ decidable in nondeterministic time $O(N)$~\cite[Corollary~4.2]{DawarKopczynski2017}. With unit weights, the number of labeled models on $[n]$ is positive exactly when $n$ is such a model size, so exact counting for these classes already decides such sets. This suggests asking which additional restrictions on the graph class and the logical sentence permit efficient exact counting and sampling of all labeled graphs of a prescribed size.

%% file: appendices/a_structural_proofs.tex
\section{Structural separator proofs}
\label{app:structural-proofs}
This appendix supplies the balanced-partition and uncrossing arguments used in Section~\ref{sec:canonical-description}. Throughout, $(H,\chi,\iota)$ is a colored ${\bdrylabels}$-boundaried graph, $\partial H=\iota({\bdrylabels})$, $\interior{H}=V(H)\setminus\partial H$, and $b=|{\bdrylabels}|$.

\subsection{Existence of a feasible boundary partition}
\label{app:canonical-choice}
The existence argument uses a tree decomposition of the parent, as defined in Definition~\ref{def:tree-decomposition}.

A piece retains the separator and the old boundary vertices in its component. To keep its boundary bounded, we separate the old boundary into two balanced terminal sets. 
\emph{Eligibility} fixes the permitted split of labels; \emph{feasibility} asks whether the graph admits a separator realizing it. The balanced-separator argument below includes the grouping step needed for the exact threshold $\lfloor2b/3\rfloor$ in the eligibility condition of Section~\ref{sec:feasible-partitions}.

\begin{proof}[Proof of Lemma~\ref{lem:balanced}]
Take a tree decomposition $(T,(X_t)_t)$ of width at most $k$ and assign each old boundary vertex to one bag containing it. This gives the nodes of $T$ nonnegative integer weights of total $b$.

We find a node $z$ such that every component of $T-z$ has weight at most $b/2$. Start at any node. Whenever a component of $T$ minus the current node has weight greater than $b/2$, move to the neighbor of the current node in that component. After such a move, the component containing the previous node has weight less than $b/2$, so the walk never uses an edge twice in succession. It therefore ends in the finite tree $T$ at a node with the required property. For $b=0$ any node works, and the empty graph uses a single empty bag.

The bag $X_z$ has size at most $k+1$. For a vertex outside ${X_z}$, the bags containing it form a subtree avoiding $z$, and the subtrees of adjacent vertices intersect. Hence each component of $H-{X_z}$ lies in the bags of a single component of $T-z$. The number of old boundary vertices in it, which we call its \emph{load}, is at most the weight of that component of $T-z$, hence at most $b/2$.

The loads are integers, each at most $b/2$, with total ${\totalload}\le b$. We place the components into two groups of load at most $2b/3$ each. If ${\totalload}\le2b/3$, take all components as the first group. Otherwise, if some component has load at least $b/3$, take it alone as the first group; the remaining components then have load at most $b-b/3=2b/3$. In the remaining case every load is below $b/3$. Add components to the first group until its load first reaches $b/3$. The group then has load below $2b/3$, and the rest has load at most $b-b/3$. Since loads are integers, each group has load at most $\lfloor2b/3\rfloor$.

Let ${\oldseplabels}=\iota^{-1}({X_z})$, and let ${\leftlabels},{\rightlabels}\subseteq {\bdrylabels}\setminus {\oldseplabels}$ be the labels whose boundary vertices lie in the first and second group, respectively. Then $|{\oldseplabels}|\le|{X_z}|\le k+1$, so $P=({\oldseplabels},{\leftlabels},{\rightlabels})$ is eligible. It is feasible, witnessed by $Y={X_z}\setminus\partial H\subseteq \interior{H}$. Indeed $|Y|\le (k+1)-|{\oldseplabels}|$, and $Y$ separates $\iota({\leftlabels})$ from $\iota({\rightlabels})$ in $H-\iota({\oldseplabels})$ because every component of $H-{X_z}$ meets at most one of the two groups.
\end{proof}

\subsection{Uniqueness of the farthest minimum separator}
\label{app:canonical-separator}

We prove Lemma~\ref{lem:canonical} from Section~\ref{sec:canonical-description}; the argument also covers empty terminal sets.

\begin{proof}[Proof of Lemma~\ref{lem:canonical}]
If $T_1$ or $T_2$ is empty, the empty set is the unique minimum separator, and the claim holds. Assume both are nonempty.

For a vertex set $U\subseteq V(G)$, let $N_G[U]$ be its closed neighborhood and $N_G(U)=N_G[U]\setminus U$ its external neighborhood. For $U,V\subseteq V(G)$, the relations $N_G[U\cup V]=N_G[U]\cup N_G[V]$ and $N_G[U\cap V]\subseteq N_G[U]\cap N_G[V]$, together with $|U\cup V|+|U\cap V|=|U|+|V|$, give
\begin{equation}
\label{eq:submodular}
|N_G(U\cup V)|+|N_G(U\cap V)|
\le |N_G(U)|+|N_G(V)|.
\end{equation}

Let $\mu$ be the minimum size of a separator. Let $Y$ be a minimum separator with reachable side $L_Y$. A neighbor of $L_Y$ outside $L_Y$ lies in $Y$, since otherwise it would be reachable. Hence $N_G(L_Y)\subseteq Y$. The set $N_G(L_Y)$ is disjoint from $T_1\cup T_2$, and it separates $T_1$ from $T_2$ because every path from $T_1$ to $T_2$ leaves $L_Y$ through $N_G(L_Y)$. By minimality of $|Y|$,
\begin{equation}
\label{eq:boundary-of-shore}
Y=N_G(L_Y).
\end{equation}
A minimum separator is therefore determined by its reachable side.

Now let $Y_1,Y_2$ be minimum separators with reachable sides $L_1,L_2$. Both $L_1\cup L_2$ and $L_1\cap L_2$ contain $T_1$ and are disjoint from $T_2$. By \eqref{eq:boundary-of-shore}, $N_G[L_i]=L_i\cup Y_i$ is disjoint from $T_2$ for $i=1,2$. It follows that $N_G(L_1\cup L_2)\subseteq Y_1\cup Y_2$ and $N_G(L_1\cap L_2)\subseteq(L_1\cup Y_1)\cap(L_2\cup Y_2)$ are disjoint from $T_2$, and they are disjoint from $T_1$ because $T_1\subseteq L_1\cap L_2$. Both boundaries therefore separate $T_1$ from $T_2$, and each has size at least $\mu$. Inequality~\eqref{eq:submodular} bounds the sum of their sizes by $2\mu$, so both have size exactly $\mu$.

Every vertex of $L_1\cup L_2$ is joined to $T_1$ by a path inside $L_1$ or inside $L_2$, and no path from $T_1$ leaves $L_1\cup L_2$ without meeting $N_G(L_1\cup L_2)$. Hence $L_1\cup L_2$ is the reachable side of the minimum separator $N_G(L_1\cup L_2)$. The reachable sides of minimum separators are thus closed under union. This family is finite and nonempty, so its union is its greatest member, and \eqref{eq:boundary-of-shore} gives the unique separator with this side.
\end{proof}

In Figure~\ref{fig:decomposition-description}, the first feasible partition $P_\star=(\varnothing,\{r\},\{d\})$ has minimum separators $\{2,3\}$, $\{2,5\}$, $\{3,4\}$, and $\{4,5\}$. Their reachable sides from $u$ are $\{u,1\}$, $\{u,1,3\}$, $\{u,1,2\}$, and $\{u,1,2,3\}$, respectively. Thus $Y_{P_\star}=\{4,5\}$. Reachability selects this set without ordering internal vertices, which allows the logical recognition test of Section~\ref{app:recognition-proof}.

%% file: appendices/c_finite_state_proofs.tex
\section{Logical formulas and finite-type composition}
\label{app:logical-proofs}
This appendix gives the logical syntax and the test formulas, including the sentence that recognizes the canonical description in Proposition~\ref{prop:separator-recognition}. We then prove the coding and composition results for Lemmas~\ref{lem:signatures} and~\ref{lem:composition}.

\subsection{Logical conventions and test formulas}
\label{sec:structural-tests}
\label{app:interface-tests}
Formulas use the sorted syntax of graph $\MSO$: individual variables range over vertices or edges, and set variables range over subsets of their declared sort. Either sort may be empty. We also allow vocabularies obtained by adding finitely many vertex constant symbols to $\mathcal V_{\cC}$, each interpreted as a specified vertex. Vertex terms are vertex variables or these constants; edge terms are edge variables. Atomic formulas are equality between individual terms of the same sort, membership in a set of the matching sort, and applications of the predicates in $\mathcal V_{\cC}$. Formulas are built from these atoms and the logical constants $\top,\bot$ by Boolean connectives and existential or universal quantification over individual or set variables. A \emph{sentence} has no free individual or set variables; it may contain constant symbols. There is no order relation or modular cardinality predicate. Overlapping unary predicates can be encoded by a vertex's complete truth profile as its color.

We also use the expanded vocabularies of Section~\ref{app:recognition-proof}. Unless an edge variable is displayed, individual and set variables have vertex sort. Each boundary label $b$ indexes the constant symbol $c_b$, interpreted by the specified boundary map. For tests with additional names ${\newlabels}$, the vocabulary is $\mathcal V_{\cC,{\bdrylabels}\cup {\newlabels}}$, while ${\bdrylabels}$ continues to designate the old boundary.

Satisfaction $\mathcal I,g\models\varphi$ of a formula $\varphi$ under an assignment $g$ in $\mathcal I=\mathcal I(H,\chi,\iota_{\bdrylabels})$ is the standard one for two-sorted monadic second-order logic: individual variables range over the elements of their declared sort, set variables over subsets of that sort, and constants keep their interpretations in $\mathcal I$. Either sort may be empty, in which case its only subset is the empty set. For an existential formula $\exists z\,\varphi$, a value $a$ with $\mathcal I,g[z\mapsto a]\models\varphi$, where $g[z\mapsto a]$ assigns $a$ to $z$ and agrees with $g$ elsewhere, is a \emph{logical witness} for that quantifier. A graph either satisfies a sentence or not, independently of how many witnesses it has.

For a sentence $\varphi$ over $\mathcal V_{\cC,{\bdrylabels}}$, we write $(H,\iota_{\bdrylabels})\models\varphi$ for $\mathcal I(H,\chi,\iota_{\bdrylabels})\models\varphi$ when the coloring is understood. For ${\bdrylabels}=\varnothing$, the vocabulary and structure are the original ones.

All auxiliary predicates below are formula abbreviations. Set notation is expanded through membership formulas; for example,
\[
\begin{aligned}
v\in\iota({\labelsubset})&\equiv\bigvee_{b\in {\labelsubset}}(v=c_b),&
v\in\{u\}&\equiv v=u,\\
v\in(Y\cup Z)&\equiv(v\in Y\lor v\in Z),&
Y\cap Z=\varnothing&\equiv\forall v\,\neg(v\in Y\land v\in Z),\\
Y\subseteq Z&\equiv\forall v\,(v\in Y\Rightarrow v\in Z),&
Y=Z&\equiv\forall v\,(v\in Y\Leftrightarrow v\in Z).
\end{aligned}
\]
The membership expansions for union, disjointness, inclusion, and set equality apply to both vertex sets and edge sets, with individual variables of the matching sort. Here ${\labelsubset}$ is a fixed finite set of labels, so its disjunction is written out when constructing a formula. The notation $\iota(b)$ within a formula abbreviates $c_b$; on an expanded boundary, $\iota^+(b)$ abbreviates the same constant. Set expressions such as $\iota({\labelsubset})$ and $Y\cup Z$ specify membership formulas rather than additional logical terms. All substitutions first rename bound variables to avoid capture. Empty conjunctions and disjunctions mean $\top$ and $\bot$, respectively.

Adjacency is expressed by
\[
\Adj(x,y)\equiv x\ne y\ \land\
\exists e\,(\Inc(e,x)\land\Inc(e,y)).
\]
For a deleted set $Z$, define
\[
\Closed_Z(U)\equiv U\cap Z=\varnothing\ \land\
\forall x\forall y\bigl[(x\in U\land\Adj(x,y)\land y\notin Z)
\Rightarrow y\in U\bigr].
\]
For vertex sets $T,Z$ with $T\cap Z=\varnothing$, reachability from $T$ outside $Z$ is
\[
\Reach_{T,Z}(x)\equiv x\notin Z\ \land\
\forall U\bigl[(T\subseteq U\land\Closed_Z(U))\Rightarrow x\in U\bigr].
\]
The eligible $U$ are exactly the unions of components of $H-Z$ containing all components that meet $T$. Their intersection is the reachable side; when $T=\varnothing$, this intersection is empty. The piece test below uses this reachability formula to express connectivity outside a named separator.

For a fixed subset ${\labelsubset}$ of boundary labels, define
\[
\begin{aligned}
\mathrm{NoEdge}_{\labelsubset}
&\equiv\bigwedge_{\{a,b\}\in\binom{\labelsubset}{2}}\neg\Adj(c_a,c_b),\\
\mathrm{Piece}_{\labelsubset}
&\equiv\mathrm{NoEdge}_{\labelsubset}
\land\exists x\,(x\notin\iota({\labelsubset}))\\
&\qquad{}\land\forall x\forall y\,
\bigl[(x\notin\iota({\labelsubset})\land y\notin\iota({\labelsubset}))
\Rightarrow\Reach_{\{x\},\iota({\labelsubset})}(y)\bigr].
\end{aligned}
\]
Thus the piece test requires a nonempty connected graph outside the designated separator and no edge inside it. Boundary colors and adjacency are recorded by $P_c(c_b)$ and $\Adj(c_a,c_b)$, respectively.

The effective width test is constructed in Section~\ref{app:graph-operations}. Quantifier ranks are measured according to Definition~\ref{def:quantifier-rank}, after expanding all abbreviations above.

\Needspace{4\baselineskip}
\phantomsection\label{app:recognition-formulas}
\begin{proof}[Proof of Proposition~\ref{prop:separator-recognition}]
Fix $k$ and the old boundary labels $\bdrylabels$, the proposed old separator labels $\oldseplabels\subseteq\bdrylabels$, and the nonempty set of new labels $\newlabels\subseteq\Lambda_k\setminus\bdrylabels$. We construct a sentence in the expanded boundary vocabulary and prove that it recognizes the entire canonical description. For correctness, let $(H,\chi,\iota)$ be the parent of a candidate assembly satisfying the naming and ordering conventions of Section~\ref{sec:structural-output}. Assume $\tw(H)\le k$, $|\bdrylabels|\le 6(k+1)$, and $\iota^+(s_1)=\min\interior{H}$, where $s_1$ is the least new label. Lemma~\ref{lem:balanced} guarantees a feasible partition, so the first feasible partition $P_\star$ exists.

Fix an eligible partition $P=({\oldseplabels},{\leftlabels},{\rightlabels})$ of the designated old boundary-label set ${\bdrylabels}$. Put
\[
\Sep_P(Y)\equiv Y\cap\iota({\bdrylabels})=\varnothing\ \land\
\bigwedge_{d\in {\rightlabels}}\neg\Reach_{\iota({\leftlabels}),\iota({\oldseplabels})\cup Y}(\iota(d)).
\]
Feasibility and the canonical choice of Lemma~\ref{lem:canonical} compare separators of bounded size. For each fixed integer $t>0$, define the formula with free vertex-set variable $Y$
\[
\Size_t(Y)\equiv
\exists y_1\cdots\exists y_t\left[
\bigwedge_{1\le i<j\le t}y_i\ne y_j
\ \land\ \forall z\left(z\in Y\Leftrightarrow\bigvee_{i=1}^t z=y_i\right)
\right].
\]
Set $\Size_0(Y)\equiv\forall z\,\neg(z\in Y)$ and $\Size_{<t}(Y)\equiv\bigvee_{0\le r<t}\Size_r(Y)$, so $\Size_{<0}$ is $\bot$. These formulas use only individual quantifiers. Feasibility is the sentence
\[
\Feas_P\equiv
\bigvee_{t=0}^{(k+1)-|{\oldseplabels}|}\exists Y\,(\Sep_P(Y)\land\Size_t(Y)).
\]
For a candidate internal set $Y$, let
\begin{align*}
\Can_{P,t}(Y)\equiv{}&
\Sep_P(Y)\land\Size_t(Y)
\land\neg\exists Z\,(\Sep_P(Z)\land\Size_{<t}(Z))\\
&{}\land\forall Z\Bigl[(\Sep_P(Z)\land\Size_t(Z))\Rightarrow
\forall x\bigl(\Reach_{\iota({\leftlabels}),\iota({\oldseplabels})\cup Z}(x)
\Rightarrow\Reach_{\iota({\leftlabels}),\iota({\oldseplabels})\cup Y}(x)\bigr)\Bigr].
\end{align*}
Let $\Can_P(Y)$ be the disjunction over $0\le t\le (k+1)-|{\oldseplabels}|$. Lemma~\ref{lem:canonical} shows that this formula selects exactly $Y_P$: it requires minimum cardinality and an $\iota({\leftlabels})$-reachable side containing every minimum-separator reachable side.

The formulas $\Sep_P(Y)$ and $\Can_P(Y)$ have the free vertex-set variable $Y$. To test a set specified by boundary names, we quantify $Y$ and specify its members. Thus, for fixed ${\labelsubset}\subseteq {\bdrylabels}\cup {\newlabels}$, the abbreviation $\Can_P(\iota^+({\labelsubset}))$ denotes the sentence
\[
\exists Y\left[
\forall v\left(v\in Y\Leftrightarrow\bigvee_{b\in {\labelsubset}}v=c_b\right)
\land\Can_P(Y)\right].
\]
For nonempty ${\newlabels}=\{s_1<\cdots<s_j\}\subseteq\Lambda_k\setminus {\bdrylabels}$, the separator test used in $\Phi_{{\bdrylabels},{\oldseplabels},{\newlabels}}$ below is the following sentence over $\mathcal V_{\cC,{\bdrylabels}\cup {\newlabels}}$:
\begin{equation}
\label{eq:named-selector-test}
\begin{split}
\mathrm{Sel}_{{\bdrylabels},P,{\newlabels}}\equiv\exists Y\,\Bigl[\Can_P(Y)\land\Bigl(
&\forall v\left(v\in Y\Leftrightarrow\bigvee_{s\in {\newlabels}}v=c_s\right)\\
{}\lor{}&\forall v\left(v\in Y\Leftrightarrow\bigvee_{s\in {\newlabels}\setminus\{s_1\}}v=c_s\right)
\Bigr)\Bigr].
\end{split}
\end{equation}

Let $\prec_{\bdrylabels}$ denote the order of eligible partitions fixed in Section~\ref{sec:feasible-partitions}. The first feasible one is specified by
\[
\operatorname{First}_{{\bdrylabels},P}\equiv
\Feas_P\land\bigwedge_{P'\prec_{\bdrylabels} P}\neg\Feas_{P'}.
\]
Both $\Feas_P$ and $\operatorname{First}_{{\bdrylabels},P}$ are sentences over $\mathcal V_{\cC,{\bdrylabels}}$; only constants indexed by ${\bdrylabels}$ occur in them. They can also be evaluated in the expansion with names ${\bdrylabels}\cup {\newlabels}$, since the additional constants do not occur in these sentences. For each eligible partition $P$, a parent satisfies $\operatorname{First}_{{\bdrylabels},P}$ if and only if $P$ is its first feasible partition. The selector~\eqref{eq:named-selector-test} asserts $\iota^+({\newlabels})=Y_P\cup\{\iota^+(s_1)\}$. The old boundary remains $\iota^+({\bdrylabels})$, so vertices named by ${\newlabels}$ are internal relative to it. Output-label allocation makes $\iota^+(s_1)$ the least internal vertex. This order requirement is an assumption in Proposition~\ref{prop:separator-recognition}; the sentence tests the vertices specified by their boundary constants.

Let $x_\star=\min\interior{H}$ and ${\separatorinternal}=\iota^+({\newlabels})$, so the assumptions give $\iota^+(s_1)=x_\star\in {\separatorinternal}$. The separator test satisfies
\begin{equation}
\label{eq:separator-recognition}
S=S_\star(H,{\bdrylabels})
\quad\Longleftrightarrow\quad
{\oldseplabels}={\oldseplabels[,\star]}\ \land\ (H,\iota^+)\models\mathrm{Sel}_{{\bdrylabels},P_\star,{\newlabels}}
\end{equation}
for $S=\iota({\oldseplabels})\dotcup {\separatorinternal}$. By definition, $S_\star(H,{\bdrylabels})\cap\partial H=\iota_{\bdrylabels}({\oldseplabels[,\star]})$. Once ${\oldseplabels}={\oldseplabels[,\star]}$, the equality $S=S_\star(H,{\bdrylabels})$ is equivalent to ${\separatorinternal}=Y_{P_\star}\cup\{x_\star\}$. Because $x_\star\in {\separatorinternal}$, this holds exactly when $Y_{P_\star}={\separatorinternal}$ or $Y_{P_\star}={\separatorinternal}\setminus\{x_\star\}$. If $x_\star\in Y_{P_\star}$ the union equals $Y_{P_\star}$, and otherwise it adds $x_\star$. The increasing bijection $\eta:{\newlabels}\to {\separatorinternal}$ satisfies $\eta(s_1)=x_\star$, so $\iota^+({\newlabels})={\separatorinternal}$ and $\iota^+({\newlabels}\setminus\{s_1\})={\separatorinternal}\setminus\{x_\star\}$. The two cases are therefore $\Can_{P_\star}(\iota^+({\newlabels}))$ and $\Can_{P_\star}(\iota^+({\newlabels}\setminus\{s_1\}))$, whose disjunction is $\mathrm{Sel}_{{\bdrylabels},P_\star,{\newlabels}}$.

For fixed ${\bdrylabels},{\oldseplabels},{\newlabels}$, define the recognizing sentence by
\[
\Phi_{{\bdrylabels},{\oldseplabels},{\newlabels}}\equiv
\bigvee_{\substack{P=({\oldseplabels},{\leftlabels},{\rightlabels})\\P\text{ is eligible}}}
\bigl(\operatorname{First}_{{\bdrylabels},P}\land\mathrm{Sel}_{{\bdrylabels},P,{\newlabels}}\bigr).
\]
By~\eqref{eq:separator-recognition}, this sentence accepts exactly the canonical separator under the naming hypothesis of Proposition~\ref{prop:separator-recognition}. The outer disjunction ranges over eligible partitions with first part ${\oldseplabels}$. Within $\operatorname{First}_{{\bdrylabels},P}$, the conjunction ranges over all earlier eligible partitions of ${\bdrylabels}$, including those with a different first part. Every free variable in the auxiliary formulas is bound in $\Phi_{{\bdrylabels},{\oldseplabels},{\newlabels}}$. Expanding the auxiliary formulas above therefore yields a sentence over $\mathcal V_{\cC,{\bdrylabels}\cup {\newlabels}}$. These sentences use only the incidence and sort predicates and the boundary constants. Since $|\Lambda_k|=7(k+1)+1$ and the size tests use integers at most $k+1$, enumerating the label choices and expanding the formulas computes the entire family from $k$, with computable bounds on its lengths and quantifier ranks depending only on $k$.

For comparison with the base vocabulary, replace each boundary constant $c_b$ in $\Phi_{{\bdrylabels},{\oldseplabels},{\newlabels}}$ by a distinct fresh vertex variable $x_b$. After renaming bound variables to avoid capture, this gives a formula $\varphi_{{\bdrylabels},{\oldseplabels},{\newlabels}}((x_b)_{b\in {\bdrylabels}\cup {\newlabels}})$ over $\mathcal V_{\cC}$, whose free variables are among the displayed variables. If $g(x_b)=\iota^+(b)$, the substitution semantics gives
\[
\mathcal I(H,\chi,\iota^+)\models\Phi_{{\bdrylabels},{\oldseplabels},{\newlabels}}
\quad\Longleftrightarrow\quad
\mathcal I(H,\chi),g\models\varphi_{{\bdrylabels},{\oldseplabels},{\newlabels}}.
\]
It remains to verify the equivalence for the assembly itself. The canonical description uses $P_\star$ and $S_\star(H,\bdrylabels)$ by definition. Its newly named vertices form $Y_{P_\star}\cup\{\iota^+(s_1)\}$. Hence the disjunct for $P_\star$ is true and the description satisfies $\Phi_{\bdrylabels,\oldseplabels,\newlabels}$.

Conversely, suppose a candidate assembly satisfies the sentence. Its true disjunct must use $P_\star$, since $\operatorname{First}_{\bdrylabels,P}$ excludes every later feasible partition. Equation~\eqref{eq:separator-recognition} then gives $S=S_\star(H,\bdrylabels)$. Each piece is connected and nonempty outside $S$, and gluing identifies vertices only in $S$. Adding the local edges inside $S$ therefore leaves the components of $H-S$ equal to the parts of the pieces outside $S$. For each such component $D$, its piece must be $H[D\cup S]-E(H[S])$, with inherited labels $\iota^{-1}(D)$. The local edge pattern is uniquely determined by $E(H[S])$ and the injective boundary map $\iota^+$. The parent supplies the colors, the increasing assignment fixes the new names, and the anchor convention fixes the order of the pieces. When $H-S$ is empty, the list of pieces is empty and all edges are local. In every case the candidate is the canonical description of $H$.
\end{proof}

\subsection{Effective codes for finite types}
\label{app:type-proofs}
The states and the finite-code guarantee are stated in Section~\ref{sec:finite-types}. Here we give the recursive coding proof.

\begin{proof}[Proof of Lemma~\ref{lem:signatures}]
We define codes by recursion on the remaining rank $t\le q$, for assignments to lists of $q-t$ individual and set variables. A code of remaining rank $0$ records the truth values of all atomic formulas in the listed variables and the constants. A code of remaining rank $t+1$ records these truth values and, for each kind of next variable (an individual or a set variable, of either sort), the set of codes of remaining rank $t$ realized by the extensions of the assignment by one variable of that kind. There are finitely many atomic formulas. Inductively, there are finitely many sets of lower-rank codes, giving a computable bound. Enumerating the elements and subsets of a finite structure computes its code.

Induction on formulas shows that the code determines every formula of the relevant rank: an existential quantifier asks whether a suitable extension code occurs. Conversely, each code has a characteristic formula of that rank. Specify its atomic values and, for each next-variable sort, require every recorded extension code to occur and every extension to have a recorded code. The induction supplies the characteristic formulas for those extensions. Distinct realized codes therefore give distinct types. The construction does not decide satisfiability of arbitrary abstract codes.
\end{proof}

\subsection{Composition under graph operations}
\label{app:composition-proof}
We verify the composition guarantee of Lemma~\ref{lem:composition} for the operations in Table~\ref{tab:operations}, including their definedness conditions.

\begin{proof}[Proof of Lemma~\ref{lem:composition}]
The boundary-color and boundary-edge tests decide whether the operation is defined. For the output type, use the equivalent finite-round game for the codes: a move chooses an individual or a set, and equal extension codes supply a response preserving the remaining code. The terminal condition is agreement on atomic formulas with the chosen variables and constants. Induction on the number of rounds proves this equivalence; it is the usual MSO game characterization~\cite[Theorem~7.7]{Libkin2004}.

For Glue with common labels ${\labelsubset}$, write $\mathcal I_1\oplus\mathcal I_2$ for the disjoint union of the two incidence structures, with constants $c^1_b$ for $b\in{\bdrylabels}_1$ and $c^2_b$ for $b\in{\bdrylabels}_2$. By the Feferman--Vaught theorem for monadic second-order logic~\cite{Makowsky2004}, the rank-$q$ type of $\mathcal I_1\oplus\mathcal I_2$ is determined by the rank-$q$ types of $\mathcal I_1$ and $\mathcal I_2$. The glued structure is obtained from $\mathcal I_1\oplus\mathcal I_2$ by a quantifier-free interpretation. Its domain is defined by $\delta(x)\equiv\bigwedge_{b\in{\labelsubset}}x\ne c^2_b$, which removes the second copies of the shared boundary vertices. Its incidence relation is
\[
\Inc'(e,v)\equiv\Inc(e,v)\lor\bigvee_{b\in{\labelsubset}}\bigl(v=c^1_b\land\Inc(e,c^2_b)\bigr),
\]
which redirects incidences from a removed copy to the retained one. The other predicates are unchanged, since colors agree at identified vertices when the gluing is defined, and the constants of the result are $c^1_b$ for $b\in{\bdrylabels}_1$ and $c^2_b$ for $b\in{\bdrylabels}_2\setminus{\labelsubset}$. To translate a sentence over the glued structure, replace each atom by its defining formula, relativize each individual quantifier to $\delta$, and replace each membership atom $y\in X$ by $y\in X\land\delta(y)$. These replacements add no quantifiers, so a sentence of rank at most $q$ becomes one of rank at most $q$ over $\mathcal I_1\oplus\mathcal I_2$. Hence the type of the glued structure is determined by the types of the operands. For Introduce and AddEdge, match the fresh element with its counterpart, copy its membership in chosen sets, and use the old strategy on the remaining elements and set restrictions. All new incidences are fixed by boundary endpoints. Forgetting restricts the constant vocabulary, and boundary relabeling changes its constant symbols. Both preserve type equivalence.
\end{proof}

%% file: appendices/d_complexity_and_sampling_proofs.tex
\section{Exact arithmetic and random-bit implementation}
\label{app:complexity-proofs}
Section~\ref{sec:complexity} proves the counting complexity bounds, and Section~\ref{sec:sampling} proves the exact sampling distribution and bounds the size of a sampling execution. This appendix supplies the common-denominator estimates used in the bit analysis and the exact implementation of the random choices. Throughout, $\theta=(k,\cC,\psi)$, $\bar n=n+7(k+1)+1$, $M=(2k+3)\bar n$, and $\weightdenominator$ is the product of the positive input-weight denominators, representing a zero weight as $0/1$.

\subsection{Common denominators and arithmetic intermediates}
\label{app:bit-complexity}
By the numerical width bound proved in Lemma~\ref{lem:sharper-bits}, every graph counted by a numerical table has at most $\bar n$ vertices and $(2k+2)\bar n$ edges. Its partial weight contains at most $M$ input factors. For every completed table value $Z$, Theorem~\ref{thm:mass} therefore gives $\weightdenominator^M Z\in\NN$. There are no divisors associated with separator choice, assignment of new boundary labels, or component order: the corresponding descriptions are unique.

On any prescribed vertex set of size at most $\bar n$, the number of colored graphs that can contribute is at most $2^{O_\theta(\bar n\log\bar n)}$, by the edge bound in Lemma~\ref{lem:sharper-bits}. Since $L$ is the total encoding length of the input weights, every input weight and $\weightdenominator$ are at most $2^L$. After expressing $Z$ over $\weightdenominator^M$, its numerator is at most the number of contributing graphs times $2^{2ML}$. The numerator and denominator consequently have $O_\theta(\bar n(L+\log\bar n))$ bits, as in~\eqref{eq:bit-length}. This convention includes the one-bit representation of zero. Restricting the boundary colors, state, or graph class can only decrease the number of summands.

The same order of bit length controls arithmetic intermediates. A recurrence summand contains at most two completed child values, an integer binomial coefficient with $O(\bar n)$ bits, and at most $M$ local weight factors. Its reduced denominator divides $\weightdenominator^{3M}$. The reduced denominator of a partial sum also divides $\weightdenominator^{3M}$, because every summand has a denominator dividing this common integer. Expressing each summand over that denominator and using the child-value and local-weight bounds gives $O(\bitlengthbound)$ bits for its numerator and denominator. Adding at most $f(\theta)O(\bar n)$ nonnegative summands increases the numerator length by only $O_\theta(\log\bar n)$. The temporary products used to add or multiply two reduced fractions have at most a constant multiple of this length. Reducing after each operation therefore keeps every stored or temporary rational within~\eqref{eq:bit-length}.

Schoolbook multiplication, long division, and the Euclidean algorithm on $O(\bitlengthbound)$-bit integers take $O(\bitlengthbound^2)$ bit operations in the cost model of Definition~\ref{def:cost-model}. This justifies the conversion from the arithmetic-operation count to~\eqref{eq:counting-bit-time}, including reduction of the final fraction. Representatives used during saturation are not counted by the numerical tables; their construction and storage have computable parameter bounds and are included in $f$.

\subsection{Exact random choices}
\label{app:sampling-runtime}
All branch choices can be implemented with the fair random bits of Definition~\ref{def:cost-model}. The rational branch masses have denominators dividing ${\weightdenominator}^{3M}$, so multiply them by that common denominator and choose according to the resulting nonnegative integers. Let their sum be $T>0$. For $T>1$, generate $\lceil\log_2 T\rceil$ random bits and reject the resulting integer when it is at least $T$. The acceptance probability exceeds $1/2$, so fewer than two attempts are needed in expectation. For $T=1$, the choice is deterministic. Cumulative integer intervals then select the branch. All integers used in this step have $O({\bitlengthbound})$ bits.

A uniform fixed-size subset can be generated by scanning its ordered output label set. With $t$ output labels and $r$ still to be selected, include the next output label with probability $r/t$, implemented by a uniform integer in $\{0,\ldots,t-1\}$, and update $t$ and $r$. The usual binomial identity shows that every $r$-subset has the same probability. When the least output label is required, include it first and sample $r-1$ of the remaining $t-1$ output labels. This procedure uses at most one bounded-integer choice per output label and does not store or enumerate all subsets.

The procedures use no numerical approximation. Their bounded-integer choices have expected cost polynomial in the bit bound~\eqref{eq:bit-length}; the number of recursive graph and collection calls is bounded separately by Lemma~\ref{lem:sampling-calls}. Thus the expected running-time argument in Section~\ref{sec:sampling} accounts for both the exact random choices and the recursive construction.

%% file: appendices/e_weights_and_evidence.tex
\section{Formal proof for binary evidence}
\label{app:evidence-proof}
This appendix gives the formulas and full proof for Proposition~\ref{prop:evidence-hardness} of Section~\ref{app:evidence-hardness}. All individual variables below have the indicated vertex or edge sort, and the sentences use no output-label constants.

For $d\in\{1,2\}$, the fixed first-order formula
\[
\operatorname{Deg}_d(x)\equiv
\exists y_1\cdots\exists y_d
\left[
\bigwedge_{i<j}y_i\ne y_j
\ \land\
\forall z\left(\Adj(x,z)\leftrightarrow\bigvee_{i=1}^d z=y_i\right)
\right]
\]
says that $x$ has exactly $d$ neighbors. Here all displayed variables have vertex sort, and $\Adj(x,z)$ abbreviates $x\ne z\land\exists e\,(\Inc(e,x)\land\Inc(e,z))$ with an edge variable $e$. Define the two first-order sentences
\[
\begin{aligned}
\varphi_{\mathrm{path}}\equiv\exists s\exists t\,[&
s\ne t\land\operatorname{Deg}_1(s)\land\operatorname{Deg}_1(t)\\
&{}\land\forall x\,((x\ne s\land x\ne t)\Rightarrow\operatorname{Deg}_2(x))],\\
\varphi_{\mathrm{match}}\equiv{}&
\forall x\,\operatorname{Deg}_1(x).
\end{aligned}
\]
They use no output labels as constants. Under the width-one restriction, the first sentence describes spanning paths; the second describes perfect matchings.

\begin{proof}[Proof of Proposition~\ref{prop:evidence-hardness}]
Graphs of treewidth at most one are exactly forests. Forests have decompositions with bags of size at most two. Conversely, in a width-one decomposition with no bag contained in a neighboring bag, a leaf bag contains a vertex occurring in no other bag, of degree at most one. A single-bag decomposition also has a vertex of degree at most one whenever the graph is nonempty. Restricting bags gives a width-one decomposition of every induced subgraph, so every nonempty induced subgraph has such a vertex. This rules out a shortest cycle, which would be induced and have all degrees two.

A forest satisfying $\varphi_{\mathrm{path}}$ has no isolated vertices and maximum degree two, so every component is a nontrivial path. Each component has two degree-one vertices, and the formula permits exactly two in total. It therefore has just one component and is a spanning path.

Given an instance $H$ of undirected Hamiltonian Path, label its vertices by $[n]$ and set $E^-=\binom{[n]}2\setminus E(H)$. A width-one model of $\varphi_{\mathrm{path}}$ respecting this evidence is exactly the graph of a Hamiltonian path in $H$. Hamiltonian Path is NP-complete~\cite{ItaiEtAl1982}, and the evidence has polynomial size. A guessed edge set can be checked to be a permitted spanning path in polynomial time, proving membership in NP.

For counting, let $A$ be an $r\times r$ zero--one matrix. Use $[2r]$, writing $u_i=i$ and $v_i=r+i$, and forbid every pair except $\{u_i,v_j\}$ with $A_{ij}=1$. Each model of $\varphi_{\mathrm{match}}$ is a perfect matching in this bipartite allowed graph and has treewidth at most one. Thus the number of models is
\[
\sum_{\pi\in\mathfrak S_r}\prod_{i=1}^r A_{i,\pi(i)}
=\operatorname{perm}(A),
\]
where $\mathfrak S_r$ denotes the permutations of $[r]$ and the sum defines the permanent. Each matching is one labeled graph, regardless of the witnesses to the degree formulas. Computing the permanent of a zero--one matrix is $\#\mathrm P$-complete under polynomial-time Turing reductions~\cite{Valiant1979}; this reduction preserves the answer exactly. Conversely, guessing one bit per unordered pair and checking the evidence and degree-one condition gives exactly one accepting computation per valid graph, proving membership in $\#\mathrm P$.
\end{proof}

%% file: appendices/f_applications.tex
\section{Illustrative applications}
\label{app:applications}
The two models below fix a color palette and an $\MSO$ sentence and apply Theorem~\ref{thm:main}, without a host graph or label-specific evidence. Logical witnesses determine admissibility but not weights, so each admissible graph contributes once.

\emph{Puzzle generation.} Path puzzles such as those in \emph{The Witness}~\cite{AbelEtAl2020,Sturtevant2019} can be abstracted as colored graphs with start, goal, mandatory, and forbidden marks, using combined colors for overlapping marks. Let $\operatorname{Sol}(P)$ state that the edge set $P$ forms a simple path between the unique start and the distinct unique goal that visits every mandatory vertex and avoids every forbidden vertex; this is expressible in $\MSO$ through connectivity of $P$ and the degrees of vertices in $P$. The sentences $\exists P\,\operatorname{Sol}(P)$ and $\exists P\bigl(\operatorname{Sol}(P)\land\forall Q\,(\operatorname{Sol}(Q)\Rightarrow Q=P)\bigr)$ express solvability and uniqueness, where equality compares edge sets, so the theorem counts and samples puzzle graphs with a unique solution. Geometric boards, the full rules of the game, and puzzle difficulty are outside this model.

\emph{Topology generation.} IEEE 802.1CB replicates frames over redundant paths in Time-Sensitive Networking but leaves the construction of these paths outside its scope~\cite{Ieee8021cb2017}. With colors for end systems, switches, and two marked backbone switches, an $\MSO$ sentence can require that each end system have exactly one neighbor, which is a switch, that the switches induce a connected subgraph of bounded degree, and that this subgraph contain two edge-disjoint paths between the marked switches. Unit vertex weights and a common edge weight $0<\alpha<1$ favor topologies with fewer links. A ring of switches with pendant end systems has treewidth two and satisfies these conditions. Routing, delay and bandwidth guarantees, and transmission schedules require separate analysis.

%% file: sections/02_notation.tex
\section{Notation}
\label{app:notation}

\begin{table}[H]
\caption{Notation for canonical descriptions and the counting recurrences. Sans-serif letters denote sets of boundary labels. The last column points to the definitions.}
\label{tab:notation}
\centering
\begin{tabularx}{\textwidth}{@{}p{0.27\textwidth}Yp{0.1\textwidth}@{}}
\toprule
Symbol & Meaning & Section\\
\midrule
$\Lambda_k$ & ordered pool of $7(k+1)+1$ boundary labels & \S\ref{sec:structural-output}\\
${\bdrylabels}$, $\iota$, $\partial H=\iota({\bdrylabels})$ & boundary labels, boundary map, and boundary of $H$ & \S\ref{sec:structural-output}\\
$\interior{H}$, $m$ & internal vertices and internal size & \S\ref{sec:structural-output}\\
$S$, $F_S$, $D_i$ & separator, local edges $E(H[S])$, components of $H-S$ & \S\ref{sec:structural-output}\\
${\oldseplabels}$, ${\newlabels}=\{s_1<\cdots<s_j\}$ & old labels on the separator; new labels for its internal vertices & \S\ref{sec:structural-output}\\
$\eta$, $\iota^+=\iota\cup\eta$ & label assignment of ${\newlabels}$; extended boundary map & \S\ref{sec:structural-output}\\
${\seplabels}={\oldseplabels}\dotcup{\newlabels}$ & separator labels, with $\iota^+({\seplabels})=S$ & \S\ref{sec:structural-output}\\
${\labelpattern}$ & label pattern of the local edges, $\iota^+({\labelpattern})=F_S$ & \S\ref{sec:structural-output}\\
$H_i$, ${\inheritedlabels}_i$, ${\bdrylabels}_i={\seplabels}\dotcup{\inheritedlabels}_i$ & piece, its inherited labels, and its label set & \S\ref{sec:structural-output}\\
$P=({\oldseplabels},{\leftlabels},{\rightlabels})$ & partition of ${\bdrylabels}$ into separator, left, and right parts & \S\ref{sec:canonical-description}\\
$S_\star$, $P_\star$, $Y_\star$, $x_\star$ & canonical separator and its parts & \S\ref{sec:canonical-description}\\
$\Phi_{{\bdrylabels},{\oldseplabels},{\newlabels}}$ & sentence recognizing the canonical description & \S\ref{app:recognition-proof}\\
$\structstate_{\bdrylabels}$, $\mathcal T_{\bdrylabels}$, $\tau$ & state map, set of states, a state & \S\ref{sec:states}\\
${\labelsubset}$ & a set of boundary labels in tests and gluing & \S\ref{sec:states}\\
$\gamma=({\bdrylabels},{\oldseplabels},{\newlabels},{\labelcolor})$ & separator context, with label coloring ${\labelcolor}$ & \S\ref{sec:table-semantics}\\
$K$, ${\inheritedlabels}$ & collection and its inherited labels & \S\ref{sec:table-semantics}\\
$\Gtab_{\bdrylabels}(m,\tau)$, $\Utab_\gamma({\inheritedlabels},m,\tau)$ & graph and collection tables & \S\ref{sec:table-semantics}\\
\bottomrule
\end{tabularx}
\end{table}

%% file: references.bib
@article{Courcelle1990,
  author  = {Bruno Courcelle},
  title   = {The monadic second-order logic of graphs. {I}. {Recognizable} sets of finite graphs},
  journal = {Information and Computation},
  volume  = {85},
  number  = {1},
  pages   = {12--75},
  year    = {1990},
  doi     = {10.1016/0890-5401(90)90043-H}
}

@book{CourcelleEngelfriet2012,
  author    = {Bruno Courcelle and Joost Engelfriet},
  title     = {Graph Structure and Monadic Second-Order Logic: A Language-Theoretic Approach},
  series    = {Encyclopedia of Mathematics and its Applications},
  volume    = {138},
  publisher = {Cambridge University Press},
  year      = {2012},
  doi       = {10.1017/CBO9780511977619}
}

@book{Libkin2004,
  author    = {Leonid Libkin},
  title     = {Elements of Finite Model Theory},
  series    = {Texts in Theoretical Computer Science. An EATCS Series},
  publisher = {Springer},
  year      = {2004},
  doi       = {10.1007/978-3-662-07003-1}
}

@inproceedings{AGK2008,
  author    = {Isolde Adler and Martin Grohe and Stephan Kreutzer},
  title     = {Computing excluded minors},
  booktitle = {Proceedings of the Nineteenth Annual ACM--SIAM Symposium on Discrete Algorithms (SODA)},
  pages     = {641--650},
  year      = {2008},
  url       = {https://www.cs.ox.ac.uk/people/stephan.kreutzer/Publications/08-soda.pdf}
}

@article{Marx2006,
  author  = {D{\'a}niel Marx},
  title   = {Parameterized graph separation problems},
  journal = {Theoretical Computer Science},
  volume  = {351},
  number  = {3},
  pages   = {394--406},
  year    = {2006},
  doi     = {10.1016/j.tcs.2005.10.007}
}

@article{BasteNoySau2018,
  author  = {Julien Baste and Marc Noy and Ignasi Sau},
  title   = {On the number of labeled graphs of bounded treewidth},
  journal = {European Journal of Combinatorics},
  volume  = {71},
  pages   = {12--21},
  year    = {2018},
  doi     = {10.1016/j.ejc.2018.02.030}
}

@inproceedings{HebertJohnsonLokshtanovVigoda2023,
  author    = {H{\'e}bert-Johnson, {\'U}rsula and Lokshtanov, Daniel and Vigoda, Eric},
  title     = {Counting and Sampling Labeled Chordal Graphs in Polynomial Time},
  booktitle = {31st Annual European Symposium on Algorithms (ESA 2023)},
  series    = {Leibniz International Proceedings in Informatics (LIPIcs)},
  volume    = {274},
  pages     = {58:1--58:17},
  publisher = {Schloss Dagstuhl -- Leibniz-Zentrum f{\"u}r Informatik},
  year      = {2023},
  doi       = {10.4230/LIPIcs.ESA.2023.58},
  url       = {https://drops.dagstuhl.de/entities/document/10.4230/LIPIcs.ESA.2023.58}
}

@article{FZV1994,
  author  = {Philippe Flajolet and Paul Zimmermann and {Van Cutsem}, Bernard},
  title   = {A calculus for the random generation of labelled combinatorial structures},
  journal = {Theoretical Computer Science},
  volume  = {132},
  number  = {1--2},
  pages   = {1--35},
  year    = {1994},
  doi     = {10.1016/0304-3975(94)90226-7}
}

@article{Valiant1979,
  author  = {L. G. Valiant},
  title   = {The complexity of computing the permanent},
  journal = {Theoretical Computer Science},
  volume  = {8},
  number  = {2},
  pages   = {189--201},
  year    = {1979},
  doi     = {10.1016/0304-3975(79)90044-6}
}

@article{ItaiEtAl1982,
  author  = {Alon Itai and Christos H. Papadimitriou and Jayme Luiz Szwarcfiter},
  title   = {Hamilton Paths in Grid Graphs},
  journal = {SIAM Journal on Computing},
  volume  = {11},
  number  = {4},
  pages   = {676--686},
  year    = {1982},
  doi     = {10.1137/0211056}
}

@article{ArnborgLagergrenSeese1991,
  author  = {Stefan Arnborg and Jens Lagergren and Detlef Seese},
  title   = {Easy problems for tree-decomposable graphs},
  journal = {Journal of Algorithms},
  volume  = {12},
  number  = {2},
  pages   = {308--340},
  year    = {1991},
  doi     = {10.1016/0196-6774(91)90006-K}
}

@article{CourcelleMakowskyRotics2001,
  author  = {Bruno Courcelle and Johann A. Makowsky and Udi Rotics},
  title   = {On the fixed parameter complexity of graph enumeration problems definable in monadic second-order logic},
  journal = {Discrete Applied Mathematics},
  volume  = {108},
  number  = {1--2},
  pages   = {23--52},
  year    = {2001},
  doi     = {10.1016/S0166-218X(00)00221-3}
}

@article{BodlaenderEtAl2016,
  author  = {Hans L. Bodlaender and P{\aa}l Gr{\o}n{\aa}s Drange and Markus S. Dregi and Fedor V. Fomin and Daniel Lokshtanov and Micha{\l} Pilipczuk},
  title   = {A {$c^k n$} 5-Approximation Algorithm for Treewidth},
  journal = {SIAM Journal on Computing},
  volume  = {45},
  number  = {2},
  pages   = {317--378},
  year    = {2016},
  doi     = {10.1137/130947374},
  url     = {https://fedorvf.github.io/articles/2016/2016c.pdf}
}

@article{BodlaenderEtAlMeta2016,
  author  = {Hans L. Bodlaender and Fedor V. Fomin and Daniel Lokshtanov and Eelko Penninkx and Saket Saurabh and Dimitrios M. Thilikos},
  title   = {{(Meta) Kernelization}},
  journal = {Journal of the ACM},
  volume  = {63},
  number  = {5},
  pages   = {44:1--44:69},
  year    = {2016},
  doi     = {10.1145/2973749},
  url     = {https://doi.org/10.1145/2973749}
}

@book{FlajoletSedgewick2009,
  author    = {Philippe Flajolet and Robert Sedgewick},
  title     = {Analytic Combinatorics},
  publisher = {Cambridge University Press},
  year      = {2009},
  doi       = {10.1017/CBO9780511801655},
  url       = {https://ac.cs.princeton.edu/home/}
}

@phdthesis{HebertJohnson2025,
  author = {H{\'e}bert-Johnson, {\'U}rsula},
  title  = {Efficient Algorithms for Graph Counting and Sampling from a Parameterized Perspective},
  school = {University of California, Santa Barbara},
  year   = {2025},
  url    = {https://escholarship.org/uc/item/9646w20k},
  note   = {\url{https://escholarship.org/uc/item/9646w20k}}
}

@article{IosifZuleger2026,
  author  = {Radu Iosif and Florian Zuleger},
  title   = {Characterizations of Monadic Second Order Definable Context-Free Sets of Graphs},
  journal = {Logical Methods in Computer Science},
  volume  = {22},
  number  = {1},
  pages   = {22:1--22:30},
  year    = {2026},
  doi     = {10.46298/lmcs-22(1:22)2026},
  url     = {https://lmcs.episciences.org/17687}
}

@article{Kuzelka2021,
  author  = {Ond{\v r}ej Ku{\v z}elka},
  title   = {Weighted First-Order Model Counting in the Two-Variable Fragment With Counting Quantifiers},
  journal = {Journal of Artificial Intelligence Research},
  volume  = {70},
  pages   = {1281--1307},
  year    = {2021},
  doi     = {10.1613/jair.1.12320}
}

@article{WangPuWangKuzelka2024,
  author  = {Yuanhong Wang and Juhua Pu and Yuyi Wang and Ond{\v r}ej Ku{\v z}elka},
  title   = {Lifted Algorithms for Symmetric Weighted First-Order Model Sampling},
  journal = {Artificial Intelligence},
  volume  = {331},
  pages   = {104114},
  year    = {2024},
  doi     = {10.1016/j.artint.2024.104114}
}

@article{vanBremenKuzelka2023,
  author  = {Timothy {van Bremen} and Ond{\v r}ej Ku{\v z}elka},
  title   = {Lifted Inference with Tree Axioms},
  journal = {Artificial Intelligence},
  volume  = {324},
  pages   = {103997},
  year    = {2023},
  doi     = {10.1016/j.artint.2023.103997}
}

@article{KulaEtAl2026,
  author  = {V{\'a}clav K{\r u}la and Qipeng Kuang and Yuyi Wang and Yuanhong Wang and Ond{\v r}ej Ku{\v z}elka},
  title   = {Tractable Weighted First-Order Model Counting with Bounded Treewidth Binary Evidence},
  journal = {Proceedings of the AAAI Conference on Artificial Intelligence},
  volume  = {40},
  number  = {23},
  pages   = {19198--19207},
  year    = {2026},
  doi     = {10.1609/aaai.v40i23.38994}
}

@article{Takacs1990,
  author  = {Lajos Tak{\'a}cs},
  title   = {On the Number of Distinct Forests},
  journal = {SIAM Journal on Discrete Mathematics},
  volume  = {3},
  number  = {4},
  pages   = {574--581},
  year    = {1990},
  doi     = {10.1137/0403050}
}

@article{BGKN2007,
  author  = {Manuel Bodirsky and Omer Gim{\'e}nez and Mihyun Kang and Marc Noy},
  title   = {Enumeration and Limit Laws for Series--Parallel Graphs},
  journal = {European Journal of Combinatorics},
  volume  = {28},
  number  = {8},
  pages   = {2091--2105},
  year    = {2007},
  doi     = {10.1016/j.ejc.2007.04.011}
}

@article{BodirskyKang2006,
  author  = {Manuel Bodirsky and Mihyun Kang},
  title   = {Generating Outerplanar Graphs Uniformly at Random},
  journal = {Combinatorics, Probability and Computing},
  volume  = {15},
  number  = {3},
  pages   = {333--343},
  year    = {2006},
  doi     = {10.1017/S0963548305007303}
}

@article{BeinekePippert1969,
  author  = {Lowell W. Beineke and Raymond E. Pippert},
  title   = {The Number of Labeled {$k$}-Dimensional Trees},
  journal = {Journal of Combinatorial Theory},
  volume  = {6},
  number  = {2},
  pages   = {200--205},
  year    = {1969},
  doi     = {10.1016/S0021-9800(69)80120-1}
}

@article{AbelEtAl2020,
  author  = {Zachary Abel and Jeffrey Bosboom and Michael Coulombe and Erik D. Demaine and Linus Hamilton and Adam Hesterberg and Justin Kopinsky and Jayson Lynch and Mikhail Rudoy and Clemens Thielen},
  title   = {Who Witnesses {The Witness}? Finding Witnesses in {The Witness} Is Hard and Sometimes Impossible},
  journal = {Theoretical Computer Science},
  volume  = {839},
  pages   = {41--102},
  year    = {2020},
  doi     = {10.1016/j.tcs.2020.05.031},
  url     = {https://erikdemaine.org/papers/Witness_TCS/}
}

@inproceedings{Sturtevant2019,
  author    = {Nathan R. Sturtevant},
  title     = {Exploring {EPCG} in {The Witness}},
  booktitle = {Proceedings of the 2nd Workshop on Knowledge Extraction from Games},
  series    = {CEUR Workshop Proceedings},
  volume    = {2313},
  pages     = {58--63},
  year      = {2019}
}

@techreport{Ieee8021cb2017,
  author      = {{IEEE}},
  title       = {{IEEE} Standard for Local and Metropolitan Area Networks---Frame Replication and Elimination for Reliability},
  institution = {IEEE},
  number      = {IEEE Std 802.1CB-2017},
  year        = {2017},
  url         = {https://standards.ieee.org/ieee/242/5703/}
}

@article{LokshtanovEtAl2017,
  author  = {Daniel Lokshtanov and Marcin Pilipczuk and Micha{\l} Pilipczuk and Saket Saurabh},
  title   = {Fixed-Parameter Tractable Canonization and Isomorphism Test for Graphs of Bounded Treewidth},
  journal = {SIAM Journal on Computing},
  volume  = {46},
  number  = {1},
  pages   = {161--189},
  year    = {2017},
  doi     = {10.1137/140999980},
  url     = {https://sites.cs.ucsb.edu/~daniello/papers/tw-iso.pdf}
}

@article{RobertsonSeymour1986,
  author  = {Neil Robertson and Paul D. Seymour},
  title   = {Graph minors. {II}. {Algorithmic} aspects of tree-width},
  journal = {Journal of Algorithms},
  volume  = {7},
  number  = {3},
  pages   = {309--322},
  year    = {1986}
}

@article{Bodlaender1996,
  author  = {Hans L. Bodlaender},
  title   = {A linear-time algorithm for finding tree-decompositions of small treewidth},
  journal = {SIAM Journal on Computing},
  volume  = {25},
  number  = {6},
  pages   = {1305--1317},
  year    = {1996}
}

@book{FlumGrohe2006,
  author    = {J{\"o}rg Flum and Martin Grohe},
  title     = {Parameterized Complexity Theory},
  publisher = {Springer},
  year      = {2006}
}

@book{CyganEtAl2015,
  author    = {Marek Cygan and Fedor V. Fomin and {\L}ukasz Kowalik and Daniel Lokshtanov and D{\'a}niel Marx and Marcin Pilipczuk and Micha{\l} Pilipczuk and Saket Saurabh},
  title     = {Parameterized Algorithms},
  publisher = {Springer},
  year      = {2015}
}

@article{FrickGrohe2004,
  author  = {Markus Frick and Martin Grohe},
  title   = {The complexity of first-order and monadic second-order logic revisited},
  journal = {Annals of Pure and Applied Logic},
  volume  = {130},
  number  = {1--3},
  pages   = {3--31},
  year    = {2004}
}

@article{JVV1986,
  author  = {Mark R. Jerrum and Leslie G. Valiant and Vijay V. Vazirani},
  title   = {Random generation of combinatorial structures from a uniform distribution},
  journal = {Theoretical Computer Science},
  volume  = {43},
  pages   = {169--188},
  year    = {1986}
}

@article{DuchonEtAl2004,
  author  = {Philippe Duchon and Philippe Flajolet and Guy Louchard and Gilles Schaeffer},
  title   = {Boltzmann samplers for the random generation of combinatorial structures},
  journal = {Combinatorics, Probability and Computing},
  volume  = {13},
  number  = {4--5},
  pages   = {577--625},
  year    = {2004}
}

@article{BodirskyGroplKang2007,
  author  = {Manuel Bodirsky and Clemens Gr{\"o}pl and Mihyun Kang},
  title   = {Generating labeled planar graphs uniformly at random},
  journal = {Theoretical Computer Science},
  volume  = {379},
  number  = {3},
  pages   = {377--386},
  year    = {2007}
}

@article{GimenezNoy2009,
  author  = {Omer Gim{\'e}nez and Marc Noy},
  title   = {Asymptotic enumeration and limit laws of planar graphs},
  journal = {Journal of the American Mathematical Society},
  volume  = {22},
  number  = {2},
  pages   = {309--329},
  year    = {2009}
}

@article{Wormald1985,
  author  = {Nicholas C. Wormald},
  title   = {Counting labelled chordal graphs},
  journal = {Graphs and Combinatorics},
  volume  = {1},
  number  = {2},
  pages   = {193--200},
  year    = {1985}
}

@inproceedings{VandenBroeck2011,
  author    = {Guy {Van den Broeck}},
  title     = {On the Completeness of First-Order Knowledge Compilation for Lifted Probabilistic Inference},
  booktitle = {Advances in Neural Information Processing Systems 24 (NIPS 2011)},
  pages     = {1386--1394},
  year      = {2011}
}

@inproceedings{BeameEtAl2015,
  author    = {Paul Beame and Guy {Van den Broeck} and Eric Gribkoff and Dan Suciu},
  title     = {Symmetric Weighted First-Order Model Counting},
  booktitle = {Proceedings of the 34th ACM Symposium on Principles of Database Systems (PODS 2015)},
  pages     = {313--328},
  year      = {2015}
}

@article{ElidanGould2008,
  author  = {Gal Elidan and Stephen Gould},
  title   = {Learning Bounded Treewidth {Bayesian} Networks},
  journal = {Journal of Machine Learning Research},
  volume  = {9},
  pages   = {2699--2731},
  year    = {2008}
}

@inproceedings{KorhonenParviainen2013,
  author    = {Janne H. Korhonen and Pekka Parviainen},
  title     = {Exact Learning of Bounded Tree-width {Bayesian} Networks},
  booktitle = {Proceedings of the Sixteenth International Conference on Artificial Intelligence and Statistics (AISTATS 2013)},
  series    = {PMLR},
  volume    = {31},
  pages     = {370--378},
  year      = {2013}
}

@article{CastellviEtAl2024,
  author  = {Jordi Castellv{\'i} and Michael Drmota and Marc Noy and Cl{\'e}ment Requil{\'e}},
  title   = {Chordal graphs with bounded tree-width},
  journal = {Advances in Applied Mathematics},
  volume  = {157},
  pages   = {Article 102700},
  year    = {2024}
}

@article{GroheKreutzerSiebertz2017,
  author  = {Martin Grohe and Stephan Kreutzer and Sebastian Siebertz},
  title   = {Deciding First-Order Properties of Nowhere Dense Graphs},
  journal = {Journal of the ACM},
  volume  = {64},
  number  = {3},
  pages   = {17:1--17:32},
  year    = {2017},
  doi     = {10.1145/3051095}
}

@article{DawarKopczynski2017,
  author  = {Anuj Dawar and Eryk Kopczy{\'n}ski},
  title   = {Bounded degree and planar spectra},
  journal = {Logical Methods in Computer Science},
  volume  = {13},
  number  = {4},
  pages   = {Article 6},
  year    = {2017},
  doi     = {10.23638/LMCS-13(4:6)2017}
}

@incollection{BlatterSpecker1984,
  author    = {Christian Blatter and Ernst Specker},
  title     = {Recurrence relations for the number of labeled structures on a finite set},
  booktitle = {Logic and Machines: Decision Problems and Complexity},
  editor    = {E. B{\"o}rger and G. Hasenjaeger and D. R{\"o}dding},
  series    = {Lecture Notes in Computer Science},
  volume    = {171},
  pages     = {43--61},
  publisher = {Springer},
  year      = {1984}
}

@inproceedings{FischerMakowsky2003,
  author    = {Eldar Fischer and Johann A. Makowsky},
  title     = {The {Specker}--{Blatter} Theorem Revisited},
  booktitle = {Computing and Combinatorics (COCOON 2003)},
  series    = {Lecture Notes in Computer Science},
  volume    = {2697},
  pages     = {90--101},
  publisher = {Springer},
  year      = {2003}
}

@article{FischerMakowsky2004,
  author  = {Eldar Fischer and Johann A. Makowsky},
  title   = {On spectra of sentences of monadic second order logic with counting},
  journal = {Journal of Symbolic Logic},
  volume  = {69},
  number  = {3},
  pages   = {617--640},
  year    = {2004}
}

@inproceedings{BojanczykPilipczuk2016,
  author    = {Miko{\l}aj Boja{\'n}czyk and Micha{\l} Pilipczuk},
  title     = {Definability equals recognizability for graphs of bounded treewidth},
  booktitle = {Proceedings of the 31st Annual ACM/IEEE Symposium on Logic in Computer Science (LICS 2016)},
  pages     = {407--416},
  year      = {2016}
}

@article{BodlaenderKloks1996,
  author  = {Hans L. Bodlaender and Ton Kloks},
  title   = {Efficient and constructive algorithms for the pathwidth and treewidth of graphs},
  journal = {Journal of Algorithms},
  volume  = {21},
  number  = {2},
  pages   = {358--402},
  year    = {1996}
}

@article{Makowsky2004,
  author  = {Johann A. Makowsky},
  title   = {Algorithmic uses of the {Feferman}--{Vaught} theorem},
  journal = {Annals of Pure and Applied Logic},
  volume  = {126},
  number  = {1--3},
  pages   = {159--213},
  year    = {2004}
}
